\documentclass[
reprint,
twocolumn,
superscriptaddress,
amsmath,amssymb,
aps,
prx,
floatfix,
]{revtex4-2}
\usepackage{libertine}
\usepackage{polyglossia}
\setmainlanguage{english}
\usepackage{graphicx}
\usepackage{dcolumn}
\usepackage{bm}
\usepackage{physics}
\usepackage{bbm}
\usepackage{siunitx}

\usepackage{amsmath}
\usepackage{dsfont}
\usepackage{fontspec}
\usepackage{array,booktabs}
\usepackage{comment} 
\usepackage[table]{xcolor}
\usepackage{rotating} 
\usepackage{textcomp, gensymb} 
\makeatletter
\AddToHook{env/tabular/begin}{\col@sep=\tabcolsep}
\makeatother
\usepackage[symbol]{footmisc}
\usepackage{placeins} 
\usepackage{float}

\DeclareSIUnit{\inch}{"}
\definecolor{NewBlue}{rgb}{0.0313,0.090,0.208}
\definecolor{NewLightBlue}{rgb}{0,0.404,0.58}
\definecolor{NewRed}{rgb}{0.573,0.082,0.082}
\definecolor{NewBlack}{rgb}{0.,0.0,0.0}
\definecolor{NewBlue}{rgb}{0, 0, 0.41}
\definecolor{LWBlue}{rgb}{0.000, 0.200, 0.290}
\definecolor{colorMe}{HTML}{006795}
\definecolor{colorMo}{HTML}{7AB1CF}
\definecolor{colorEe}{HTML}{A7A9AC}
\definecolor{colorEo}{HTML}{E6E7E8}
\usepackage{cancel}
\usepackage[normalem]{ulem}
\usepackage[version=4]{mhchem}

\newcommand{\vtwo}{\mathrm{V2}}
\newcommand{\sio}{\mathrm{SiO_{2}}}
\newcommand{\qext}{\mathrm{Q}_{\mathrm{ext}}}
\newcommand{\qextopt}{Q_{\mathrm{ext}}^{\mathrm{opt}}}
\newcommand{\qint}{\mathrm{Q}_{\mathrm{int}}}
\newcommand{\qtot}{\mathrm{Q}_{\mathrm{tot}}}
\newcommand{\cav}{Fishbone PhCC }
\newcommand{\cavs}{Fishbone PhCCs }

\newcommand{\wx}{w_\mathrm{x}}
\newcommand{\wy}{w_\mathrm{y}}
\newcommand{\wb}{w_\mathrm{b}}
\newcommand{\rf}{r_\mathrm{f}}
\newcommand{\auc}{a}
\newcommand{\am}{a_{\mathrm{m}}}
\newcommand{\nm}{N_{\mathrm{m}}}
\newcommand{\Me}{M_\mathrm{e}}
\newcommand{\Mo}{M_\mathrm{o}}
\newcommand{\Ee}{E_\mathrm{e}}
\newcommand{\Eo}{E_\mathrm{o}}

\newcommand{\betae}{\beta_{\rm e}}
\newcommand{\etazpl}{\eta_{\rm ZPL}}
\newcommand{\zetatot}{\zeta_{\rm tot}}
\newcommand{\tauc}{\tau_{\rm c}}

\newcommand{\subfigref}[2]{\hyperref[#1]{Fig.~\ref*{#1}#2}}
\newcommand{\SIref}[1]{\hyperref[#1]{\ref*{#1}}}
\DeclareSIUnit \vpp {\ensuremath{\mathrm{V_{pp}}}}

\definecolor{RED}{named}{red}
\setcitestyle{super,sort&compress}

\usepackage[colorlinks,
    linkcolor=LWBlue,
    citecolor=LWBlue,
    urlcolor=LWBlue]{hyperref}

\DeclareSIUnit{\gauss}{G}

\usepackage{bibunits}

\begin{document}

\title{TM photonic crystal cavities in silicon-carbide-on-insulator with engineered outcoupling for remote entanglement}

\author{G.~M.~Timmer}
\thanks{These authors contributed equally}
\affiliation{QuTech, Delft University of Technology, PO Box 5046, 2600 GA Delft, The Netherlands}%
\affiliation{Kavli Institute of Nanoscience Delft, Delft University of Technology,
PO Box 5046, 2600 GA Delft, The Netherlands}

\author{L.~J.~Feije}
\thanks{These authors contributed equally}
\affiliation{QuTech, Delft University of Technology, PO Box 5046, 2600 GA Delft, The Netherlands}%
\affiliation{Kavli Institute of Nanoscience Delft, Delft University of Technology,
PO Box 5046, 2600 GA Delft, The Netherlands}

\author{K.~T.~Schwager}
\thanks{These authors contributed equally}
\affiliation{QuTech, Delft University of Technology, PO Box 5046, 2600 GA Delft, The Netherlands}%
\affiliation{Kavli Institute of Nanoscience Delft, Delft University of Technology,
PO Box 5046, 2600 GA Delft, The Netherlands}
\thanks{These authors contributed equally}
\author{S.~A.~Lubbers}
\affiliation{QuTech, Delft University of Technology, PO Box 5046, 2600 GA Delft, The Netherlands}%
\affiliation{Kavli Institute of Nanoscience Delft, Delft University of Technology,
PO Box 5046, 2600 GA Delft, The Netherlands}
\author{D.~Bedialauneta Rodriguez}
\affiliation{QuTech, Delft University of Technology, PO Box 5046, 2600 GA Delft, The Netherlands}%
\affiliation{Kavli Institute of Nanoscience Delft, Delft University of Technology,
PO Box 5046, 2600 GA Delft, The Netherlands}

\author{T.~Martens}
\affiliation{QuTech, Delft University of Technology, PO Box 5046, 2600 GA Delft, The Netherlands}%
\affiliation{Kavli Institute of Nanoscience Delft, Delft University of Technology,
PO Box 5046, 2600 GA Delft, The Netherlands}

\author{S.~J.~H.~Loenen}
\affiliation{QuTech, Delft University of Technology, PO Box 5046, 2600 GA Delft, The Netherlands}%
\affiliation{Kavli Institute of Nanoscience Delft, Delft University of Technology,
PO Box 5046, 2600 GA Delft, The Netherlands}
\author{G.~L.~van~de~Stolpe}
\affiliation{QuTech, Delft University of Technology, PO Box 5046, 2600 GA Delft, The Netherlands}%
\affiliation{Kavli Institute of Nanoscience Delft, Delft University of Technology,
PO Box 5046, 2600 GA Delft, The Netherlands}

\author{M.~Hofmann}
\affiliation{Fraunhofer Institute for Integrated Systems and Device Technology IISB, D-91058 Erlangen, Germany}
\author{P.~Berwian}
\affiliation{Fraunhofer Institute for Integrated Systems and Device Technology IISB, D-91058 Erlangen, Germany}

\author{T.~H.~Taminiau}
\affiliation{QuTech, Delft University of Technology, PO Box 5046, 2600 GA Delft, The Netherlands}
\affiliation{Kavli Institute of Nanoscience Delft, Delft University of Technology,
PO Box 5046, 2600 GA Delft, The Netherlands}
\email{t.h.taminiau@tudelft.nl}

\date{\today}

\begin{abstract}

\noindent The performance of quantum network nodes based on colour centers depends on the rate, the success probability and the fidelity of remote entanglement generation. Photonic crystal cavities (PhCCs) can increase the success probability by enhancing zero-phonon-line (ZPL) emission via the Purcell effect. However, the benefit for entanglement generation depends on how well the enhanced ZPL emission is collected and how the cavity-enhanced emitter dynamics affect entanglement errors. The coupling strength between the PhCC and an external waveguide can modify both, making it a key design parameter, provided that the fabricated PhCCs behave as designed.  Here, we design and fabricate waveguide-coupled Fishbone PhCCs for the negatively charged silicon vacancy ($\vtwo$) center in thin-film 4H-silicon carbide (SiC). Across the fabricated devices, the intrinsic quality factor remains near \num{1.7e4}, while the external quality factor follows the simulated values. Using these measured values, we develop a model for Barrett–Kok entanglement generation and quantify the projected enhancement in entanglement rate and its trade-off with fidelity. These results illustrate the potential of PhCC devices with engineered outcoupling for a $\vtwo$-based quantum network node.

\end{abstract}

\maketitle

\section*{Introduction}

\noindent Solid-state colour centers integrated with nanophotonic structures are a promising platform for quantum networks,\cite{awschalomQuantumTechnologiesOptically2018} combining an intrinsic spin-photon interface with on-chip photonics and efficient photon collection.\cite{knautEntanglementNanophotonicQuantum2024,ruskucMultiplexedEntanglementMultiemitter2025,burekFiberCoupledDiamondQuantum2017} One of the possible platforms is silicon carbide (SiC), which combines wafer-scale CMOS-compatible processing\cite{majetyWaferscaleIntegrationFreestanding2025,lukin4HsiliconcarbideoninsulatorIntegratedQuantum2020} with colour centers that have properties suitable for quantum networking.\cite{liuSiliconVacancyCenters2024,feijeLaserinducedCreationCoherent2026,fangExperimentalGenerationSpinPhoton2024} Among these colour centers, the $\vtwo$ center has demonstrated spin-photon entanglement, optical coherence in nanophotonic structures and millisecond electron spin coherence times.\cite{babinFabricationNanophotonicWaveguide2022,steidlSingleV2Defect2025,fangExperimentalGenerationSpinPhoton2024}

Scaling quantum networks requires reproducible nodes in integrated devices that combine high entanglement rates with high fidelity. Emission-based remote entanglement protocols rely on the detection of indistinguishable zero-phonon-line (ZPL) photons, but only $\sim$\SI{9}{\percent} of the $\vtwo$ emission falls into the ZPL.\cite{liuSiliconVacancyCenters2024} Furthermore, the emitted ZPL photons should be efficiently collected, ideally into a single-mode fiber for two-photon interference. Optical cavities can address these challenges by enhancing ZPL emission through the Purcell effect, and a wide range of cavity designs have been demonstrated for colour centers in SiC. \cite{bracherSelectivePurcellEnhancement2017, lukinTwoEmitterMultimodeCavity2023, soPurcellEnhancementSpin2024, korberFluorescenceEnhancementSingle2024,hessenauerCavityEnhancementV22025}
An integrated nano-beam photonic crystal cavity (PhCC) can additionally direct the emission into a coupled waveguide for efficient and reliable collection. 
 
However, this presents several trade-offs between entanglement rate and fidelity. \cite{fischerSpinphotonCorrelationsPurcellenhanced2025,yuFrequencyTunableCavityEnhanced2023,codreanuAboveUnityCoherentCooperativity2026} The PhCC and the waveguide coupling must therefore be designed to balance the effects of Purcell enhancement, outcoupling and excitation pulses for the desired protocol \cite{beukersRemoteEntanglementProtocolsStationary2024} and then reliably reproduced in fabrication.

Here, we design and fabricate a waveguide-coupled \cav platform for the $\vtwo$ center in thin-film c-plane 4H-SiC. We choose a Fishbone geometry\cite{luPhotonicCrystalNanofishbone2013, vanhaagenDeepLearningOptimizedFabrication2025, nganSelfalignedHeterogeneousQuantum2026, fröchPhotonicNanobeamCavities2020} as it supports large bandgaps for transverse-magnetic (TM) modes which couple efficiently to the optical dipole of the $\vtwo$ center in c-plane SiC \cite{soykalSiliconVacancyCenter2016,lukinTwoEmitterMultimodeCavity2023}, which is the industry standard. We develop a thin-film nanofabrication method based on SiC on insulator, and demonstrate intrinsic quality factors of $\sim$\num{1.7e4} and experimental control over the cavity-waveguide coupling, in close agreement with simulated values. This shows that we can set the cavity-waveguide coupling by design and reliably achieve it in fabrication. Using the measured PhCC parameters, we develop a model for the achievable entanglement success probability and Bell-state fidelity under the Barrett-Kok protocol\cite{waasRemoteEntanglementSolidState2026} as a function of cavity-waveguide coupling strength. These simulations optimize over the trade-off between Purcell enhancement and the excitation pulses, and identify the regime in which $\vtwo$ centers in SiC nano-beam PhCCs can operate as effective quantum network nodes.

\section*{Results}
\subsection*{Simulations of Fishbone PhCC}
\begin{figure*}[ht!]
  \includegraphics[width=1\textwidth]{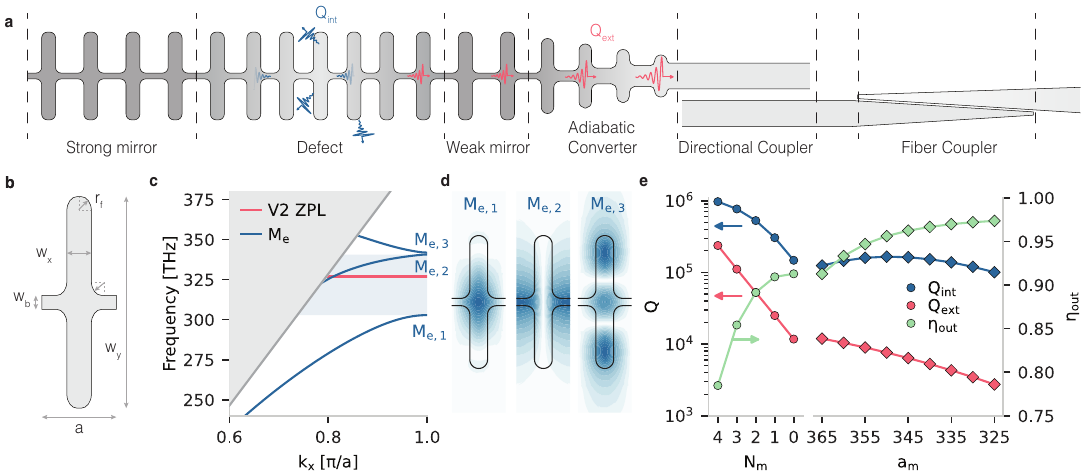}
  \caption{\label{fig:simulations_pcc} \textbf{Simulations of the Fishbone PhCC device.} \textbf{a)} Complete device, consisting of: \textit{i)} a \cav formed by a strong mirror, defect region, and weak mirror, with external losses (red photons) and intrinsic losses (blue photons) quantified by their respective quality factor; \textit{ii)} an adiabatic converter, transforming the PhCC mode into a propagating waveguide mode; \textit{iii)} a directional coupler isolating the PhCC from the waveguide-to-fiber interface \textit{iv)} an adiabatic waveguide-to-fiber coupler for routing photons off the chip. \textbf{b)} Single Fishbone unit cell, defined by transverse dimensions $\wx$, $\wy$, bridge width $\wb$, fillet radius $\rf$, and lattice constant $\auc$. \textbf{c)} Photonic band diagram of the optimised Fishbone unit cell. The shaded blue region indicates the $\mathrm{M_e}$ bandgap at the Brillouin zone boundary ($k_x = \pi/\auc$), bounded by the $\mathrm{M}_\mathrm{e,1}$ and $\mathrm{M}_\mathrm{e,2}$ modes. \textbf{d)} Normalised distributions of $|\mathrm{E}_\mathrm{z}|$ for the $\mathrm{M}_\mathrm{e,1}$, $\mathrm{M}_\mathrm{e,2}$, and $\mathrm{M}_\mathrm{e,3}$ modes at $k_x = \pi/\auc$. \textbf{e)} Simulated $\qint$, $\qext$, and $\eta_{\mathrm{out}}$ for varying weak-mirror strength. When sweeping the number of weak mirror unit cells $N_m$, the lattice constant $a_m$ is fixed at \SI{365}{\nano\meter}. When sweeping $a_m$, $N_m$ is fixed at 0.}
\end{figure*}

We design a complete nanophotonic device for c-plane SiC, optimised for TM-like modes that couple efficiently to the V2 center dipole, as shown in \subfigref{fig:simulations_pcc}{a}. The device consists of a Fishbone PhCC, an adiabatic cavity-waveguide mode converter,\cite{boppSawfishPhotonicCrystal2024,krumreinWaveguideintegratedColourCentres2026, knallEfficientSourceShaped2022} a directional coupler, and a waveguide-to-fiber interface.\cite{tieckeEfficientFiberopticalInterface2015} Each component is simulated separately, but designed with the full device in mind, so PhCC performance, waveguide coupling, and off-chip coupling together optimise photon extraction from a $\vtwo$ center placed in the cavity region. The PhCC is designed asymmetrically, with a strong mirror, a defect region, and a weak mirror, enabling tunable outcoupling into the external waveguide.

Within temporal coupled-mode theory,\cite{JoannopoulosJohnsonWinnMeade+2011,ruanTemporalCoupledModeTheory2010} the PhCC field decays through intrinsic loss, characterised by $\qint$, and engineered coupling into the external waveguide, characterised by $\qext$ (\subfigref{fig:simulations_pcc}{a}), which combine to give the total quality factor $\qtot$:
\begin{equation}
\frac{1}{Q_{\mathrm{tot}}} = \frac{1}{Q_{\mathrm{int}}} + \frac{1}{Q_{\mathrm{ext}}}.
\end{equation}
We limit all simulations to a \SI{300}{\nano\meter} thick device layer. Thicker films support larger photonic bandgaps, but make efficient waveguide-to-fiber coupling harder to achieve experimentally. At \SI{300}{\nano\meter}, simulated fiber-coupling efficiencies approach \SI{99}{\percent} for experimentally realistic geometries (\SIref{subsec:supp_wg_fiber_coupling}).

The PhCC is built from Fishbone unit cells (\subfigref{fig:simulations_pcc}{b}),\cite{luPhotonicCrystalNanofishbone2013,vanhaagenDeepLearningOptimizedFabrication2025,nganSelfalignedHeterogeneousQuantum2026,fröchPhotonicNanobeamCavities2020} parametrised by the transverse dimensions $\wx$ and $\wy$, the bridge width $\wb$, the fillet radius $\rf$ (accounting for fabrication-induced rounding), and the lattice constant $\auc$. We focus on the $\Me$ mode family, which is predominantly TM-polarised and thus overlaps most strongly with the $\vtwo$ optical dipole in c-plane SiC (\SIref{subsec:supp_uc_modes}). 
We optimise the unit cell for a large $\Me$ bandgap, matched to the V2 dipole orientation in c-plane SiC, by individual parameter sweeps and show the resulting band structure in \subfigref{fig:simulations_pcc}{c}.
We define the $\Me$ bandgap between the $\mathrm{M}_\mathrm{e,1}$ and $\mathrm{M}_\mathrm{e,2}$ modes (see \subfigref{fig:simulations_pcc}{d}) at the Brillouin zone edge ($k_x = \pi/\auc$), where the PhCC mode will be located in $k$-space (\SIref{subsec:supp_unitcell_cavity}).

The PhCC is formed by smoothly varying the lattice constant in the defect region, creating localised modes within the $\Me$ bandgap. The fundamental mode is designed to be resonant with the $\vtwo$ ZPL wavelength at \SI{917}{\nano\meter} (\SIref{subsec:supp_unitcell_cavity}). An adiabatic mode converter then gradually transforms the PhCC Bloch mode into a propagating mode of the single-mode waveguide, minimising scattering loss (\SIref{subsec:supp_adiabatic_converter}).\cite{boppSawfishPhotonicCrystal2024, krumreinWaveguideintegratedColourCentres2026, knallEfficientSourceShaped2022} To isolate the $\vtwo$ center from mechanical vibration and thermal load,\cite{codreanuAboveUnityCoherentCooperativity2026} the external waveguide is evanescently coupled to the waveguide-to-fiber interface through a directional coupler, a standard component in integrated photonics. \cite{chrostowskiSiliconPhotonicsDesign2015} The directional coupler shows near-unity simulated efficiency for the TM mode at the $\vtwo$ ZPL wavelength (\SIref{subsec:supp_directional_coupler}).

We extract $\qint$ and $\qext$ from eigenmode simulations of the waveguide-coupled cavity using the outcoupling efficiency $\eta_{\mathrm{out}}$, the ratio of power leaving through the external waveguide to the total radiated power (\SIref{subsec:supp_spectral_response}). The same simulations give the PhCC spectral response, which we use as a reference to identify PhCC modes in fabricated devices.

The key design parameter is $\qext$, which is set by the reflectivity of the weak mirror. Changing the number of weak-mirror cells, $\nm$, tunes $\qext$ in coarse steps, while reducing the weak-mirror lattice constant $\am$ lowers the quasi-potential barrier and allows continuous fine tuning, following the asymmetric quasi-potential approach of Knall \textit{et al.} \cite{knallEfficientSourceShaped2022} (\SIref{subsec:supp_coupled_cavity}). Together, $\nm$ and $\am$ can be used to tune $\qext$ over two orders of magnitude, increasing the outcoupling efficiency $\eta_{\mathrm{out}}$.

With the full design in place, we now fabricate the devices and characterise their performance.

\begin{figure*}[ht]
  \includegraphics[width=1 \textwidth]{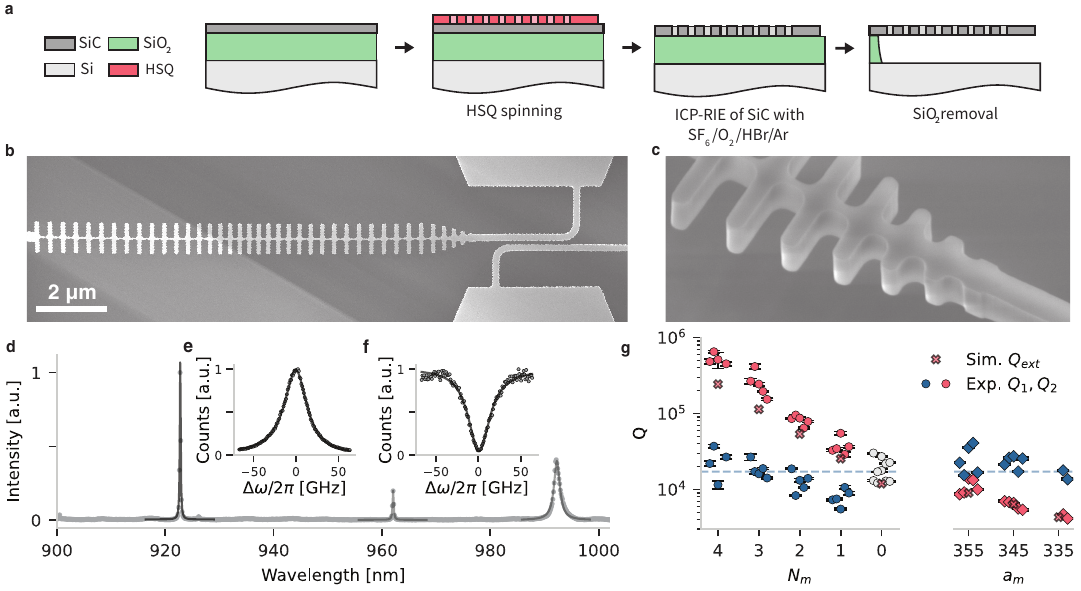}
  \caption{\label{fig:fabrication_pcc} \textbf{Fabrication and characterisation of \cavs.} \textbf{a)} Fabrication process flow. We deposit a thin $\sio$ adhesion layer and HSQ resist on the SiCOI substrate, then perform electron-beam lithography, ICP-RIE of the 4H-SiC layer, and release the suspended structures by removing the sacrificial layer with HF. \textbf{b)} Top-view SEM image of a fabricated \cav with a directional coupler. \textbf{c)} Tilted-view SEM image of the adiabatic converter showing smooth, near-vertical sidewalls. \textbf{d)} Broadband transmission spectrum measured using a supercontinuum source and spectrometer. Comparison with the simulated spectral response (\autoref{fig:supp_spectral_response}) identifies the fundamental $\Me$ PhCC mode. \textbf{e)} Narrow-linewidth laser scan through top excitation and fiber collection (transmission). \textbf{f)} Narrow-linewidth laser scan through fiber-based excitation and fiber collection (reflection). \textbf{g)} Extracted quality factors as a function of cavity-waveguide coupling strength. The error bars only include the fit errors. One quality factor varies strongly with the weak-mirror design and agrees with the simulated $\qext$, while the second remains approximately constant and is therefore assigned to $\qint$. The median of the experimentally achieved $\qint$ (blue dashed line) is \num{1.7e4}.}
\end{figure*}
\subsection*{Fabrication and characterisation}

Fabrication imperfections such as roughness, dimensional deviations, and sidewall tapering can change both the intrinsic losses and the waveguide coupling strength of the PhCC.\cite{asanoAnalysisExperimentalFactors2006} We therefore develop a fabrication process optimised for accurate pattern transfer into 4H-SiC (\subfigref{fig:fabrication_pcc}{a}, full process flow in \SIref{subsec:supp_fabrication_flow}). We calibrate the proximity-effect correction on measured test patterns, so it also accounts for short- and long-range effects beyond electron scattering (\SIref{subsec:supp_pec_calibration}). For the HSQ resist development, we choose a developer whose contrast is sufficient to define the critical dimensions (\SIref{subsec:supp_hsq_contrast}). Finally, we find that adding HBr to the standard SF$_6$/O$_2$ etch chemistry substantially improves the etch anisotropy (\SIref{subsec:supp_etch_sweep}). To minimise device-to-device variation, we use smart-cut\cite{dicioccioSiliconCarbideInsulator1997} SiCOI, whose thickness varies much less than that of grind-and-polish films, at the cost of implantation damage that may degrade the optical properties of the emitters.\cite{lukin4HsiliconcarbideoninsulatorIntegratedQuantum2020, wangHighQMicroresonators4Hsiliconcarbideoninsulator2021} We then determine $\qint$ and $\qext$ experimentally.

The fabrication process yields suspended \cav with smooth, near-vertical sidewalls, as shown in \subfigref{fig:fabrication_pcc}{b,c}. We first measure the optical response of the fabricated devices using broadband transmission spectroscopy with a supercontinuum source and a spectrometer. The measured spectra are in close agreement with the simulated spectral response, apart from a small redshift (\autoref{fig:supp_spectral_response}), and allow us to identify the fundamental $\Me$ PhCC mode (\SI{922}{\nano\meter} in \subfigref{fig:fabrication_pcc}{d}). We can compensate for the resulting red detuning from the $\vtwo$ ZPL by slightly scaling the design down.\cite{codreanuAboveUnityCoherentCooperativity2026}

We then characterise the fundamental mode with narrow-linewidth laser scans in two configurations: \textit{(i)} top excitation, where the laser is focused onto the defect region through an objective and the signal is collected through the tapered fiber (\subfigref{fig:fabrication_pcc}{e}), and \textit{(ii)} reflection, where the PhCC is excited and its signal is collected through the tapered fiber (\subfigref{fig:fabrication_pcc}{f}). Top excitation reliably measures $\qtot$, while the depth of the reflection dip depends on the ratio of $\qint$ to $\qext$.

In reflection, the measured line shapes are often asymmetric, with asymmetry varying from device to device (\SIref{subsec:supp_cav_trans_ref}). Such asymmetry can arise from weak Fabry-P\'erot-type interference between the tapered fiber and waveguide, and/or from frequency-dependent background reflections.\cite{fanTemporalCoupledmodeTheory2003,galliLightScatteringFano2009} This distorts the Lorentzian response predicted by temporal coupled-mode theory.\cite{JoannopoulosJohnsonWinnMeade+2011,ruanTemporalCoupledModeTheory2010}

We account for the asymmetry with the diameter correction method (DCM), developed in the context of superconducting microwave resonators, \cite{khalilAnalysisMethodAsymmetric2012} which introduces a complex external quality factor $\widetilde{\mathrm{Q}}_{\mathrm{ext}}=|\widetilde{\mathrm{Q}}_{\mathrm{ext}}|e^{i\phi}$. The measured reflection is fitted with
\begin{equation}
R(\omega) = \left| 1 - \frac{\qtot}{|\widetilde{\mathrm{Q}}_\mathrm{ext}| e^{i\phi}} \frac{2}{1 + 2i\qtot \frac{\omega_0 - \omega}{\omega_0}} \right|^2,
\end{equation}
and the physical quality factors follow from
\begin{equation}
\frac{1}{\qext} = \frac{\cos\phi}{|\widetilde{\mathrm{Q}}_\mathrm{ext}|}, \qquad \frac{1}{\qint} = \frac{1}{\qtot} - \frac{\cos\phi}{|\widetilde{\mathrm{Q}}_\mathrm{ext}|}.
\end{equation}
To make the fits robust for strongly asymmetric spectra, we use $\qtot$ and the resonance frequency from the top-excitation measurement as initial guesses and fit bounds.

From a single power reflection spectrum, two quality factors can be extracted, but their assignment to $\qint$ and $\qext$ remains ambiguous. To resolve this ambiguity and to test the designed control over $\qext$, we fabricate a set of PhCCs spanning a wide range of $\qext$. We first reduce $\nm$ from 4 to 0 and then reduce $\am$, as in \subfigref{fig:simulations_pcc}{e}. If fabrication imperfections and material absorption dominate the intrinsic losses, these design changes should hardly affect $\qint$, so that $\qint$ remains approximately constant while $\qext$ decreases as designed.

The measured quality factors follow this trend (\subfigref{fig:fabrication_pcc}{g}). As the coupling strength increases, one quality factor decreases by nearly two orders of magnitude and agrees well with the simulated $\qext$, while the other remains approximately constant, with a small spread we attribute to fabrication and material non-uniformities. We therefore assign these to $\qext$ and $\qint$, respectively (\SIref{subsec:supp_cav_trans_ref}).

Having established control over $\qext$ and determined the experimentally achievable $\qint$, we now evaluate how these values translate into the entanglement success probability and Bell-state fidelity of a $\vtwo$-based quantum network node.

\subsection*{Design optimisation for remote entanglement}
\begin{figure*}[ht!]
  \includegraphics[width=1 \textwidth]{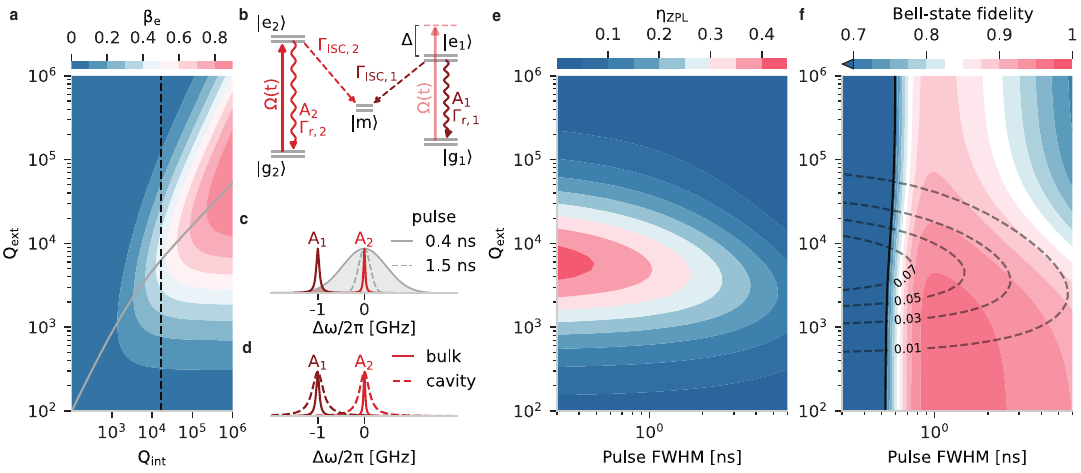}
  \caption{\label{fig:detection_prob} \textbf{ZPL photon detection probability and entanglement fidelity.} \textbf{a)} External beta factor $\beta_e$ as a function of $\qint$ and $\qext$ for $\zetatot = 0.1$. The grey line marks the optimal $\qext$ for a certain $\qint$, and the dashed line marks the measured $\qint = \num{1.7e4}$, used for e) and f). \textbf{b)} Level scheme used for the excitation dynamics. The ground and excited states $\ket{g_2}$, $\ket{e_2}$ ($\ket{g_1}$, $\ket{e_1}$) form the $\mathrm{A}_2$ ($\mathrm{A}_1$) transition, with decay rate $\Gamma_{\mathrm{r},2}$ ($\Gamma_{\mathrm{r},1}$). Both excited states can also decay non-radiatively via intersystem crossing to the metastable states $\ket{m}$, with rate $\Gamma_{\mathrm{ISC},2}$ ($\Gamma_{\mathrm{ISC},1}$). A Gaussian optical $\pi$ pulse $\Omega(t)$ is resonant with $\mathrm{A}_2$ and has a detuning with respect to $\mathrm{A}_1$ of $\Delta$. \textbf{c)} Schematic illustration of spectra of a longer and a shorter $\pi$ pulse. The spectrally broad pulse can also excite the unwanted $\mathrm{A}_1$ transition. \textbf{d)} Schematic illustration of Purcell broadening of both transitions, which increases their spectral overlap and reduces spin selectivity. \textbf{e)} The time-filtered ZPL photon detection probability $\etazpl$ as a function of $\qext$ and the FWHM of the optical $\pi$ pulse. \textbf{f)} Bell-state fidelity $F$ of the Barrett-Kok protocol as a function of $\qext$ and pulse FWHM. Dashed lines are contours of the per-attempt success probability $\frac{1}{2}\etazpl^2$. At $\qext = \num{4e3}$ ($\tauc = \SI{5.24}{\nano\second}$) and a pulse FWHM of \SI{0.96}{\nano\second}, $F = 0.951$ is reached with $\frac{1}{2}\etazpl^2 = 0.062$ ($\etazpl \approx 0.35$). The maximum achievable fidelity on this map is 0.959. The solid black line indicates the $F = 0.7$ contour. Regions with $F < 0.7$ are omitted to improve the colourmap readability.}
\end{figure*}

We consider the two-photon Barrett-Kok scheme.\cite{barrettEfficientHighfidelityQuantum2005,bernienHeraldedEntanglementSolidstate2013,hensenLoopholefreeBellInequality2015} In this scheme, remote entanglement is generated with a per-attempt success probability of $\frac{1}{2}\etazpl^2$, where $\etazpl$ is the ZPL photon detection probability after optical excitation.\cite{vandamMultiplexedEntanglementGeneration2017} The PhCC can increase $\etazpl$ through Purcell enhancement.  At the same time, this shortens the excited-state lifetime to $\tauc = \tau/(1 + C)$,\cite{codreanuAboveUnityCoherentCooperativity2026} where $C$ is the cooperativity that the emitter experiences (\autoref{eq:cooperativity}). Once $\tauc$ approaches the duration of the optical $\pi$ pulse, the $\vtwo$ center can decay and be re-excited during the pulse (double excitation), while shorter pulses, with a broader spectrum, start to drive the unwanted spin-selective transition, detuned by $\Delta/2\pi = \SI{1}{\giga\hertz}$.\cite{liuSiliconVacancyCenters2024} Both these processes can degrade the final Bell-state fidelity $F$.\cite{beukersRemoteEntanglementProtocolsStationary2024} To quantify the resulting trade-off between $\etazpl$ and $F$, we simulate pulsed excitation of a $\vtwo$ center in a \cav with an open-quantum-system model. 

We fix $\qint =\num{1.7e4}$ ($\kappa/(2\pi) \approx \SI{19}{\giga\hertz})$, a value we can consistently fabricate (\subfigref{fig:fabrication_pcc}{g}), and the total emitter-cavity overlap $\zetatot = 0.1$ ($g/(2\pi) \approx \SI{0.65}{\giga\hertz}$), the factor quantifying how the emitter position and dipole orientation lower the cooperativity relative to an ideally positioned and aligned emitter.  $\zetatot = 0.1$ is a conservative value that is exceeded for most emitter positions obtained with realistic implantation accuracies (\SIref{subsec:supp_implantation}).\cite{schröderScalableFocusedIon2017} For all parameter combinations considered, the emitter-cavity system remains in the Purcell regime (weak coupling, $g << \kappa$).

The analysis proceeds in four steps. First, we calculate the photon collection probability $\betae$ as a function of $\qint$ and $\qext$. Second, we solve the Lindblad master equation for a Gaussian excitation pulse to obtain the ZPL detection probability $\etazpl$. Third, we resolve the master equation in terms of the transition decays by adapting a photon-counting formalism\cite{srinivasPhotonCountingProbabilities1981}, which enables us to extract the probabilities that a detected herald is accompanied by a double excitation or originates from an unwanted transition. Finally, we map these probabilities onto a Bell-state fidelity using the error model of Waas et al. \cite{waasRemoteEntanglementSolidState2026}.

\subsection{ZPL Photon collection probability}
The probability $\betae$ that an decay event produces a ZPL photon in the waveguide depends on two factors: the fraction of decays into the PhCC mode, determined by the cooperativity, and the probability that a cavity photon couples into the waveguide. Both depend on $\qint$ and $\qext$, and the first also on the emitter-cavity overlap $\zetatot$ (\SIref{subsec:supp_implantation}).

The cooperativity $C$ of the ZPL transition is:
\begin{equation}
    C = F_{\rm p}\, \beta_0\, \zetatot, \qquad
    F_{\rm p} = \frac{3}{4\pi^2}\left(\frac{\lambda}{n}\right)^3\frac{Q_{\rm tot}}{V},
    \label{eq:cooperativity}
\end{equation}
where $V = 1.2 (\lambda/n)^3$ is the mode volume of the \cav and $\beta_0 = \eta_{\rm QE} \, \eta_{\rm DWF}$ is the probability that a decay causes a ZPL photon to be emitted, with quantum efficiency $\eta_{\rm QE} = 0.63$ and Debye-Waller factor $\eta_{\rm DWF} = 0.09$.\cite{liuSiliconVacancyCenters2024} The collection probability is then\cite{borregaardQuantumNetworksDeterministic2019, codreanuAboveUnityCoherentCooperativity2026, knallEfficientSourceShaped2022}:
\begin{equation}
    \beta_e = \frac{C}{C + 1}\frac{Q_{\rm int}}{Q_{\rm int} + Q_{\rm ext}}.
\end{equation}
Lowering $\qext$ increases the waveguide coupling but reduces $\qtot$ and thus $C$. Their trade-off yields an optimal $\qext$ for a given $\qint$, as shown by the solid grey line in figure \subfigref{fig:detection_prob}{a}. For the measured $\qint = \num{1.7e4}$, we find $\qextopt \approx \num{6.4e3}$ and $\betae \approx 0.45$, within the range of $\qext$ demonstrated in \subfigref{fig:fabrication_pcc}{g}.
 
However, $\betae$ is the collection probability per decay event and does not yet consider the excitation process or time filtering in detection. The excited-state lifetime reduces from \SI{11.3}{\nano\second} to $\tau_{\rm C} \approx \SI{4.2}{\nano\second}$ at $\qextopt$, so depending on the pulse length, an increased fraction of the population will already decay during excitation before the detection window opens. These photons are hard to distinguish from the scattered laser light and here we assume that they lost by time filtering or gating. Consequently, the $\qext$ that maximizes $\betae$ does not necessarily maximize the experimentally relevant ZPL detection probability. In the next section, we therefore model the excitation dynamics.

\subsection{Excitation dynamics}
\label{subsec:excitation_dynamics}
We model the $\vtwo$ center as a simplified level scheme with two spin-selective transitions, denoted  $\mathrm{A}_1$ and  $\mathrm{A}_2$, and the metastable states (\subfigref{fig:detection_prob}{b}). We choose the  $\mathrm{A}_2$ transition as the target transition, corresponding to $\ket{g_2} \leftrightarrow \ket{e_2}$, while the unwanted transition $\ket{g_1} \leftrightarrow \ket{e_1}$ is $\mathrm{A}_1$. The two transitions have a fixed detuning of $\Delta/2\pi = \SI{1}{\giga\hertz}$, which sets the spin selectivity of the optical excitation. A short, spectrally broad $\pi$ pulse resonant with A2 can also drive $\mathrm{A}_1$ (\subfigref{fig:detection_prob}{c}), and the reduced lifetime $\tauc$ broadens both transitions, increasing their spectral overlap (\subfigref{fig:detection_prob}{d}). Besides radiative decay, the excited states can decay via intersystem crossing to the metastable states. Since these have a lifetime of \SIrange{0.2}{3}{\micro\second},\cite{liuSiliconVacancyCenters2024} much longer than the excitation pulse, we treat them as a sink during the pulse, so the emitter cannot be re-excited. Their return to the ground state between the two optical pulses is considered in the next section.
We assume the laser drives the emitter directly, perpendicular to the PhCC mode, so the laser and the PhCC do not interact. In the rotating frame of the driving laser and within the rotating-wave approximation, we get:
\begin{equation}
H(t) = \frac{\Omega(t)}{2}\left(\ket{e_1}\bra{g_1} + \ket{e_2}\bra{g_2} + h.c.\right) + \Delta\ket{e_1}\bra{e_1},
\end{equation}
assuming equal dipole moments for both transitions, as the radiative decay rates are equal.\cite{liuSiliconVacancyCenters2024} Decay is described by two jump operators per transition. Radiative decay, $L_j = \sqrt{\Gamma_{{\rm r},j}}\ket{g_j}\bra{e_j}$ conserves the spin, while $M_j = \sqrt{\Gamma_{{\rm ICS}, j}}\ket{m}\bra{e_j}$ describe the transfer to the metastable states $\ket{m}$. The total decay rate $\Gamma_j = \Gamma_{{\rm r},j} + \Gamma_{{\rm ICS}, j} = (1 + C_j)/\tau_i$ determines the excited-state lifetime, with bare lifetimes $\tau_{1} = \SI{6.1}{\nano\second}$ and $\tau_{2} = \SI{11.3}{\nano\second}$ of the A1 and A2 transitions, respectively.\cite{liuSiliconVacancyCenters2024} The PhCC enhances only the radiative decay channel, while the intersystem-crossing rate is unaffected. The Lindblad master equation describes the temporal evolution of the density matrix:
\begin{align}
\label{eq:lindblad}
    \dot\rho = -i[H(t), \rho]& + \sum_{j}\left(L_j\rho L_j^\dagger - \tfrac{1}{2}\{L_j^\dagger L_j, \rho\}\right)\notag\\& + \sum_{j}\left(M_j\rho M_j^\dagger - \tfrac{1}{2}\{M_j^\dagger M_j, \rho\}\right).
\end{align}
In our model, neither $H(t)$ nor the jump operators couple the two spin states, so each spin state evolves as an independent two-level system with a sink. To obtain the ZPL detection probability, we therefore start in the target spin state $\rho(0) = \ket{g_2}\bra{g_2}$.

The optical excitation is modelled by a Gaussian pulse $\Omega(t) = \Omega_{\pi} e^{-t^2/2\sigma^2}$ where $\Omega_{\pi} = \pi/(\sigma\sqrt{2\pi})$ is selected to give a resonant $\pi$-pulse to the target transition. We set the detection gate to open at $t_{\rm gate} = 3\sigma$, by which time the laser intensity has reduced to $10^{-4}$ of its maximum. We assume that the remaining laser-pulse suppression comes from spatial and polarisation filtering. \cite{bernienHeraldedEntanglementSolidstate2013} Decays before $t_{\rm gate}$ are rejected along with the scattered laser light, while the population remaining in the excited state at $t_{\rm gate}$ decays inside the detection window. We keep the pulse shape, $\Omega_{\pi}$ and $t_{\rm gate}$ fixed throughout this work. Optimising these could further improve performance, depending on the achievable laser suppression. The probability that a node is in $\ket{e_2}$ and subsequently emits a ZPL photon into the waveguide after the gate is therefore:
\begin{equation}
    \etazpl = \betae \rho_{\rm 2,ee}(t_{\rm gate}),
\end{equation}
with $\rho_{\rm 2,ee} = \bra{e_2}\rho\ket{e_2}$. The resulting $\etazpl$ as a function of pulse FWHM and $\qext$ is shown in \subfigref{fig:detection_prob}{e} and numerical details are given in \SIref{subsec:supp_numerical_details}.

The reduction in $\rho_{\rm 2,ee}(t_{\rm gate})$ for longer pulses and larger $\qext$ (higher $C$, shorter $\tauc$) originates from spontaneous emission during the excitation pulse. The highest $\etazpl \approx 0.40$ is achieved for the shortest pulses. However, these pulses also excite the unwanted transition, and this effect becomes more prominent at larger $\qext$ as the transitions broaden. Together with re-excitation of the target transition, this off-resonant excitation limits the Bell-state fidelity, as we show next.

\subsection{Entanglement fidelity}
In the Barrett-Kok scheme, both nodes are prepared in $(\ket{g_1} + \ket{g_2})/\sqrt{2}$ and excited in two rounds, with a microwave $\pi$ pulse in between to flip the spin state. A successful herald requires exactly one detector click in each round. The $\ket{g_2}$ component is on resonance with the laser and produces the wanted photon. The $\ket{g_1}$ component can be excited off-resonantly, leading to unwanted decay. Each node can therefore degrade the heralded state by dephasing the spin state through additional decay or producing a false herald. Here, we also treat the metastable states as a sink, but estimate the probability that a shelved emitter returns to the correct ground state before the second round and causes a false herald.

To quantify these errors, we adopt a photon-counting formalism\cite{srinivasPhotonCountingProbabilities1981} that resolves the master-equation dynamics according to the number of decay events before ($n$) and after ($m$) the detection gate. For spin component $j \in \{1,2\}$, initialized in $\rho_j(0) = \ket{g_j}\bra{g_j}$, the conditional density matrices $\rho_j^{(n,m)}$ evolve as:
\begin{equation}
\label{eq:counting}
    \dot\rho_j^{(n,m)} = \mathcal{D}_j\rho_j^{(n,m)} + L_j \rho_j^{(n-1,m)} L_j^{\dagger} + M_j\rho_j^{(n-1,m)}M_j^{\dagger},
\end{equation}
for $t < t_{\rm gate}$, with $\mathcal{D}_j\rho = -i[H,\rho] - \frac{1}{2}\{L_j^{\dagger} L_j + M_j^{\dagger} M_j, \rho\}$ and $\rho_j^{(-1,m)} = 0$. After the gate opens ($t > t_{\rm gate}$), decay events increment $m$ rather than $n$. Decay after the gate gives a click with probability $\betae$. Summing over all decay numbers recovers the standard Lindblad evolution of \autoref{eq:lindblad}. 

The resulting probabilities $P_j(n,m) = \mathrm{Tr} \rho_j^{(n,m)}(t_{\rm end})$ are used to obtain the error probabilities per node and per round, conditioned on a detected herald (\SIref{subsec:supp_entanglement_fidelity}). We define $p_{\rm de}^{\rm b}$ as the probability that the wanted, bright $\ket{g_2}$ component decayed more than once ($n+m \geq 2$), and $p_{\rm de}^{\rm d}$ as the probability that the unwanted, dark $\ket{g_1}$ component decayed at least once without being detected ($n+m \geq 1$, no click). Both processes leak spin-state information to the environment and therefore dephase the entangled state, with combined probability $p_{\rm de} = 1 - (1 - p_{\rm de}^{\rm b})(1 - p_{\rm de}^{\rm d})$. The off-resonant false-herald fraction is given by $p_{\rm off} = q/(p+q)$, with $p$ ($q$) the click probability of the $\ket{g_2}$ ($\ket{g_1}$) transition  (\SIref{subsec:supp_entanglement_fidelity}). We also estimate the population that decays from the metastable states back to the ground state before the second round, which yields the spin-flip contribution $p_{\rm sf}$ to the false heralds (\SIref{sec:SI_spinflips}).

We map the probabilities $p_{\rm de}$ and $p_{\rm off}$ onto the Bell-state fidelity with the error model described in Waas et al. \cite{waasTinVacancyCenterDiamond2026} to which we add $p_{\rm sf}$. To study the design trade-off set by the PhCC and the excitation pulse in isolation, we include only these errors. We leave out photon distinguishability, spectral diffusion, microwave-pulse errors, spin-initialisation errors, and detector dark counts, as they are experiment specific and not intrinsic to the PhCC device. Microwave-pulse errors are cavity-independent, so these errors lower $F$ by a constant amount. 
For short-distance entanglement generation, fiber losses are small and with superconducting nanowire detectors and detection windows of tens of \SI{}{\nano\second}, $\etazpl \gg p_{\rm dc}$, so detector dark counts are negligible. The other two errors push the optimum in opposite directions. A higher $C$ broadens the transition relative to spectral diffusion and can thereby improve photon indistinguishability.\cite{grangeCavityFunneledGenerationIndistinguishable2015} Quantifying this effect requires the spectral diffusion and pure dephasing rates of $\vtwo$ centers in the \cav, which may differ from other nanophotonic structures \cite{babinFabricationNanophotonicWaveguide2022,vandestolpeCheckprobeSpectroscopyLifetimelimited2025} and is left for future work. Spin initialisation through spin-selective optical pumping can disfavour higher $C$ because spin selectivity decreases as the lifetime shortens, lowering fidelity. Since these errors can only lower the fidelity, the values reported here are upper bounds.

\subfigref{fig:detection_prob}{f} shows the resulting Bell-state fidelity $F$. For short pulses, the large spectral bandwidth excites the unwanted transition. This produces false heralds and undetected decays of the $\ket{g_1}$ component, which strongly reduces the fidelity. For longer pulses, the fidelity is limited by re-excitation of the target transition (see \SIref{subsec:supp_entanglement_fidelity} for a breakdown of the individual contributions). Reducing $\qext$ increases the excited-state lifetime $\tau_{\rm C}$ and thereby suppresses both error mechanisms. However, the fidelity improvement comes at the expense of lower $\etazpl$ and thus lower entanglement success probability. Below $\qext \approx \num{1e3}$, the fidelity stops improving because spin flips via the metastable states starts to become a significant error source.  
For example, for $F \geq 0.95$, the highest $\etazpl \approx 0.35$ is reached for $\qext \approx \num{4.0e3}$ and a pulse FWHM of \SI{0.96}{\nano\second}, well within the range of $\qext$ we fabricated (\subfigref{fig:fabrication_pcc}{g}). Improving $\qint$ and $\zetatot$ increases the achievable success probability, as expected, but leaves the optimal pulse duration of $\sim$\SI{1}{\nano\second} largely unchanged (\SIref{subsec:supp_param_sweep}). A higher $\zetatot$ requires a lower $\qext$ to maintain the same fidelity, whereas a higher $\qint$ barely shifts the optimal $\qext$. Since $\qext$ agrees well with simulations, the PhCC can be fabricated for the operating point that a given network application requires.

\subsection*{Discussion}
\noindent In this work, we designed \cavs for the $\vtwo$ center in c-plane 4H-SiC, and developed a reproducible thin-film fabrication method. The measured external quality factors follow the design over nearly two orders of magnitude, while the measured intrinsic quality factor remains around \num{1.7e4}. The cavity outcoupling can therefore be chosen in the design and reliably achieved in fabrication. Using these measured values, we simulated the success probability and Bell-state fidelity of the Barrett-Kok scheme as a function of $\qext$ and pulse duration. For a fidelity of at least 0.95, the protocol success probability ($\frac{1}{2}\etazpl^2$) reaches $0.062$ per attempt at $\qext \approx \num{4.0e3}$ and a FWHM of \SI{0.96}{\nano\second}. This $\qext$ is lower than the value of \num{6.4e3} that maximises photon collection, as the optimum favours lower cooperativity, which suppresses both re-excitation and off-resonant excitation. For comparison, placing a $\vtwo$ center in a solid immersion lens (SIL) without Purcell enhancement and a collection efficiency of $\eta_{col} = \SI{10}{\percent}$\cite{fangExperimentalGenerationSpinPhoton2024} results in ZPL detection probability of $\eta_{\rm col}\,\eta_{\rm t}\,\eta_{\rm DWF}\,\eta_{\rm QE} \approx \SI{0.5}{\percent}$, with a time-filtering efficiency $\eta_{\rm t} \approx 0.9$. Its success probability will be limited to \num{1e-5}, more than three orders of magnitude lower than with the \cav.

Ultimately, the fidelity constraint is set by two ratios: the pulse FWHM-length should be short relative to $\tauc$ to prevent re-excitation, yet long relative to $1/\Delta$ to avoid driving the unwanted transition. The regime $1/\Delta \ll \mathrm{FWHM} \ll \tauc$ becomes tighter as the cooperativity rises. For cavities with a linewidth larger than $\Delta$, as considered here, $\Delta\cdot\tauc$ is therefore the key figure of merit for the achievable combination of success probability and fidelity. Optical pulse shaping or cavities with linewidths on the order of $\Delta$ (higher $\qtot$, larger mode volume) could relax this constraint.

Looking beyond emission-based protocols, reflection-based schemes entangle remote spins by reflecting weak coherent pulses or single photons from the PhCC.\cite{knautEntanglementNanophotonicQuantum2024,beukersRemoteEntanglementProtocolsStationary2024} These schemes only weakly excite the emitter and thus avoid double excitation, but other errors may limit fidelity, such as multi-photon components and spin-dependent losses. Determining the PhCC parameters that optimise these schemes for the $\vtwo$ center requires a different model and is an interesting direction for future work. 

The results presented here establish the methods to design and create nano-beam photonic-crystal cavities optimized for entanglement generation using the $\vtwo$ center in c-plane SiC.  A key additional requirement is to reliably integrate coherent $\vtwo$ centers into the fabricated \cavs, for example, by ion implantation \cite{babinFabricationNanophotonicWaveguide2022,schröderScalableFocusedIon2017} or laser writing.\cite{feijeLaserinducedCreationCoherent2026} An open challenge is to realise stable coherent optical emission of V2 centers in such PhCCs. Potential paths include mitigating spectral diffusion by surface engineering,\cite{liuSingleSelfAssembledInAs2018, islamSurfacePassivationNarrowing2026, schwarbergImpactSurfaceTreatment2026} by heralding on-resonance excitation, \cite{vandestolpeCheckprobeSpectroscopyLifetimelimited2025} or by investigating p-i-n junctions or diodes to control the charge environment.\cite{andersonElectricalOpticalControl2019,schellerQuantumenhancedElectricField2025} When combined with spectrally stable emitters, the PhCCs demonstrated here provide a path towards larger-scale quantum networks with fast entanglement rates based on SiC. 

\section*{Methods}

\subsection*{Sample preparation}
Fabrication was performed on a smart-cut High-Purity Semi-Insulating (HPSI) SiC-on-insulator (SiCOI) substrate (Shanghai Famous Trade Co.\ Ltd., Model No\.: SAB6S6113M-S06), comprising a \SI{320}{\nano\meter} SiC device layer on a \SI{3039}{\nano\meter} buried oxide, on a \SI{100}{\milli\meter} (4") carrier wafer.\cite{SiConInsulatorSiCOISubstrates} HSQ was provided by EM Resist LTD and stored in liquid nitrogen. Electron-beam lithography was done on the Raith EBPG5200+ (100 keV). Etching was performed with the Oxford Instruments Plasmalab 100 ICP.

\subsection*{Experimental setup}
All experiments are performed using a home-built optical setup at room temperature, 
schematically illustrated in \SIref{subsec:supp_optical_setup}. A tunable resonant 
laser is frequency-locked to a wavemeter and its power is controlled 
by a variable optical attenuator. A broadband supercontinuum laser is used to probe the initial spectral response of the cavities. Both lasers can be directed either into a free-space path, where they are focused onto the sample through a high-NA objective with $\lambda/4$ polarisation control, or into a fiber path where a tapered fiber (mounted on an XYZ positioning stage) is coupled to the SiC tapered waveguides. Light is detected by an avalanche photodiode (APD) or a spectrometer (spectral resolution \SI{0.033}{\nano\meter}). Imaging of the sample is enabled by a white-light LED and a camera via a pellicle beamsplitter. Coarse experimental timing (\SI{1}{\micro\second} resolution) and photon counting are managed by a microcontroller.  All data were taken using the QMI Python package.\cite{ervastiQMIQuantumMeasurement2026} Further details are provided in \SIref{subsec:supp_optical_setup}.

\section*{Data availability}
All data underlying the study will be made available on 4TU.ResearchData.
\section*{Code availability}
Code used to operate the experiments is available on request.
\section*{AI use disclosure}
During the preparation of this manuscript, the authors used Opus 5.5 (Anthropic) to support text refinement and code writing to produce the figures. The same model also supported literature search, computational efficiency of the numerical simulations and organisation of the data repository. The authors reviewed, validated, and critically assessed all AI-assisted outputs.

\section*{Acknowledgements}
We thank Nina Codreanu, Julia Breevoord, Leonardo Wienhoven, David van Driel, and Roald van der Kolk for discussions on device fabrication, and the staff of the Kavli Nanolab Delft for technical support and assistance with cleanroom processing. We thank Simon Gröblacher for providing the smart-cut wafer material and Xiong Yao for discussions and assistance with fabrication. We thank Tim Turan for discussions on the fidelity simulations and Lin Jin for feedback on the manuscript. We thank Nico Albert and Tim Hiep for designing and machining parts for the setup, Henri Ervasti, Pieter Botma and Ravi Budhrani for software support and development, Régis Méjard and Hitham Mahmoud Amin for optical and safety support, Siebe Visser, Vinod Narain, Erik van der Wiel, Jason Mensigh and Olaf Benningshof for general technical support.

This research was supported by the Quantum Internet Alliance through the European Union’s Horizon Europe program grant agreement No. 101102140 - QIA Phase 1. This project has received funding from the European Research Council (ERC) under the European Union’s Horizon 2020 research and innovation programme (grant agreement No. 852410). This work was supported by the Dutch National Growth Fund (NGF), as part of the Quantum Delta NL programme. This work is part of the research programme NWA-ORC with project number NWA.1160.18.208, which is (partly) financed by the Dutch Research Council (NWO). This publication is part of the project with file number VI.C.252.141 of the research programme VICI which is (partly) financed by the Dutch Research Council (NWO) under the grant ID https://doi.org/10.61686/VMXSY51981. This research is supported by Regierung von Mittelfranken, grant RMF-SG20-3410-7-3-3.

\section*{Author contributions}
GMT, LJF, KTS, and DBR performed full-device simulations, building on the preliminary work of SJHL and GvdS. GMT developed the fabrication flow. GMT and SAL performed the PEC calibrations and HSQ developer measurements. KTS and GMT performed the PhCC characterisation measurements. GMT and LJF performed the entanglement success probability and fidelity simulations. LJF, GMT, KTS, DBR and TM built the experimental apparatus. MH and PB developed the silicon-carbide-on-insulator using bonding, grinding, and polishing for samples used during the development of the fabrication flow. GMT, LJF, KTS, and THT wrote the manuscript with input from all authors. THT supervised the project.

\section*{Competing interests}
The authors declare no competing interests.

\bibliography{SiC_Nanophotonic_Paper}

@article{korberFluorescenceEnhancementSingle2024,
	title = {Fluorescence {Enhancement} of {Single} {V2} {Centers} in a {4H}-{SiC} {Cavity} {Antenna}},
	volume = {24},
	issn = {1530-6984},
	url = {https://doi.org/10.1021/acs.nanolett.4c02162},
	doi = {10.1021/acs.nanolett.4c02162},
	number = {30},
	urldate = {2026-11-06},
	journal = {Nano Letters},
	author = {Körber, Jonathan and Heiler, Jonah and Fuchs, Philipp and Flad, Philipp and Hesselmeier, Erik and Kuna, Pierre and Ul-Hassan, Jawad and Knolle, Wolfgang and Becher, Christoph and Kaiser, Florian and Wrachtrup, Jörg},
	month = jul,
	year = {2024},
	pages = {9289--9295},
}

@article{hessenauerCavityEnhancementV22025,
	title = {Cavity enhancement of {V2} centers in {4H}-{SiC} with a fiber-based {Fabry}–{Perot} microcavity},
	volume = {3},
	issn = {2837-6714},
	url = {https://opg.optica.org/opticaq/abstract.cfm?uri=opticaq-3-2-175},
	doi = {10.1364/OPTICAQ.557206},
	number = {2},
	urldate = {2026-11-06},
	journal = {Optica Quantum},
	publisher = {Optica Publishing Group},
	author = {Hessenauer, Jannis and Körber, Jonathan and Ghezellou, Misagh and Ul-Hassan, Jawad and Astakhov, Georgy V. and Knolle, Wolfgang and Wrachtrup, Jörg and Hunger, David},
	month = apr,
	year = {2025},
	pages = {175--181},
}

@article{soPurcellEnhancementSpin2024,
	title = {Purcell {Enhancement} and {Spin} {Spectroscopy} of {Silicon} {Vacancy} {Centers} in {Silicon} {Carbide} {Using} an {Ultrasmall} {Mode}-{Volume} {Plasmonic} {Cavity}},
	volume = {24},
	issn = {1530-6984},
	url = {https://doi.org/10.1021/acs.nanolett.4c03233},
	doi = {10.1021/acs.nanolett.4c03233},
	number = {37},
	urldate = {2026-11-05},
	journal = {Nano Letters},
	author = {So, Jae-Pil and Luo, Jialun and Choi, Jaehong and McCullian, Brendan and Fuchs, Gregory D.},
	month = sep,
	year = {2024},
	pages = {11669--11675},
}

@article{bracherSelectivePurcellEnhancement2017,
	title = {Selective {Purcell} enhancement of two closely linked zero-phonon transitions of a silicon carbide color center},
	volume = {114},
	url = {https://www.pnas.org/doi/abs/10.1073/pnas.1704219114},
	doi = {10.1073/pnas.1704219114},
	number = {16},
	urldate = {2026-11-05},
	journal = {Proceedings of the National Academy of Sciences},
	publisher = {Proceedings of the National Academy of Sciences},
	author = {Bracher, David O. and Zhang, Xingyu and Hu, Evelyn L.},
	month = apr,
	year = {2017},
	pages = {4060--4065},
}

@article{dicioccioSiliconCarbideInsulator1997,
	series = {E-{MRS} 1996 {Spring} {Meeting}, {Symposium} {A}: {High} {Temperature} {Electronics}: {Materials}, {Devices} and {Applications}},
	title = {Silicon carbide on insulator formation by the {Smart}-{Cut}® process},
	volume = {46},
	issn = {0921-5107},
	url = {https://www.sciencedirect.com/science/article/pii/S0921510796020041},
	doi = {10.1016/S0921-5107(96)02004-1},
	number = {1},
	urldate = {2026-11-02},
	journal = {Materials Science and Engineering: B},
	author = {Di Cioccio, L. and Letertre, F. and Le Tiec, Y. and Papon, A. M. and Jaussaud, C. and Bruel, M.},
	month = apr,
	year = {1997},
	pages = {349--356},
}

@article{wangHighQMicroresonators4Hsiliconcarbideoninsulator2021,
	title = {High-{Q} microresonators on {4H}-silicon-carbide-on-insulator platform for nonlinear photonics},
	volume = {10},
	copyright = {2021 The Author(s)},
	issn = {2047-7538},
	url = {https://www.nature.com/articles/s41377-021-00584-9},
	doi = {10.1038/s41377-021-00584-9},
	language = {en},
	number = {1},
	urldate = {2026-11-02},
	journal = {Light: Science \& Applications},
	publisher = {Nature Publishing Group},
	author = {Wang, Chengli and Fang, Zhiwei and Yi, Ailun and Yang, Bingcheng and Wang, Zhe and Zhou, Liping and Shen, Chen and Zhu, Yifan and Zhou, Yuan and Bao, Rui and Li, Zhongxu and Chen, Yang and Huang, Kai and Zhang, Jiaxiang and Cheng, Ya and Ou, Xin},
	month = jul,
	year = {2021},
	pages = {139},
}

@article{schwarbergImpactSurfaceTreatment2026,
	title = {Impact of {Surface} {Treatment} on {Noise} in {PL} {Measurements} of {Silicon} {Vacancies} in {4H}-{SiC} {Lateral} {PIN}-{Diodes}},
	volume = {26},
	issn = {1530-6984},
	url = {https://doi.org/10.1021/acs.nanolett.6c00646},
	doi = {10.1021/acs.nanolett.6c00646},
	number = {20},
	urldate = {2026-10-26},
	journal = {Nano Letters},
	author = {Schwarberg, Jannik H. and Magerl, Fabian and Beuer, Susanne and May, Alexander and Gobert, Christian and Siebert, Martin and Miersch, Christian and Möller, Heino and Knolle, Wolfgang and Luo, Chihang and Dick, Jan F. and Beyer, Franziska C. and Rommel, Mathias and Schulze, Jörg},
	month = may,
	year = {2026},
	pages = {6567--6575},
}

@article{liuSingleSelfAssembledInAs2018,
	title = {Single {Self}-{Assembled} \${\textbackslash}mathrm\{{InAs}\}/{\textbackslash}mathrm\{{GaAs}\}\$ {Quantum} {Dots} in {Photonic} {Nanostructures}: {The} {Role} of {Nanofabrication}},
	volume = {9},
	shorttitle = {Single {Self}-{Assembled} \${\textbackslash}mathrm\{{InAs}\}/{\textbackslash}mathrm\{{GaAs}\}\$ {Quantum} {Dots} in {Photonic} {Nanostructures}},
	url = {https://link.aps.org/doi/10.1103/PhysRevApplied.9.064019},
	doi = {10.1103/PhysRevApplied.9.064019},
	number = {6},
	urldate = {2026-10-26},
	journal = {Physical Review Applied},
	publisher = {American Physical Society},
	author = {Liu, Jin and Konthasinghe, Kumarasiri and Davanço, Marcelo and Lawall, John and Anant, Vikas and Verma, Varun and Mirin, Richard and Nam, Sae Woo and Song, Jin Dong and Ma, Ben and Chen, Ze Sheng and Ni, Hai Qiao and Niu, Zhi Chuan and Srinivasan, Kartik},
	month = jun,
	year = {2018},
	pages = {064019},
}

@misc{islamSurfacePassivationNarrowing2026,
	title = {Surface passivation for narrowing optical linewidth of silicon {T} centers in nanophotonic devices},
	url = {http://arxiv.org/abs/2608.09904},
	doi = {10.48550/arXiv.2608.09904},
	urldate = {2026-10-26},
	publisher = {arXiv},
	author = {Islam, Fariba and Lee, Chang-Min and Kim, Kyu-Young and Fischer, Sorah and Purkayastha, Purbita and Alizadehherfati, Amirehsan and Waks, Edo},
	month = aug,
	year = {2026},
	note = {arXiv:2608.09904 [quant-ph]},
}

@article{schellerQuantumenhancedElectricField2025,
	title = {Quantum-enhanced electric field mapping within semiconductor devices},
	volume = {24},
	url = {https://link.aps.org/doi/10.1103/pv13-vgcw},
	doi = {10.1103/pv13-vgcw},
	number = {1},
	urldate = {2026-10-26},
	journal = {Physical Review Applied},
	publisher = {American Physical Society},
	author = {Scheller, D. and Hrunski, F. and Schwarberg, J.H. and Knolle, W. and Soykal, {\"O}.O. and Udvarhelyi, P. and Narang, P. and Weber, H.B. and Hollendonner, M. and Nagy, R.},
	month = jul,
	year = {2025},
	pages = {014036},
}

@article{abulnagaDesignFabricationRobust2025,
  title = {Design and Fabrication of Robust Hybrid Photonic Crystal Cavities},
  author = {Abulnaga, Alex and Karg, Sean and Mukherjee, Sounak and Gupta, Adbhut and Baldwin, Kirk W. and Pfeiffer, Loren N. and de Leon, Nathalie P.},
  year = 2025,
  month = jun,
  journal = {Nanophotonics},
  volume = {14},
  number = {11},
  pages = {1927--1937},
  publisher = {De Gruyter},
  issn = {2192-8614},
  doi = {10.1515/nanoph-2024-0500},
  urldate = {2026-07-06},
  copyright = {De Gruyter expressly reserves the right to use all content for commercial text and data mining within the meaning of Section 44b of the German Copyright Act.},
  langid = {english}
}

@article{akahaneHighQPhotonicNanocavity2003,
  title = {High-{{Q}} Photonic Nanocavity in a Two-Dimensional Photonic Crystal},
  author = {Akahane, Yoshihiro and Asano, Takashi and Song, Bong-Shik and Noda, Susumu},
  year = 2003,
  month = oct,
  journal = {Nature},
  volume = {425},
  number = {6961},
  pages = {944--947},
  publisher = {Nature Publishing Group},
  issn = {1476-4687},
  doi = {10.1038/nature02063},
  urldate = {2026-09-19},
  copyright = {2003 Macmillan Magazines Ltd.},
  langid = {english}
}

@article{andersonElectricalOpticalControl2019,
  title = {Electrical and Optical Control of Single Spins Integrated in Scalable Semiconductor Devices},
  author = {Anderson, Christopher P. and Bourassa, Alexandre and Miao, Kevin C. and Wolfowicz, Gary and Mintun, Peter J. and Crook, Alexander L. and Abe, Hiroshi and Ul Hassan, Jawad and Son, Nguyen T. and Ohshima, Takeshi and Awschalom, David D.},
  year = 2019,
  month = dec,
  journal = {Science},
  volume = {366},
  number = {6470},
  pages = {1225--1230},
  publisher = {American Association for the Advancement of Science},
  doi = {10.1126/science.aax9406},
  urldate = {2026-04-02}
}

@article{asanoAnalysisExperimentalFactors2006,
  title = {Analysis of the Experimental {{Q}} Factors (\textasciitilde 1 Million) of Photonic Crystal Nanocavities},
  author = {Asano, Takashi and Song, Bong-Shik and Noda, Susumu},
  year = 2006,
  month = mar,
  journal = {Optics Express},
  volume = {14},
  number = {5},
  pages = {1996--2002},
  publisher = {Optica Publishing Group},
  issn = {1094-4087},
  doi = {10.1364/OE.14.001996},
  urldate = {2026-07-06},
  copyright = {\copyright{} 2006 Optical Society of America},
  langid = {english}
}

@article{awschalomQuantumTechnologiesOptically2018,
  title = {Quantum Technologies with Optically Interfaced Solid-State Spins},
  author = {Awschalom, David D. and Hanson, Ronald and Wrachtrup, J{\"o}rg and Zhou, Brian B.},
  year = 2018,
  month = sep,
  journal = {Nature Photonics},
  volume = {12},
  number = {9},
  pages = {516--527},
  publisher = {Nature Publishing Group},
  issn = {1749-4893},
  doi = {10.1038/s41566-018-0232-2},
  urldate = {2025-04-30},
  copyright = {2018 Springer Nature Limited},
  langid = {english}
}

@article{babinFabricationNanophotonicWaveguide2022,
  title = {Fabrication and Nanophotonic Waveguide Integration of Silicon Carbide Colour Centres with Preserved Spin-Optical Coherence},
  author = {Babin, Charles and St{\"o}hr, Rainer and Morioka, Naoya and Linkewitz, Tobias and Steidl, Timo and W{\"o}rnle, Raphael and Liu, Di and Hesselmeier, Erik and Vorobyov, Vadim and Denisenko, Andrej and Hentschel, Mario and Gobert, Christian and Berwian, Patrick and Astakhov, Georgy V. and Knolle, Wolfgang and Majety, Sridhar and Saha, Pranta and Radulaski, Marina and Son, Nguyen Tien and {Ul-Hassan}, Jawad and Kaiser, Florian and Wrachtrup, J{\"o}rg},
  year = 2022,
  month = jan,
  journal = {Nature Materials},
  volume = {21},
  number = {1},
  pages = {67--73},
  publisher = {Nature Publishing Group},
  issn = {1476-4660},
  doi = {10.1038/s41563-021-01148-3},
  urldate = {2023-02-02},
  copyright = {2021 The Author(s), under exclusive licence to Springer Nature Limited},
  langid = {english}
}

@article{barrettEfficientHighfidelityQuantum2005,
  title = {Efficient High-Fidelity Quantum Computation Using Matter Qubits and Linear Optics},
  author = {Barrett, Sean D.},
  year = 2005,
  journal = {Physical Review A},
  volume = {71},
  number = {6},
  doi = {10.1103/PhysRevA.71.060310}
}

@article{bernienHeraldedEntanglementSolidstate2013,
  title = {Heralded Entanglement between Solid-State Qubits Separated by Three Metres},
  author = {Bernien, H. and Hensen, B. and Pfaff, W. and Koolstra, G. and Blok, M. S. and Robledo, L. and Taminiau, T. H. and Markham, M. and Twitchen, D. J. and Childress, L. and Hanson, R.},
  year = 2013,
  month = may,
  journal = {Nature},
  volume = {497},
  number = {7447},
  pages = {86--90},
  publisher = {Nature Publishing Group},
  issn = {1476-4687},
  doi = {10.1038/nature12016},
  urldate = {2026-07-06},
  copyright = {2013 Springer Nature Limited},
  langid = {english}
}

@article{beukersRemoteEntanglementProtocolsStationary2024,
  title = {Remote-{{Entanglement Protocols}} for {{Stationary Qubits}} with {{Photonic Interfaces}}},
  author = {Beukers, Hans K.C. and Pasini, Matteo and Choi, Hyeongrak and Englund, Dirk and Hanson, Ronald and Borregaard, Johannes},
  year = 2024,
  month = mar,
  journal = {PRX Quantum},
  volume = {5},
  number = {1},
  pages = {010202},
  publisher = {American Physical Society},
  doi = {10.1103/PRXQuantum.5.010202},
  urldate = {2026-07-02}
}

@article{boppSawfishPhotonicCrystal2024,
  title = {`{{Sawfish}}' {{Photonic Crystal Cavity}} for {{Near-Unity Emitter}}-to-{{Fiber Interfacing}} in {{Quantum Network Applications}}},
  author = {Bopp, Julian M. and Plock, Matthias and Turan, Tim and Pieplow, Gregor and Burger, Sven and Schr{\"o}der, Tim},
  year = 2024,
  journal = {Advanced Optical Materials},
  volume = {12},
  number = {13},
  pages = {2301286},
  issn = {2195-1071},
  doi = {10.1002/adom.202301286},
  urldate = {2026-07-02},
  copyright = {\copyright{} 2023 The Authors. Advanced Optical Materials published by Wiley-VCH GmbH},
  langid = {english}
}

@article{borregaardQuantumNetworksDeterministic2019,
  title = {Quantum {{Networks}} with {{Deterministic Spin}}--{{Photon Interfaces}}},
  author = {Borregaard, Johannes and S{\o}rensen, Anders S{\o}ndberg and Lodahl, Peter},
  year = 2019,
  journal = {Advanced Quantum Technologies},
  volume = {2},
  number = {5-6},
  pages = {1800091},
  issn = {2511-9044},
  doi = {10.1002/qute.201800091},
  urldate = {2026-10-14},
  langid = {english}
}

@article{burekFiberCoupledDiamondQuantum2017,
  title = {Fiber-{{Coupled Diamond Quantum Nanophotonic Interface}}},
  author = {Burek, Michael J. and Meuwly, Charles and Evans, Ruffin E. and Bhaskar, Mihir K. and Sipahigil, Alp and Meesala, Srujan and Machielse, Bartholomeus and Sukachev, Denis D. and Nguyen, Christian T. and Pacheco, Jose L. and Bielejec, Edward and Lukin, Mikhail D. and Lon{\v c}ar, Marko},
  year = 2017,
  month = aug,
  journal = {Physical Review Applied},
  volume = {8},
  number = {2},
  pages = {024026},
  publisher = {American Physical Society},
  doi = {10.1103/PhysRevApplied.8.024026},
  urldate = {2026-07-02}
}

@article{casterQuantifyingReactionSpread2010,
  title = {Quantifying Reaction Spread and X-Ray Exposure Sensitivity in Hydrogen Silsesquioxane Latent Resist Patterns with x-Ray Spectromicroscopy},
  author = {Caster, Allison G. and Kowarik, Stefan and Schwartzberg, Adam M. and Leone, Stephen R. and Tivanski, Alexei and Gilles, Mary K.},
  year = 2010,
  month = nov,
  journal = {Journal of Vacuum Science \& Technology B},
  volume = {28},
  number = {6},
  pages = {1304--1313},
  issn = {2166-2746},
  doi = {10.1116/1.3514124},
  urldate = {2026-10-12}
}

@phdthesis{chanLaserCoolingOptomechanical2012,
  title = {Laser {{Cooling}} of an {{Optomechanical Crystal Resonator}} to {{Its Quantum Ground State}} of {{Motion}}},
  author = {Chan, Jasper},
  year = 2012,
  month = may,
  doi = {10.7907/ZRFK-2W24},
  urldate = {2026-09-19},
  collaborator = {{IQIM} and {Institute for Quantum Information and Matter}},
  copyright = {No commercial reproduction, distribution, display or performance rights in this work are provided.},
  langid = {english},
  school = {California Institute of Technology}
}

@book{chrostowskiSiliconPhotonicsDesign2015,
  title = {Silicon {{Photonics Design}}: {{From Devices}} to {{Systems}}},
  shorttitle = {Silicon {{Photonics Design}}},
  author = {Chrostowski, Lukas and Hochberg, Michael},
  year = 2015,
  month = mar,
  publisher = {Cambridge University Press},
  googlebooks = {sJQSBwAAQBAJ},
  isbn = {978-1-316-24089-2},
  langid = {english}
}

@article{codreanuAboveUnityCoherentCooperativity2026,
  title = {Above-{{Unity Coherent Cooperativity}} of {{Tin-Vacancy Centers}} in {{Diamond Photonic Crystal Cavities}}},
  author = {Codreanu, Nina and Turan, Tim and Bedialauneta Rodriguez, Daniel and Pasini, Matteo and {de Santis}, Lorenzo and Ruf, Maximilian and Primavera, Christian F. and Wienhoven, Leonardo G. C. and Smulders, Caroline E. and Gröblacher, Simon and Hanson, Ronald},
  year = 2026,
  month = jun,
  journal = {Physical Review X},
  volume = {16},
  number = {2},
  pages = {021060},
  publisher = {American Physical Society},
  doi = {10.1103/z514-v4n6},
  urldate = {2026-11-03}
}

@book{cohen-tannoudjiAtomPhotonInteractionsBasic2024,
  title = {Atom-{{Photon Interactions}}: {{Basic Processes}} and {{Applications}}},
  shorttitle = {Atom-{{Photon Interactions}}},
  author = {{Cohen-Tannoudji}, Claude and {Dupont-Roc}, Jacques and Grynberg, Gilbert},
  year = 2024,
  month = nov,
  publisher = {John Wiley \& Sons},
  googlebooks = {2KlbEQAAQBAJ},
  isbn = {978-3-527-41446-8},
  langid = {english}
}

@manual{comsolabCOMSOLMultiphysics2026,
  type = {Manual},
  title = {{{COMSOL}} Multiphysics\textregistered},
  author = {{COMSOL AB}},
  year = 2026,
  address = {Stockholm, Sweden},
  institution = {COMSOL AB}
}

@article{ervastiQMIQuantumMeasurement2026,
  title = {{{QMI}} - {{Quantum Measurement Infrastructure}}, a {{Python}} 3 Framework for Controlling Laboratory Equipment},
  author = {Ervasti, Henri and Botma, Pieter and Visser, Ludo and {te Raa}, Ingmar and Budhrani, Ravi and {van Rantwijk}, Joris and Cadot, Sidney and Vermeltfoort, Jenny and Pompili, Matteo and Stolk, Arian and Weaver, Matthew and {van der Enden}, Kian and {de Leeuw Duarte}, Dennis and Teng, Marianne and {van Zwieten}, Joris and Grooteman, Fer},
  year = 2026,
  month = feb,
  journal = {4TU.ResearchData},
  doi = {10.4121/6d39c6db-2f50-4a49-ad60-5bb08f40cb52.V2},
  urldate = {2026-03-23},
  collaborator = {{TU Delft, Qutech Advanced Research Centre} and {TNO}},
  copyright = {MIT License},
  howpublished = {4TU.ResearchData},
  langid = {english}
}

@article{fangExperimentalGenerationSpinPhoton2024,
  title = {Experimental {{Generation}} of {{Spin-Photon Entanglement}} in {{Silicon Carbide}}},
  author = {Fang, Ren-Zhou and Lai, Xiao-Yi and Li, Tao and Su, Ren-Zhu and Lu, Bo-Wei and Yang, Chao-Wei and Liu, Run-Ze and Qiao, Yu-Kun and Li, Cheng and He, Zhi-Gang and Huang, Jia and Li, Hao and You, Li-Xing and Huo, Yong-Heng and Bao, Xiao-Hui and Pan, Jian-Wei},
  year = 2024,
  month = apr,
  journal = {Physical Review Letters},
  volume = {132},
  number = {16},
  pages = {160801},
  publisher = {American Physical Society},
  doi = {10.1103/PhysRevLett.132.160801},
  urldate = {2026-09-27}
}

@article{fanTemporalCoupledmodeTheory2003,
  title = {Temporal Coupled-Mode Theory for the {{Fano}} Resonance in Optical Resonators},
  author = {Fan, Shanhui and Suh, Wonjoo and Joannopoulos, J. D.},
  year = 2003,
  month = mar,
  journal = {JOSA A},
  volume = {20},
  number = {3},
  pages = {569--572},
  publisher = {Optica Publishing Group},
  issn = {1520-8532},
  doi = {10.1364/JOSAA.20.000569},
  urldate = {2026-10-01},
  copyright = {\copyright{} 2003 Optical Society of America},
  langid = {english}
}

@article{feijeLaserInducedCreationCoherent2026,
  title = {Laser-{{Induced Creation}} of {{Coherent V2 Centers}} in {{Bulk-Grown Silicon Carbide}}},
  author = {Feije, Laurens J. and Timmer, Gerben M. and Hu, Yihong and Karababa, Rana and {van de Stolpe}, Guido L. and Martens, Tobias and Loenen, Sjoerd J. H. and Durant, Theo B. A. and Das, Antariksha and Day, Aaron M. and Hu, Evelyn L. and Taminiau, Tim H.},
  year = 2026,
  month = jul,
  journal = {Nano Letters},
  volume = {26},
  number = {28},
  pages = {9143--9150},
  issn = {1530-6984},
  doi = {10.1021/acs.nanolett.6c01807},
  urldate = {2026-11-03}
}

@article{fischerSpinphotonCorrelationsPurcellenhanced2025,
  title = {Spin-Photon Correlations from a {{Purcell}}-Enhanced Diamond Nitrogen-Vacancy Center Coupled to an Open Microcavity},
  author = {Fischer, Julius and Herrmann, Yanik and Wolfs, Cornelis F. J. and Scheijen, Stijn and Ruf, Maximilian and Hanson, Ronald},
  year = 2025,
  month = nov,
  journal = {Nature Communications},
  volume = {16},
  number = {1},
  pages = {11680},
  publisher = {Nature Publishing Group},
  issn = {2041-1723},
  doi = {10.1038/s41467-025-66722-8},
  urldate = {2026-10-01},
  copyright = {2025 The Author(s)},
  langid = {english}
}

@article{fröchPhotonicNanobeamCavities2020,
  title = {Photonic {{Nanobeam Cavities}} with {{Nanopockets}} for {{Efficient Integration}} of {{Fluorescent Nanoparticles}}},
  author = {Fr{\"o}ch, Johannes E. and Kim, Sejeong and Stewart, Connor and Xu, Xiaoxue and Du, Ziqing and Lockrey, Mark and Toth, Milos and Aharonovich, Igor},
  year = 2020,
  month = apr,
  journal = {Nano Letters},
  volume = {20},
  number = {4},
  pages = {2784--2790},
  issn = {1530-6984},
  doi = {10.1021/acs.nanolett.0c00466},
  urldate = {2026-10-16}
}

@article{galliLightScatteringFano2009,
  title = {Light Scattering and {{Fano}} Resonances in High-{{Q}} Photonic Crystal Nanocavities},
  author = {Galli, M. and Portalupi, S. L. and Belotti, M. and Andreani, L. C. and O'Faolain, L. and Krauss, T. F.},
  year = 2009,
  month = feb,
  journal = {Applied Physics Letters},
  volume = {94},
  number = {7},
  pages = {071101},
  issn = {0003-6951},
  doi = {10.1063/1.3080683},
  urldate = {2026-10-01}
}

@article{grangeCavityFunneledGenerationIndistinguishable2015,
  title = {Cavity-{{Funneled Generation}} of {{Indistinguishable Single Photons}} from {{Strongly Dissipative Quantum Emitters}}},
  author = {Grange, Thomas and Hornecker, Gaston and Hunger, David and Poizat, Jean-Philippe and G{\'e}rard, Jean-Michel and Senellart, Pascale and Auff{\`e}ves, Alexia},
  year = 2015,
  month = may,
  journal = {Physical Review Letters},
  volume = {114},
  number = {19},
  pages = {193601},
  publisher = {American Physical Society},
  doi = {10.1103/PhysRevLett.114.193601},
  urldate = {2026-10-12}
}

@article{greulUniversalApproachProcess2024,
  title = {Universal Approach for Process Optimization of Chemically Amplified Photoresists in Electron Beam Lithography},
  author = {Greul, Markus and Shoshi, Astrit and Klikovits, Jan and Martens, Stephan and Hofmann, Ulrich and Barahona, Olga and Shnirman, Benyamin and Starz, Leon and Wintrich, Patrick and Sailer, Holger},
  year = 2024,
  month = may,
  journal = {Journal of Micro/Nanopatterning, Materials, and Metrology},
  volume = {23},
  number = {2},
  pages = {024601},
  publisher = {SPIE},
  issn = {2708-8340},
  doi = {10.1117/1.JMM.23.2.024601},
  urldate = {2026-10-12},
  langid = {english}
}

@article{hensenLoopholefreeBellInequality2015,
  title = {Loophole-Free {{Bell}} Inequality Violation Using Electron Spins Separated by 1.3 Kilometres},
  author = {Hensen, B. and Bernien, H. and Dr{\'e}au, A. E. and Reiserer, A. and Kalb, N. and Blok, M. S. and Ruitenberg, J. and Vermeulen, R. F. L. and Schouten, R. N. and Abell{\'a}n, C. and Amaya, W. and Pruneri, V. and Mitchell, M. W. and Markham, M. and Twitchen, D. J. and Elkouss, D. and Wehner, S. and Taminiau, T. H. and Hanson, R.},
  year = 2015,
  month = oct,
  journal = {Nature},
  volume = {526},
  number = {7575},
  pages = {682--686},
  publisher = {Nature Publishing Group},
  issn = {1476-4687},
  doi = {10.1038/nature15759},
  urldate = {2026-10-16},
  copyright = {2015 Springer Nature Limited},
  langid = {english}
}

@article{hofmannGhostStateoftheartProcess2024,
  title = {From Ghost to State-of-the-Art Process Corrections -- {{PEC}} Enabled e-Beam Nanofabrication},
  author = {Hofmann, Ulrich and {\"U}nal, Nezih and Klikovits, Jan},
  year = 2024,
  month = dec,
  journal = {Micro and Nano Engineering},
  volume = {25},
  pages = {100286},
  issn = {2590-0072},
  doi = {10.1016/j.mne.2024.100286},
  urldate = {2026-07-06}
}

@book{JoannopoulosJohnsonWinnMeade+2011,
  title = {Photonic {{Crystals}}: {{Molding}} the {{Flow}} of {{Light}}},
  title+duplicate-1 = {Molding the Flow of Light - Second Edition},
  author = {Joannopoulos, John D. and Johnson, Steven G. and Winn, Joshua N. and Meade, Robert D.},
  year = 2011,
  publisher = {Princeton University Press},
  address = {Princeton},
  doi = {doi:10.1515/9781400828241},
  urldate = {2026-07-06},
  isbn = {978-1-4008-2824-1}
}

@article{khalilAnalysisMethodAsymmetric2012,
  title = {An Analysis Method for Asymmetric Resonator Transmission Applied to Superconducting Devices},
  author = {Khalil, M. S. and Stoutimore, M. J. A. and Wellstood, F. C. and Osborn, K. D.},
  year = 2012,
  month = mar,
  journal = {Journal of Applied Physics},
  volume = {111},
  number = {5},
  pages = {054510},
  issn = {0021-8979},
  doi = {10.1063/1.3692073},
  urldate = {2026-07-06}
}

@article{knallEfficientSourceShaped2022,
  title = {Efficient {{Source}} of {{Shaped Single Photons Based}} on an {{Integrated Diamond Nanophotonic System}}},
  author = {Knall, E. N. and Knaut, C. M. and Bekenstein, R. and Assumpcao, D. R. and Stroganov, P. L. and Gong, W. and Huan, Y. Q. and Stas, P.-J. and Machielse, B. and Chalupnik, M. and Levonian, D. and Suleymanzade, A. and Riedinger, R. and Park, H. and Lon{\v c}ar, M. and Bhaskar, M. K. and Lukin, M. D.},
  year = 2022,
  month = jul,
  journal = {Physical Review Letters},
  volume = {129},
  number = {5},
  pages = {053603},
  publisher = {American Physical Society},
  doi = {10.1103/PhysRevLett.129.053603},
  urldate = {2026-05-08}
}

@article{knautEntanglementNanophotonicQuantum2024,
  title = {Entanglement of Nanophotonic Quantum Memory Nodes in a Telecom Network},
  author = {Knaut, C. M. and Suleymanzade, A. and Wei, Y.-C. and Assumpcao, D. R. and Stas, P.-J. and Huan, Y. Q. and Machielse, B. and Knall, E. N. and Sutula, M. and Baranes, G. and Sinclair, N. and {De-Eknamkul}, C. and Levonian, D. S. and Bhaskar, M. K. and Park, H. and Lon{\v c}ar, M. and Lukin, M. D.},
  year = 2024,
  month = may,
  journal = {Nature},
  volume = {629},
  number = {8012},
  pages = {573--578},
  publisher = {Nature Publishing Group},
  issn = {1476-4687},
  doi = {10.1038/s41586-024-07252-z},
  urldate = {2026-09-22},
  copyright = {2024 The Author(s)},
  langid = {english}
}

@article{krumreinWaveguideintegratedColourCentres2026,
  title = {Waveguide-Integrated Colour Centres in Silicon Carbide with Broadband Photonic Crystal Reflectors for Efficient Readout},
  author = {Krumrein, Marcel and Bopp, Julian M. and Steidl, Timo and Knolle, Wolfgang and {Ul-Hassan}, Jawad and Vorobyov, Vadim and Schr{\"o}der, Tim and Wrachtrup, J{\"o}rg},
  year = 2026,
  month = jun,
  journal = {npj Nanophotonics},
  volume = {3},
  number = {1},
  pages = {35},
  publisher = {Nature Publishing Group},
  issn = {2948-216X},
  doi = {10.1038/s44310-026-00118-4},
  urldate = {2026-07-06},
  copyright = {2026 The Author(s)},
  langid = {english}
}

@article{liuSiliconVacancyCenters2024,
  title = {The Silicon Vacancy Centers in {{SiC}}: Determination of Intrinsic Spin Dynamics for Integrated Quantum Photonics},
  shorttitle = {The Silicon Vacancy Centers in {{SiC}}},
  author = {Liu, Di and Kaiser, Florian and Bushmakin, Vladislav and Hesselmeier, Erik and Steidl, Timo and Ohshima, Takeshi and Son, Nguyen Tien and {Ul-Hassan}, Jawad and Soykal, {\"O}ney O. and Wrachtrup, J{\"o}rg},
  year = 2024,
  month = jul,
  journal = {npj Quantum Information},
  volume = {10},
  number = {1},
  pages = {72},
  publisher = {Nature Publishing Group},
  issn = {2056-6387},
  doi = {10.1038/s41534-024-00861-6},
  urldate = {2026-09-27},
  copyright = {2024 The Author(s)},
  langid = {english}
}

@article{lukin4HsiliconcarbideoninsulatorIntegratedQuantum2020,
  title = {{{4H}}-Silicon-Carbide-on-Insulator for Integrated Quantum and Nonlinear Photonics},
  author = {Lukin, Daniil M. and Dory, Constantin and Guidry, Melissa A. and Yang, Ki Youl and Mishra, Sattwik Deb and Trivedi, Rahul and Radulaski, Marina and Sun, Shuo and Vercruysse, Dries and Ahn, Geun Ho and Vu{\v c}kovi{\'c}, Jelena},
  year = 2020,
  month = may,
  journal = {Nature Photonics},
  volume = {14},
  number = {5},
  pages = {330--334},
  publisher = {Nature Publishing Group},
  issn = {1749-4893},
  doi = {10.1038/s41566-019-0556-6},
  urldate = {2026-04-02},
  copyright = {2019 The Author(s), under exclusive licence to Springer Nature Limited},
  langid = {english}
}

@article{lukinTwoEmitterMultimodeCavity2023,
  title = {Two-{{Emitter Multimode Cavity Quantum Electrodynamics}} in {{Thin-Film Silicon Carbide Photonics}}},
  author = {Lukin, Daniil M. and Guidry, Melissa A. and Yang, Joshua and Ghezellou, Misagh and Deb Mishra, Sattwik and Abe, Hiroshi and Ohshima, Takeshi and {Ul-Hassan}, Jawad and Vu{\v c}kovi{\'c}, Jelena},
  year = 2023,
  month = jan,
  journal = {Physical Review X},
  volume = {13},
  number = {1},
  pages = {011005},
  publisher = {American Physical Society},
  doi = {10.1103/PhysRevX.13.011005},
  urldate = {2026-09-27}
}

@article{luPhotonicCrystalNanofishbone2013,
  title = {Photonic Crystal Nanofishbone Nanocavity},
  author = {Lu, Tsan-Wen and Lee, Po-Tsung},
  year = 2013,
  month = aug,
  journal = {Optics Letters},
  volume = {38},
  number = {16},
  pages = {3129--3132},
  publisher = {Optica Publishing Group},
  issn = {1539-4794},
  doi = {10.1364/OL.38.003129},
  urldate = {2026-10-26},
  copyright = {\copyright{} 2013 Optical Society of America},
  langid = {english}
}

@article{majetyWaferscaleIntegrationFreestanding2025,
  title = {Wafer-Scale Integration of Freestanding Photonic Devices with Color Centers in Silicon Carbide},
  author = {Majety, Sridhar and Norman, Victoria A. and Saha, Pranta and Rubin, Alex H. and Dhuey, Scott and Radulaski, Marina},
  year = 2025,
  month = jan,
  journal = {npj Nanophotonics},
  volume = {2},
  number = {1},
  pages = {3},
  publisher = {Nature Publishing Group},
  issn = {2948-216X},
  doi = {10.1038/s44310-024-00049-y},
  urldate = {2026-04-02},
  copyright = {2025 The Author(s)},
  langid = {english}
}

@article{nganSelfalignedHeterogeneousQuantum2026,
  title = {Self-Aligned Heterogeneous Quantum Photonic Integration},
  author = {Ngan, Kinfung and Choi, Yeeun and Chang, Chun-Chieh and Kang, Dongyeon Daniel and Sun, Shuo},
  year = 2026,
  month = jul,
  journal = {Light: Science \& Applications},
  volume = {15},
  number = {1},
  pages = {319},
  publisher = {Nature Publishing Group},
  issn = {2047-7538},
  doi = {10.1038/s41377-026-02339-w},
  urldate = {2026-10-02},
  copyright = {2026 The Author(s)},
  langid = {english}
}

@article{nguyenIntegratedNanophotonicQuantum2019,
  title = {An Integrated Nanophotonic Quantum Register Based on Silicon-Vacancy Spins in Diamond},
  author = {Nguyen, C. T. and Sukachev, D. D. and Bhaskar, M. K. and Machielse, B. and Levonian, D. S. and Knall, E. N. and Stroganov, P. and Chia, C. and Burek, M. J. and Riedinger, R. and Park, H. and Lon{\v c}ar, M. and Lukin, M. D.},
  year = 2019,
  month = oct,
  journal = {Physical Review B},
  volume = {100},
  number = {16},
  pages = {165428},
  publisher = {American Physical Society},
  doi = {10.1103/PhysRevB.100.165428},
  urldate = {2026-09-19}
}

@article{olynickScanningXrayMicroscopy2006,
  title = {Scanning X-Ray Microscopy Investigations into the Electron-Beam Exposure Mechanism of Hydrogen Silsesquioxane Resists},
  author = {Olynick, Deirdre L. and Liddle, J. Alexander and Tivanski, Alexei V. and Gilles, Mary K. and Tyliszczak, Tolek and Salmassi, Farhad and Liang, Kathy and Leone, Stephen R.},
  year = 2006,
  month = nov,
  journal = {Journal of Vacuum Science \& Technology B: Microelectronics and Nanometer Structures Processing, Measurement, and Phenomena},
  volume = {24},
  number = {6},
  pages = {3048--3054},
  issn = {1071-1023},
  doi = {10.1116/1.2395957},
  urldate = {2026-10-12}
}

@article{quanDeterministicDesignWavelength2011,
  title = {Deterministic Design of Wavelength Scale, Ultra-High {{Q}} Photonic Crystal Nanobeam Cavities},
  author = {Quan, Qimin and Loncar, Marko},
  year = 2011,
  month = sep,
  journal = {Optics Express},
  volume = {19},
  number = {19},
  pages = {18529--18542},
  publisher = {Optica Publishing Group},
  issn = {1094-4087},
  doi = {10.1364/OE.19.018529},
  urldate = {2026-09-19},
  copyright = {\copyright{} 2011 OSA},
  langid = {english}
}

@article{quanPhotonicCrystalNanobeam2010,
  title = {Photonic Crystal Nanobeam Cavity Strongly Coupled to the Feeding Waveguide},
  author = {Quan, Qimin and Deotare, Parag B. and Loncar, Marko},
  year = 2010,
  month = may,
  journal = {Applied Physics Letters},
  volume = {96},
  number = {20},
  pages = {203102},
  issn = {0003-6951},
  doi = {10.1063/1.3429125},
  urldate = {2026-07-06}
}

@article{ruanTemporalCoupledModeTheory2010,
  title = {Temporal {{Coupled-Mode Theory}} for {{Fano Resonance}} in {{Light Scattering}} by a {{Single Obstacle}}},
  author = {Ruan, Zhichao and Fan, Shanhui},
  year = 2010,
  month = apr,
  journal = {The Journal of Physical Chemistry C},
  volume = {114},
  number = {16},
  pages = {7324--7329},
  publisher = {American Chemical Society},
  issn = {1932-7447},
  doi = {10.1021/jp9089722},
  urldate = {2026-07-06}
}

@article{ruskucMultiplexedEntanglementMultiemitter2025,
  title = {Multiplexed Entanglement of Multi-Emitter Quantum Network Nodes},
  author = {Ruskuc, A. and Wu, C.-J. and Green, E. and Hermans, S. L. N. and Pajak, W. and Choi, J. and Faraon, A.},
  year = 2025,
  month = mar,
  journal = {Nature},
  volume = {639},
  number = {8053},
  pages = {54--59},
  publisher = {Nature Publishing Group},
  issn = {1476-4687},
  doi = {10.1038/s41586-024-08537-z},
  urldate = {2026-09-22},
  copyright = {2025 The Author(s), under exclusive licence to Springer Nature Limited},
  langid = {english}
}

@article{sauvanSlowwaveEffectModeprofile2005,
  title = {Slow-Wave Effect and Mode-Profile Matching in Photonic Crystal Microcavities},
  author = {Sauvan, C. and Lalanne, P. and Hugonin, J. P.},
  year = 2005,
  month = apr,
  journal = {Physical Review B},
  volume = {71},
  number = {16},
  pages = {165118},
  publisher = {American Physical Society},
  doi = {10.1103/PhysRevB.71.165118},
  urldate = {2026-09-19}
}

@article{schröderScalableFocusedIon2017,
  title = {Scalable Focused Ion Beam Creation of Nearly Lifetime-Limited Single Quantum Emitters in Diamond Nanostructures},
  author = {Schr{\"o}der, Tim and Trusheim, Matthew E. and Walsh, Michael and Li, Luozhou and Zheng, Jiabao and Schukraft, Marco and Sipahigil, Alp and Evans, Ruffin E. and Sukachev, Denis D. and Nguyen, Christian T. and Pacheco, Jose L. and Camacho, Ryan M. and Bielejec, Edward S. and Lukin, Mikhail D. and Englund, Dirk},
  year = 2017,
  month = may,
  journal = {Nature Communications},
  volume = {8},
  number = {1},
  pages = {15376},
  publisher = {Nature Publishing Group},
  issn = {2041-1723},
  doi = {10.1038/ncomms15376},
  urldate = {2026-10-02},
  copyright = {2017 The Author(s)},
  langid = {english}
}

@book{shulHandbookAdvancedPlasma2011,
  title = {Handbook of {{Advanced Plasma Processing Techniques}}},
  author = {Shul, R. J. and Pearton, S. J.},
  year = 2011,
  month = jun,
  publisher = {Springer Science \& Business Media},
  googlebooks = {D\_bsCAAAQBAJ},
  isbn = {978-3-642-56989-0},
  langid = {english}
}

@misc{SiConInsulatorSiCOISubstrates,
  title = {{{SiC}}-on-{{Insulator SiCOI Substrates High Thermal Conductivity Wide Bandgap}}},
  journal = {SHANGHAI FAMOUS TRADE CO.,LTD},
  urldate = {2026-10-12},
  year = {2026},
  howpublished = {https://www.sapphire-substrate.com/sale-53238167-sic-on-insulator-sicoi-substrates-high-thermal-conductivity-wide-bandgap.html},
  langid = {english}
}

@article{soykalSiliconVacancyCenter2016,
  title = {Silicon Vacancy Center in 4H-SiC: Electronic Structure and Spin-Photon Interfaces},
  shorttitle = {Silicon Vacancy Center in \${{4H}}\$-{{SiC}}},
  author = {Soykal, {\"O}. O. and Dev, Pratibha and Economou, Sophia E.},
  year = 2016,
  month = feb,
  journal = {Physical Review B},
  volume = {93},
  number = {8},
  pages = {081207},
  publisher = {American Physical Society},
  doi = {10.1103/PhysRevB.93.081207},
  urldate = {2026-09-27}
}

@article{srinivasanMomentumSpaceDesign2002,
  title = {Momentum Space Design of High-{{Q}} Photonic Crystal Optical Cavities},
  author = {Srinivasan, Kartik and Painter, Oskar},
  year = 2002,
  month = jul,
  journal = {Optics Express},
  volume = {10},
  number = {15},
  pages = {670--684},
  publisher = {Optica Publishing Group},
  issn = {1094-4087},
  doi = {10.1364/OE.10.000670},
  urldate = {2026-09-19},
  copyright = {\copyright{} 2002 Optical Society of America},
  langid = {english}
}

@article{srinivasPhotonCountingProbabilities1981,
  title = {Photon {{Counting Probabilities}} in {{Quantum Optics}}},
  author = {Srinivas, M.D. and Davies, E.B.},
  year = 1981,
  month = jul,
  journal = {Optica Acta: International Journal of Optics},
  volume = {28},
  number = {7},
  pages = {981--996},
  publisher = {Taylor \& Francis},
  issn = {0030-3909},
  doi = {10.1080/713820643},
  urldate = {2026-10-13}
}

@article{steidlSingleV2Defect2025,
  title = {Single {{V2}} Defect in {{4H}} Silicon Carbide {{Schottky}} Diode at Low Temperature},
  author = {Steidl, Timo and Kuna, Pierre and {Hesselmeier-H{\"u}ttmann}, Erik and Liu, Di and St{\"o}hr, Rainer and Knolle, Wolfgang and Ghezellou, Misagh and {Ul-Hassan}, Jawad and Schober, Maximilian and Bockstedte, Michel and Bian, Guodong and Gali, Adam and Vorobyov, Vadim and Wrachtrup, J{\"o}rg},
  year = 2025,
  month = may,
  journal = {Nature Communications},
  volume = {16},
  number = {1},
  pages = {4669},
  publisher = {Nature Publishing Group},
  issn = {2041-1723},
  doi = {10.1038/s41467-025-59647-9},
  urldate = {2026-04-02},
  copyright = {2025 The Author(s)},
  langid = {english}
}

@article{tieckeEfficientFiberopticalInterface2015,
  title = {Efficient Fiber-Optical Interface for Nanophotonic Devices},
  author = {Tiecke, T. G. and Nayak, K. P. and Thompson, J. D. and Peyronel, T. and de Leon, N. P. and Vuleti{\'c}, V. and Lukin, M. D.},
  year = 2015,
  month = feb,
  journal = {Optica},
  volume = {2},
  number = {2},
  pages = {70--75},
  publisher = {Optica Publishing Group},
  issn = {2334-2536},
  doi = {10.1364/OPTICA.2.000070},
  urldate = {2026-07-02},
  copyright = {\copyright{} 2015 Optical Society of America},
  langid = {english}
}

@article{vandamMultiplexedEntanglementGeneration2017,
  title = {Multiplexed Entanglement Generation over Quantum Networks Using Multi-Qubit Nodes},
  author = {{van Dam}, Suzanne B and Humphreys, Peter C and Rozp{\k e}dek, Filip and Wehner, Stephanie and Hanson, Ronald},
  year = 2017,
  month = jun,
  journal = {Quantum Science and Technology},
  volume = {2},
  number = {3},
  pages = {034002},
  publisher = {IOP Publishing},
  issn = {2058-9565},
  doi = {10.1088/2058-9565/aa7446},
  urldate = {2026-10-02},
  langid = {english}
}

@article{vandestolpeCheckprobeSpectroscopyLifetimelimited2025,
  title = {Check-Probe Spectroscopy of Lifetime-Limited Emitters in Bulk-Grown Silicon Carbide},
  author = {{van de Stolpe}, G. L. and Feije, L. J. and Loenen, S. J. H. and Das, A. and Timmer, G. M. and {de Jong}, T. W. and Taminiau, T. H.},
  year = 2025,
  month = feb,
  journal = {npj Quantum Information},
  volume = {11},
  number = {1},
  pages = {31},
  publisher = {Nature Publishing Group},
  issn = {2056-6387},
  doi = {10.1038/s41534-025-00985-3},
  urldate = {2026-10-12},
  copyright = {2025 The Author(s)},
  langid = {english}
}

@article{vanhaagenDeepLearningOptimizedFabrication2025,
  title = {Deep {{Learning-Optimized}}, {{Fabrication Error-Tolerant Photonic Crystal Nanobeam Cavities}} for {{Scalable On-Chip Diamond Quantum Systems}}},
  author = {{van Haagen}, Sander and Nur, Salahuddin and Ishihara, Ryoichi},
  year = 2025,
  month = apr,
  journal = {ACS Applied Optical Materials},
  volume = {3},
  number = {4},
  pages = {998--1010},
  issn = {2771-9855},
  doi = {10.1021/acsaom.5c00060},
  urldate = {2026-10-02}
}

@article{vuckovicOptimizationFactorPhotonic2002,
  title = {Optimization of the {{Q}} Factor in Photonic Crystal Microcavities},
  author = {Vuckovic, J. and Loncar, M. and Mabuchi, H. and Scherer, A.},
  year = 2002,
  month = jul,
  journal = {IEEE Journal of Quantum Electronics},
  volume = {38},
  number = {7},
  pages = {850--856},
  issn = {1558-1713},
  doi = {10.1109/JQE.2002.1017597},
  urldate = {2026-09-19}
}

@misc{waasRemoteEntanglementSolidState2026,
  title = {Remote {{Entanglement}} of {{Solid-State Spin Qubits Integrated}} in {{Broadband Waveguides}}},
  author = {Waas, Christopher and Doln{\'e}, Timo and Beukers, Hans K. C. and Stramma, Alexander M. and Codreanu, Nina and Mathieu, No{\'e} and Hanson, Ronald},
  year = 2026,
  month = jul,
  number = {arXiv:2607.12002},
  eprint = {2607.12002},
  primaryclass = {quant-ph},
  publisher = {arXiv},
  doi = {10.48550/arXiv.2607.12002},
  urldate = {2026-09-27},
  archiveprefix = {arXiv}
}

@phdthesis{waasTinVacancyCenterDiamond2026,
  title = {The {{Tin-Vacancy Center}} in {{Diamond}} as a {{Quantum Network Node}}},
  author = {Waas, Christopher},
  year = 2026,
  address = {Delft},
  doi = {10.4233/uuid:612309cf-e7e0-416b-a8aa-a04f8b0be0b7},
  urldate = {2026-09-27},
  langid = {english},
  school = {Delft University of Technology}
}

@article{yangUsingHighcontrastSalty2007,
  title = {Using High-Contrast Salty Development of Hydrogen Silsesquioxane for Sub-10-nm Half-Pitch Lithography},
  author = {Yang, Joel K. W. and Berggren, Karl K.},
  year = 2007,
  month = dec,
  journal = {Journal of Vacuum Science \& Technology B: Microelectronics and Nanometer Structures Processing, Measurement, and Phenomena},
  volume = {25},
  number = {6},
  pages = {2025--2029},
  issn = {1071-1023},
  doi = {10.1116/1.2801881},
  urldate = {2026-07-06}
}

@article{yuFrequencyTunableCavityEnhanced2023,
  title = {Frequency {{Tunable}}, {{Cavity-Enhanced Single Erbium Quantum Emitter}} in the {{Telecom Band}}},
  author = {Yu, Yong and Oser, Dorian and Da Prato, Gaia and Urbinati, Emanuele and {\'A}vila, Javier Carrasco and Zhang, Yu and Remy, Patrick and Marzban, Sara and Gr{\"o}blacher, Simon and Tittel, Wolfgang},
  year = 2023,
  month = oct,
  journal = {Physical Review Letters},
  volume = {131},
  number = {17},
  pages = {170801},
  publisher = {American Physical Society},
  doi = {10.1103/PhysRevLett.131.170801},
  urldate = {2026-10-01}
}

@article{zieglerSRIMStoppingRange2010,
  title = {{{SRIM}} -- {{The}} Stopping and Range of Ions in Matter (2010)},
  author = {Ziegler, James F. and Ziegler, M. D. and Biersack, J. P.},
  year = 2010,
  month = jun,
  journal = {Nuclear Instruments and Methods in Physics Research Section B: Beam Interactions with Materials and Atoms},
  series = {19th {{International Conference}} on {{Ion Beam Analysis}}},
  volume = {268},
  number = {11},
  pages = {1818--1823},
  issn = {0168-583X},
  doi = {10.1016/j.nimb.2010.02.091},
  urldate = {2026-10-04}
}

@article{zigerGeneralizedApproachModeling1991,
  title = {Generalized Approach toward Modeling Resist Performance},
  author = {Ziger, David H. and Mack, Chris A.},
  year = 1991,
  journal = {AIChE Journal},
  volume = {37},
  number = {12},
  pages = {1863--1874},
  issn = {1547-5905},
  doi = {10.1002/aic.690371211},
  urldate = {2026-10-12},
  langid = {english}
}

\appendix

\clearpage
\widetext
\begin{center}
\textbf{\large Supplementary Information for \\``TM photonic crystal cavities in silicon-carbide-on-insulator with engineered outcoupling for remote entanglement''}
\end{center}

\setcounter{section}{0}
\setcounter{subsection}{0}
\setcounter{figure}{0}
\setcounter{table}{0}
\setcounter{equation}{0}
\setcounter{page}{1}

\renewcommand{\thefigure}{S\arabic{figure}}
\renewcommand{\theequation}{S\arabic{equation}}
\renewcommand{\thesubsection}{Appendix \arabic{subsection}}

\renewcommand{\figurename}{Fig.}
\renewcommand{\tablename}{Table}

\subsection{Waveguide-to-fiber coupling simulations}
\label{subsec:supp_wg_fiber_coupling}
\begin{figure*}[ht!]
  \includegraphics[width=1 \textwidth]{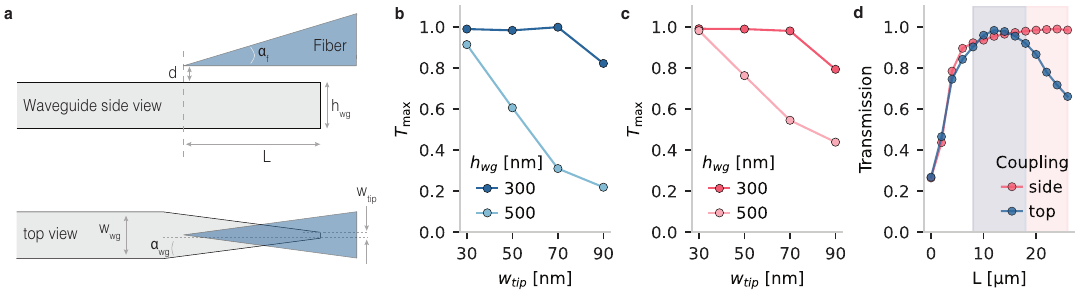}
  \caption{ \textbf{Waveguide-to-fiber coupling simulations.} \textbf{a)} Schematic of the simulated fiber-waveguide coupler. The geometry is defined by the fiber taper angle $\alpha_\mathrm{f}$, waveguide taper angle $\alpha_\mathrm{wg}$, waveguide thickness $h_\mathrm{wg}$, waveguide width $w_\mathrm{wg}$, waveguide tip width $w_\mathrm{tip}$, overlap length $L$, and fiber-waveguide separation $d$. A small finite separation $d$ is introduced in the simulations to simplify meshing. Experimentally, the fiber is intended to be in contact with the waveguide. The schematic depicts the top-coupling geometry; for side coupling, the tapered fiber is positioned adjacent to the waveguide while all other parameters remain the same. \textbf{b)} Maximum simulated waveguide-to-fiber transmission efficiency as a function of waveguide tip width $w_\mathrm{tip}$ for top coupling and waveguide thicknesses of \SI{300}{\nano\meter} and \SI{500}{\nano\meter}. \textbf{c)} Maximum simulated waveguide-to-fiber transmission efficiency as a function of waveguide tip width $w_\mathrm{tip}$ for side coupling and waveguide thicknesses of \SI{300}{\nano\meter} and \SI{500}{\nano\meter}. \textbf{d)} Example transmission as a function of overlap length $L$ for top and side coupling with $w_\mathrm{tip}=\SI{50}{\nano\meter}$ and $h_\mathrm{wg}=\SI{300}{\nano\meter}$. Shaded regions indicate transmission efficiencies exceeding 90\% of the maximum transmission, illustrating the reduced sensitivity of side coupling to the exact overlap length. }
  \label{fig:supp_fibercoupling}
\end{figure*}

To efficiently extract photons from the waveguide into an optical fiber, we use an adiabatic taper between a SiC waveguide and a tapered optical fiber, following Ref. \cite{burekFiberCoupledDiamondQuantum2017}. The waveguide and fiber are modeled using finite-element simulations in COMSOL \cite{comsolabCOMSOLMultiphysics2026}. In the simulations, we excite the fundamental TM mode of the SiC waveguide at \SI{917}{\nano\meter} and calculate the optical power transferred to the tapered 780HP single-mode fiber.

The simulated geometry and relevant parameters are summarized in \autoref{tab:supp_wvg_fbr}. A schematic of the top-coupling geometry, where the fiber is positioned above the waveguide, is shown in \subfigref{fig:supp_fibercoupling}{a}. In addition to this configuration, we consider side coupling, where the fiber is positioned adjacent to the waveguide within the plane of the device. For each geometry, we sweep the overlap length $L$ between the tapered fiber and waveguide and calculate the coupling efficiency. We extract the maximum transmission from each sweep and show it in \subfigref{fig:supp_fibercoupling}{b,c}. An example transmission sweep as a function of overlap length is shown in \subfigref{fig:supp_fibercoupling}{d}.

The coupling efficiency depends strongly on both the waveguide thickness $h_{\mathrm{wg}}$ and the waveguide tip width $w_{\mathrm{tip}}$. The thicknesses investigated here, \SI{300}{\nano\meter} and \SI{500}{\nano\meter}, should be regarded as representative design points rather than fully optimized geometries. While thicker waveguides can increase the photonic bandgap, they also introduce additional challenges for efficient waveguide-to-fiber coupling.

As shown in \subfigref{fig:supp_fibercoupling}{b,c}, maximum transmission decreases with increasing waveguide tip width, and the effect is particularly pronounced for the \SI{500}{\nano\meter}-thick waveguide. Because fabricating narrow taper tips becomes increasingly challenging for thicker devices, realistically achievable tip widths are expected to approach \SI{70}{\nano\meter}, where the simulated transmission falls to approximately 20--40\%. In contrast, the \SI{300}{\nano\meter}-thick waveguide maintains near-unity transmission for experimentally realistic tip widths around \SI{50}{\nano\meter}. These results show that thicker waveguides impose significantly more stringent fabrication requirements for efficient fiber coupling. Since photonic crystal cavities with thicknesses around \SI{300}{\nano\meter} can already support high-quality-factor modes, thinner waveguides are preferred for fiber coupling. In addition, larger waveguide tip widths produce weak Fabry-Pérot-like resonances from reflections at the finite taper termination, which can complicate the interpretation of cavity spectra.

Finally, side coupling is found to be preferable to top coupling. As illustrated in \subfigref{fig:supp_fibercoupling}{d}, the range of overlap lengths producing transmission efficiencies above 90\% is substantially broader for side coupling. This reduced sensitivity to the overlap length $L$ relaxes alignment tolerances during fiber positioning and makes the coupling process more robust.

\begin{table}[h!]
\centering
\renewcommand{\arraystretch}{1.5}
\setlength{\tabcolsep}{10pt}
\caption{\label{tab:supp_wvg_fbr}Geometrical parameters used in the taper–fiber coupling design.}
\begin{tabular}{l c}
\hline
\textbf{Parameter} & \textbf{Designed value} \\
\hline
$\mathrm{w}_{\mathrm{wg}}$   & \SI{200}{\nano\meter} \\
$\mathrm{h}_{\mathrm{wg}}$   & \SI{300}{\nano\meter} \\
$\mathrm{w}_{\mathrm{tip}}$  & \SI{50}{\nano\meter} \\
$\alpha_{\mathrm{wg}}$ & \SI{0.286}{\degree} \\
$\alpha_{\mathrm{f}}$  &  \SI{2.5}{\degree}  \\
$\mathrm{d}$                 & \SI{10}{\nano\meter} \\

\hline
\end{tabular}

\end{table}

\subsection{Mode families}
\label{subsec:supp_uc_modes}

\begin{figure*}[ht!]
\centering
  \includegraphics[width=0.8\textwidth]{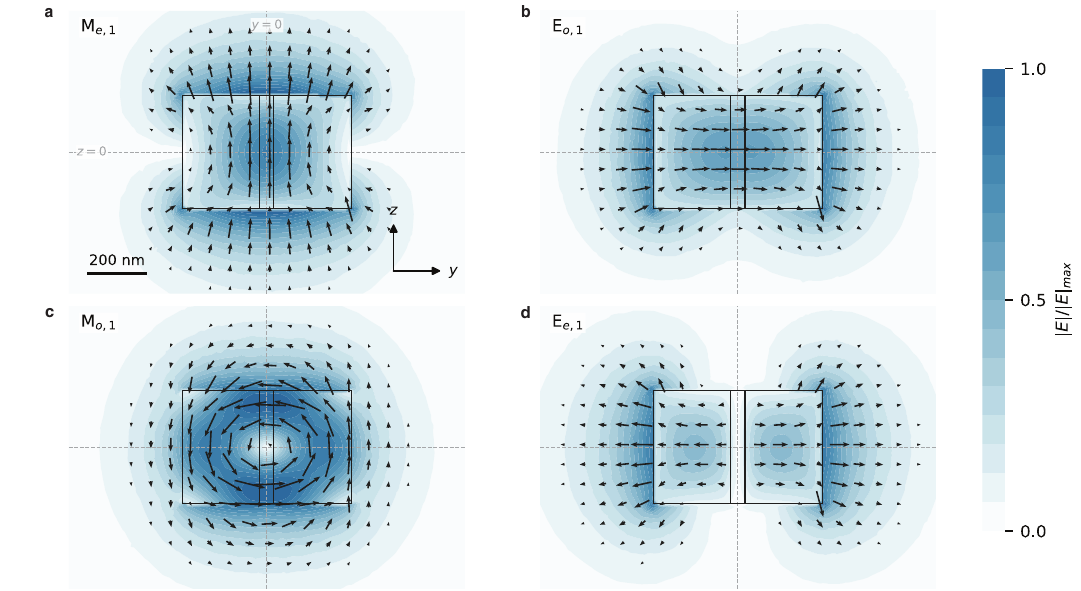}
  \caption{\textbf{Symmetry classification of the Fishbone photonic crystal modes.} Normalised electric field magnitude $|\mathbf{E}|$ (colour scale) and in-plane field vectors $(E_y, E_z)$ (arrows) of the fundamental mode of each symmetry family, evaluated in the transverse cross-section at $x=0$ and at the Brillouin zone edge ($k_x = \pi/a$). Mode labels are defined in the text.}
  \label{fig:supp_mode_sym}
\end{figure*}

Efficient light-matter coupling requires the emitter's optical dipole moment to align with the local electric field of the photonic mode. The eigenmodes of the photonic crystal can be classified by their parity with respect to the two mirror planes of the Fishbone unit cell cross-section, $y=0$ and $z=0$, yielding four symmetry families. Modes in which $E_z$ is odd (even) about $z=0$ are predominantly TM (TE)-polarized and labeled $M$ ($E$). The subscript denotes whether $E_y$ is even or odd about $y=0$, and the number gives the order within the family. \autoref{fig:supp_mode_sym} shows the normalized electric-field magnitude and field vectors for the fundamental mode of each family at $x=0$ and the Brillouin-zone edge ($k_x=\pi/a$).

The $\Me$ mode is predominantly $E_z$-polarised at the center of the unit cell and couples efficiently to the c-axis-oriented dipole of the $\vtwo$ center.
\newpage
\subsection{Unit cell and cavity design}
\label{subsec:supp_unitcell_cavity}

The photonic-crystal cavity is designed in two stages: first, we optimize the unit cell to open a large $\Me$ bandgap around the $\vtwo$ zero-phonon line (ZPL), and then we form a symmetric cavity by introducing a tapered defect into a finite chain of these unit cells. \autoref{fig:supp_sim_summary} summarises the outcome of both stages, the band diagram after each optimisation round, and the resulting quality factor of the cavity. \autoref{fig:supp_sim_additional} provides the underlying parameter sweeps that support the specific parameter choices.

\subsubsection{Unit cell design}
\label{subsec:supp_unitcell}

The unit cell is designed to (i) open a large $\Me$ bandgap around the $\vtwo$ ZPL to enable strong confinement, (ii) maximize the distance between the cavity mode and the light line to limit radiation losses, (iii) keep the emitter (placed in the center) far from surfaces, and (iv) avoid features that cannot be fabricated reliably. We choose a fishbone geometry, since TM bandgaps are favoured in lattices of isolated high-$\epsilon$ regions~\cite{JoannopoulosJohnsonWinnMeade+2011}, which the fishbone approximates better than hole-in-waveguide designs.\cite{codreanuAboveUnityCoherentCooperativity2026}

Starting from the quarter-wave condition ~\cite{JoannopoulosJohnsonWinnMeade+2011} with $n_{\mathrm{eff,SiC}}=2.0$ ($\auc=\SI{340}{\nano\meter}$, $\wx=\SI{115}{\nano\meter}$, $\wy=\SI{500}{\nano\meter})$, which already yields an $\Me$ gap around the ZPL (\subfigref{fig:supp_sim_summary}{a}), we optimise the unit cell by sweeping the lattice constant $\auc$, bridge width $\wb$, fillet radius $\rf$, width $\wx$, height $\wy$, and membrane thickness $t$. The lattice constant sets the gap center and, via the light-line cutoff at $\nu = c/(2a)$, should be kept small, while the remaining parameters pull the modes down in frequency. Increasing the bridge width $\wb$ reduces the bandgap by pulling down the air-band frequency. It should therefore be kept as small as possible while being large enough to ensure structural integrity; we experimentally find $\wb = \SI{50}{\nano\meter}$ as a good compromise. The fillet radius $\rf$ shows a similar but much weaker trend, permitting a large $\rf = \SI{60}{\nano\meter}$ that relaxes fabrication requirements and increases the distance between the emitter and the cavity surface. As discussed in \autoref{subsec:supp_wg_fiber_coupling}, we fix the membrane thickness at $t = \SI{300}{\nano\meter}$, whereas a larger $t$ would yield a larger photonic bandgap. 

While sweeping $\wx$ we focus on the the relative $\Me$ bandgap $\Delta\omega/\bar\omega$ (see \subfigref{fig:supp_sim_additional}{a}). The relative gap is maximal (12.7\%) at $\wx \approx \SI{90}{\nano\meter}$ (\subfigref{fig:supp_sim_additional}{b}). However, we choose $\wx = \SI{120}{\nano\meter}$, trading a slightly smaller gap (11.6\%) for a larger distance between an emitter and the cavity surface. The resulting optimised unit cell is shown in \subfigref{fig:supp_sim_summary}{b}.

\subsubsection{Symmetric cavity design}
\label{subsec:supp_cavity}

A cavity is formed by introducing a defect region into a finite chain of unit cells. Although the light cone provides radiation channels at all frequencies in a one-dimensional photonic crystal, careful design of the defect-to-mirror transition strongly suppresses out-of-plane scattering~\cite{akahaneHighQPhotonicNanocavity2003,sauvanSlowwaveEffectModeprofile2005}. Following Refs.~\cite{quanPhotonicCrystalNanobeam2010,quanDeterministicDesignWavelength2011}, we use a zero-length defect and a modulated mirror strength that produces a Gaussian field envelope, concentrating the mode at $k_x = \pi/a$ and minimizing the Fourier components inside the light cone. ~\cite{vuckovicOptimizationFactorPhotonic2002,srinivasanMomentumSpaceDesign2002} Deviating from the constant-period prescription of Ref.~\cite{quanPhotonicCrystalNanobeam2010}, we taper only the lattice constant, similar to~\cite{nguyenIntegratedNanophotonicQuantum2019,codreanuAboveUnityCoherentCooperativity2026,knallEfficientSourceShaped2022}. The lattice constant of the $k$-th taper cell follows a smooth third-order polynomial,~\cite{chanLaserCoolingOptomechanical2012}
\begin{equation}
    a_k = a - d\left(2x_k^3 - 3x_k^2 + 1\right),
    \qquad
    x_k =
    \begin{cases}
        \dfrac{1}{2}(2y_k)^\eta, & y_k \le 0.5, \\[6pt]
        1 - \dfrac{1}{2}\left(2(1-y_k)\right)^\eta, & y_k > 0.5,
    \end{cases}
    \label{eq:supp_symmCav_taper}
\end{equation}
with $y_k = k/(N_w+1)$, defect depth $d = a - a_0$, and taper slope $\eta$. The cavity consists of a central defect cell, $N_w$ tapered cells, and $N_m$ mirror cells on each side. To maintain structural integrity, the total length is limited to $2N_w + 2N_m + 1 = 31$ unit cells, bounding the achievable $\qtot$ by the trade-off between scattering and mirror losses.

\begin{figure}[ht!]
    \centering
    \includegraphics[width=\textwidth]{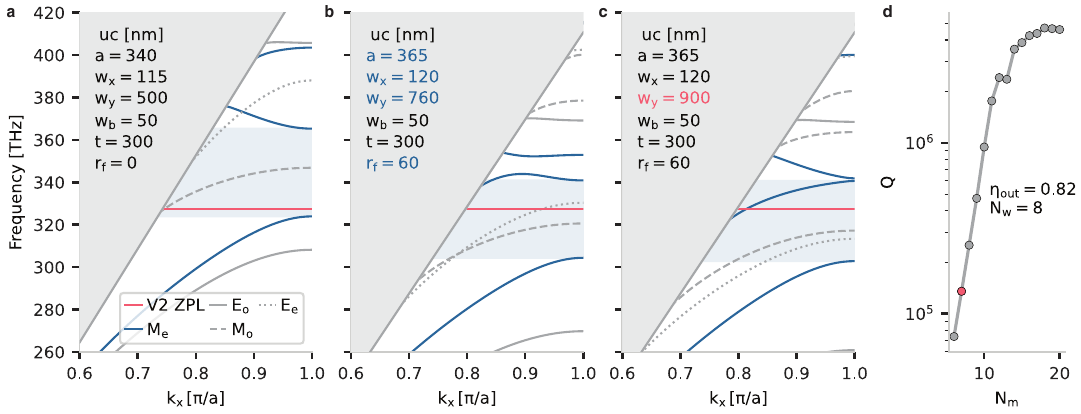}
    \caption{
        \textbf{Unit cell and cavity optimisation.}
        \textbf{a)} Band diagram of the initial unit cell. In \textbf{a--c}, blue solid, gray solid, gray dashed, and gray dotted lines denote $\Me$, $\Eo$, $\Mo,$ and $\Ee$ modes, respectively. The red line marks the $\vtwo$ ZPL frequency, the blue shaded region the $\Me$ bandgap, and the gray shaded region the light cone.
        \textbf{b)} Band diagram of the optimized unit cell after individual parameter sweeps. Blue parameters indicate changed values with respect to the initial unit cell.
        \textbf{c)} Band diagram of the unit cell as used in the final cavity design, after re-optimizing at the cavity level. The red parameter indicates the change in value with respect to b). The panel is also shown in \subfigref{fig:simulations_pcc}{c)} with only zero-order $\Me$ modes. 
        \textbf{d)} $\qtot$ as a function of the number of mirror cells $\nm$ for the final design ($N_w=8$, $\eta=0.82$), converging to $\qtot \approx \SI{4.5e6}{}$. The red data point indicates $\nm = 7$, which is used for the final symmetric cavity design.
    }
    \label{fig:supp_sim_summary}
\end{figure}

\begin{figure}
\centering
    \includegraphics[width=\textwidth]{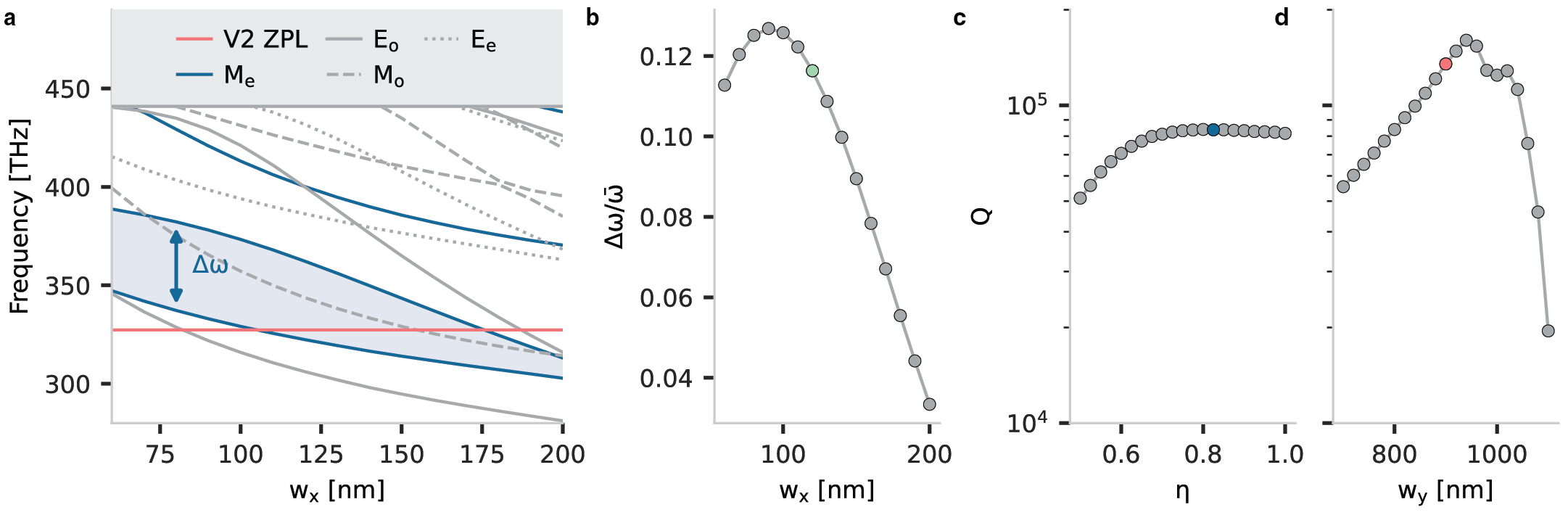}
    \caption{
        \textbf{Parameters underlying the $\wx$, $\eta$, and $\wy$ choices.}
        \textbf{a)} Zone-edge ($k_x=\pi/a$) mode frequencies vs. $\wx$, with the $\Me$ bandgap $\Delta\omega$ indicated. Line styles and shading as in \autoref{fig:supp_sim_summary}.
        \textbf{b)} Relative $\Me$ bandgap $\Delta\omega/\bar\omega$ vs. $\wx$, maximal (12.7\%) near $\wx \approx \SI{90}{\nano\meter}$. We choose $\wx = \SI{120}{\nano\meter}$ (highlighted in green) because it increases the distance between the emitter and the cavity surface.
        \textbf{c)} Total quality factor of the symmetric cavity ($\qtot$) vs. taper slope $\eta$ (with $N_w=8$), chosen value ($\eta=0.82$) is highlighted in blue.
        \textbf{d)} Total quality factor of the symmetric cavity ($\qtot$) vs. $\wy$ (with $N_w=8$), sudden drop in $\qtot$ is due to higher-order modes reducing the bandgap. The chosen value $\wy = \SI{900}{\nano\meter}$ is highlighted in red.
    }
    \label{fig:supp_sim_additional}
\end{figure}

We re-optimize $\eta$ and $\wy$ at the cavity level for $N_w = 8$, readjusting the defect depth $d$ for every configuration to keep the cavity wavelength within \SI{916.5\pm0.75}{\nano\meter}. $\qtot$ is maximized around $\eta \approx 0.82$ (see \subfigref{fig:supp_sim_additional}{c}). Re-optimising $\wy$ at the cavity level shows a pronounced maximum at $\wy = \SI{940}{\nano\meter}$ (\subfigref{fig:supp_sim_additional}{d}). This is larger than the unitcell level optimum of \SI{760}{\nano\meter}, since a larger $\wy$ increases the zone-edge gap and mirror reflectance until higher-order modes enter the gap and begin to couple to the cavity mode, causing $\qtot $to roll off. Since $\qtot$ drops steeply above this maximum, we choose $\wy = \SI{900}{\nano\meter}$, leaving a margin for fabrication-induced deviations towards larger $\wy$. We finalize $\auc = \SI{365}{\nano\meter}$, $\wy = \SI{900}{\nano\meter}$, $\eta = 0.82$, and $N_w = 8$. The band diagram of the unit cell as used in the final cavity is shown in \subfigref{fig:supp_sim_summary}{c} (for naming and electric field distribution of modes, see main text \subfigref{fig:simulations_pcc}{c,d}).

Comparing the band structures of the $\Me$ modes for the different unit cells (\subfigref{fig:supp_sim_summary}{a--c}) shows that increasing the volume of high-index material, primarily through $\wy$, strongly lowers the frequency of the higher-order dielectric mode $\mathrm{M}_\mathrm{e,3}$. Its frequency decreases further for $k_x < \pi/\auc$, so it forms an avoided crossing with the air-like $\mathrm{M}_\mathrm{e,2}$ mode below the light cone. There, the two modes hybridise, and the field distribution within each band changes between dielectric-like and air-like along $k_x$. For the unit-cell optimum ($\wy = \SI{760}{\nano\meter}$, \subfigref{fig:supp_sim_summary}{b}), this hybridisation occurs at $k_x < \pi/\auc$, whereas for $\wy = \SI{900}{\nano\meter}$ (\subfigref{fig:supp_sim_summary}{c}) it occurs at the zone edge, so that the mode labels in \subfigref{fig:simulations_pcc}{c,d}, defined at $k_x = \pi/\auc$, remain valid.

We define the bandgap at $k_x = \pi/\auc$ because the Gaussian field envelope places the cavity mode close to $k_x = \pi/\auc$ in $k$-space. Coupling to the hybrid band, which crosses the cavity frequency close to the light line, is therefore expected to be weak. Modes of other symmetry ($\Ee$, $\Mo$) also lie inside the gap (\subfigref{fig:supp_sim_summary}{c}), but do not couple to the $\Me$ cavity mode. In fabricated devices, disorder breaks the lattice periodicity and symmetry and can couple to these modes, which may reduce the quality factor.

Using these unit cell and cavity parameters we obtain a $\qtot \approx \SI{1.3e5}{}$ and $V = \SI{1.17}{(\lambda/n)^3}$. By sweeping $\nm$ at fixed $N_w = 8$, $\eta = 0.82$ (\subfigref{fig:supp_sim_summary}{d}) we see $\qtot$ converging to $\approx \SI{4.5e6}{}$ for $N_m \gtrsim 15$, where mirror losses become negligible and out-of-plane scattering dominates. This confirms that high-$Q$ TM cavities are attainable in thin membranes.

\newpage
\subsection{Adiabatic Converter}
\label{subsec:supp_adiabatic_converter}

In a fabricated device, absorption and disorder-induced scattering limit the $ \ qint$, so efficient photon collection requires a deliberate, well-controlled loss channel. We couple the cavity directly to a single-mode waveguide ($w_{\mathrm{wvg}}=\SI{200}{\nano\meter}$) via an adiabatic converter that transforms the evanescent Bloch mode of the mirror into the propagating waveguide mode. Over $N_t$ unit cells, $\wy$ and $\wb$ are tapered toward $w_{\mathrm{wvg}}$ using the taper function of \autoref{eq:supp_symmCav_taper} with $\eta=1$, while $\wx$ is kept constant to avoid narrow features. This drives the effective indices of the dielectric and air bands toward the waveguide index, closing the bandgap along the taper. Following Ref.~\cite{knallEfficientSourceShaped2022}, the lattice constant is simultaneously tapered to a final value $a_{t,N_t}$, to match the zone-edge wavevector of the Bloch mode to that of the waveguide mode.
\begin{figure*}[ht!]
  \includegraphics[width=1 \textwidth]{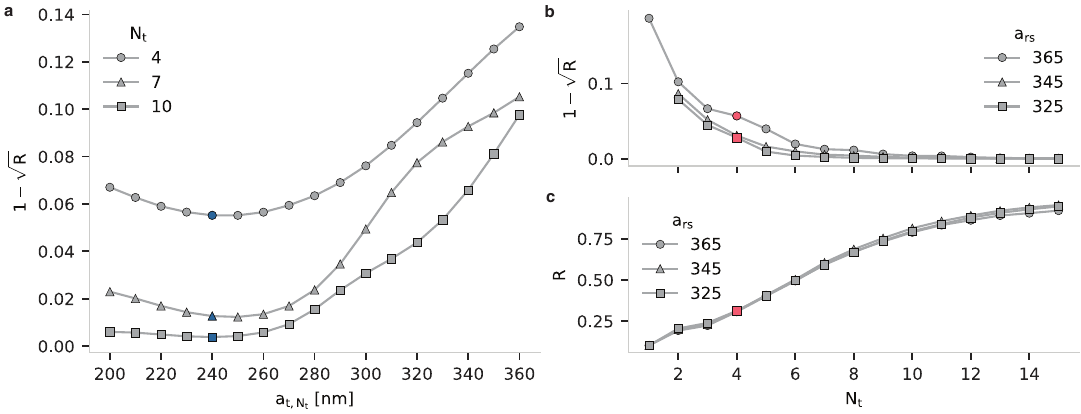}
\caption{\textbf{Adiabatic mode converter optimization.}
\textbf{a)} Scattering loss $1-\sqrt{R}$ as a function of the final taper lattice constant $a_{t,N_t}$ for $N_t \in \{4,7,10\}$ and $\nm$ mirror cells. Final design choice $a_{t,N_t} = \SI{240}{\nano\meter}$ is highlighted in blue.
\textbf{b)} Scattering loss ($\nm=15$) and \textbf{c)} converter reflectance ($N_m=0$) as a function of the taper length $N_t$ for mirror lattice constants $a_{rs} \in \{325, 345, 365\}\,\mathrm{nm}$, with $a_{t,N_t}=\SI{240}{\nano\meter}$. Highlighted red markers indicate the selected design ($N_t=4$).}
\label{fig:supp_converter}
\end{figure*}

To quantify converter performance, we inject the fundamental $\Me$ mode at \SI{917}{\nano\meter} from the waveguide into a converter backed by $\nm = 15$ mirror cells, where transmission is negligible. The deviation of the reflectance from unity then measures the scattering loss, approximated as $1-\sqrt{R}$ per pass. The loss depends strongly on $a_{t,N_t}$, with an optimum near \SI{240}{\nano\meter} for all tested $N_t$ (see \subfigref{fig:supp_converter}{a}). Increasing $N_t$ reduces the scattering loss toward zero, but the converter itself acts as a partial mirror whose reflectance grows with $N_t$ (\subfigref{fig:supp_converter}{b,c}), impeding the low $\qext$ required for efficient outcoupling. As a compromise, we choose $N_t=4$, which introduces $\approx5\%$ scattering loss at a converter reflectance of only $\approx30\%$. Since the adiabaticity at fixed $N_t$ improves for smaller mirror lattice constants, the loss further reduces to $\approx3\%$ ($\approx2\%$) for $\auc = \SI{345}{\nano\meter}$ (\SI{325}{\nano\meter}), which becomes relevant for strongly overcoupled designs.
\subsection{Directional Coupler Simulations}
\label{subsec:supp_directional_coupler}
\begin{figure*}[ht!]
  \includegraphics[width=1 \textwidth]{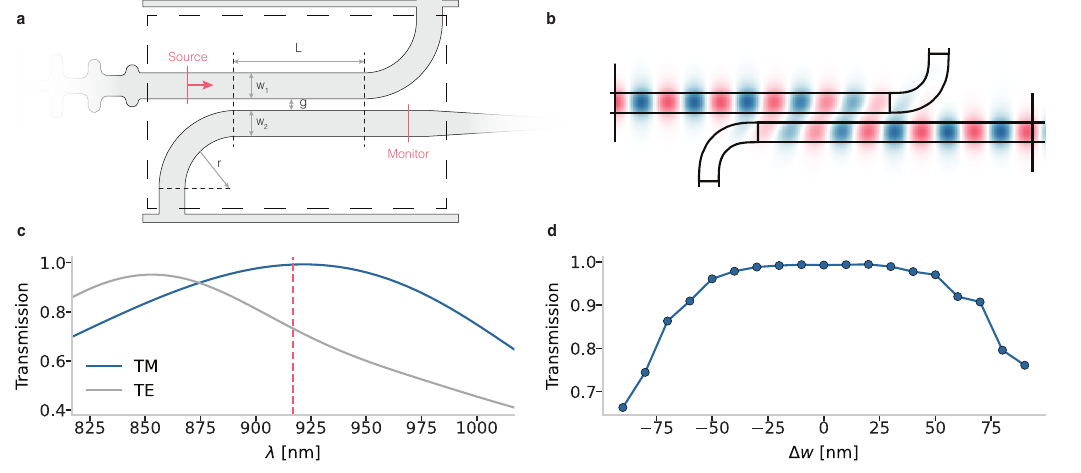}
  \caption{ \textbf{Simulations of Directional Coupler} \textbf{a)} Simulated geometry of the directional coupler, consisting of two identical single-mode waveguides of width w separated by a gap g and overlapping length L. \textbf{b)} Simulated $E_z$ field of the fundamental TM mode at \SI{917}{\nano\meter}. \textbf{c)} Transmission of the fundamental TM and TE modes as a function of the wavelength. The red dashed line indicates the $\vtwo$ ZPL wavelength. \textbf{d)} Transmission of the fundamental TM mode at \SI{917}{\nano\meter} as function of the waveguide width deviation $\Delta w = w_{fab}−w_{design}$ assuming equal widths for both waveguides.}
  \label{fig:supp_directional_coupler}
\end{figure*}

To isolate the $\vtwo$ center in the cavity from mechanical vibrations, thermal load, and other parasitic interactions, we evanescently couple the loading waveguide to the waveguide-to-fiber interface via a directional coupler to prevent direct contact. The device geometry, consisting of two symmetric single-mode waveguides with width $w$ and gap $g$, is shown in \subfigref{fig:supp_directional_coupler}{a}. The simulated $E_z$ field for the fundamental $\Me$ mode at \SI{917}{\nano\meter} is shown in \subfigref{fig:supp_directional_coupler}{b}. \subfigref{fig:supp_directional_coupler}{c} shows the wavelength- and polarization-dependent transmission and reveals unity transmission efficiency for the TM mode at the $\vtwo$ ZPL wavelength.

Even a well-calibrated fabrication process is subject to inherent fluctuations that give rise to variations in feature sizes. To estimate the impact of such fabrication-induced deviations on the directional coupler's transmission, we treat the waveguide width as the primary variable. If both waveguides are exposed sequentially and the design is locally symmetric, both waveguides are expected to exhibit the same width $w_1 = w_2 = w_{fab}$. Under this assumption, we compute the transmission for the fundamental TM mode at a wavelength of 917 nm as a function of the waveguide-width deviation $\Delta w = w_{fab}−w_{design}$, as shown in \subfigref{fig:supp_directional_coupler}{d}. The results indicate that even for deviations of up to $|\Delta w|= \SI{30}{\nano\meter}$ from the nominal design width of \SI{200}{\nano\meter}, the transmission losses remain below $2\%$.
\begin{table}[h!]
\centering
\renewcommand{\arraystretch}{1.5}
\setlength{\tabcolsep}{10pt}
\caption{Geometrical parameters used in the directional coupler design.}
\begin{tabular}{l c}
\hline
\textbf{Parameter} & \textbf{Designed value} \\
\hline
$\mathrm{g}$   & \SI{100}{\nano\meter} \\
$\mathrm{w}_{1}$   & \SI{200}{\nano\meter} \\
$\mathrm{w}_{2}$  & \SI{200}{\nano\meter} \\
L & \SI{1.34}{\micro\meter} \\ 
r & \SI{500}{\nano\meter} \\

\hline
\end{tabular}

\end{table}
\newpage
\subsection{Simulated Spectral Response}
\label{subsec:supp_spectral_response}

\begin{figure}[h]
    \centering
    \includegraphics[width=\linewidth]{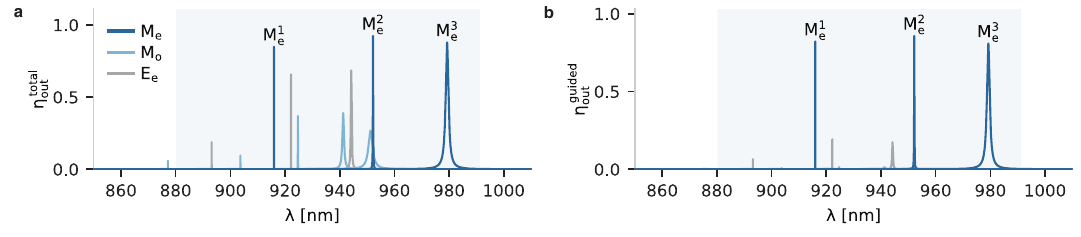}
    \caption{\textbf{Simulated spectral response of the photonic crystal cavity.} Each mode is represented as a Lorentzian with linewidth set by $Q$ and amplitude given by the outcoupling efficiency. The shaded region marks the $M_e$ photonic bandgap. \textbf{(a)}~Total outcoupling efficiency $\eta_\mathrm{out}^\mathrm{tot}$, used to extract the cavity quality factors independently of the adiabatic mode converter. \textbf{(b)}~Guided outcoupling efficiency $\eta_\mathrm{out}^\mathrm{gui}$, isolating only the power coupled into the guided waveguide mode and reflecting what is collected in an experiment. The contrast between total and guided efficiency for $M_o$ and $E_e$ modes confirms that the converter selectively channels the $M_e$ symmetry class into the waveguide.}
    \label{fig:supp_spectral_response}
\end{figure}

To identify the cavity modes and their symmetry classes, we perform an eigenfrequency analysis of the waveguide-coupled cavity and construct an artificial transmission spectrum from the resulting eigenmodes. The outcoupling efficiency $\eta_\mathrm{out}$ quantifies the fraction of the power dissipated by the cavity that is directed towards the waveguide side, evaluated in two ways,
\begin{equation}
    \eta_\mathrm{out}^\mathrm{gui} = \frac{P_\mathrm{wvg}}{P_\mathrm{tot}},
    \qquad
    \eta_\mathrm{out}^\mathrm{tot} = \frac{P_\mathrm{wvg,tot}}{P_\mathrm{tot}},
    \label{eq:eta_out}
\end{equation}
where $P_\mathrm{wvg}$ is the time-averaged power flux integrated over a rectangular cross-section four times the waveguide area, capturing the guided mode and its evanescent field, $P_\mathrm{wvg, tot}$ is the power flux integrated over the entire simulation boundary normal to the waveguide, capturing the guided mode together with the majority of the scattering losses introduced by the adiabatic mode converter, and $P_\mathrm{tot}$ is the total power flux through all boundaries enclosing the cavity. Since $P_\mathrm{wvg, tot}$ absorbs the majority of the converter's scattering losses, $\eta_\mathrm{out}^\mathrm{tot}$ effectively treats the cavity-to-waveguide transition as lossless, so that scattering at the converter is not misattributed to the cavity's intrinsic loss channel. In the main text, $\eta_{\mathrm{out}}$ without superscript refers to $\eta_\mathrm{out}^\mathrm{tot}$. The external and internal quality factors are therefore derived from $\eta_\mathrm{out}^\mathrm{tot}$,
\begin{equation}
    Q_\mathrm{ext} = \frac{Q_\mathrm{tot}}{\eta_\mathrm{out}^\mathrm{tot}},
    \qquad
    Q_\mathrm{int} = \frac{Q_\mathrm{tot}}{1 - \eta_\mathrm{out}^\mathrm{tot}}.
    \label{eq:Q_factors}
\end{equation}
The simulated spectrum is constructed by representing each cavity mode as a Lorentzian centered at its eigenfrequency $\lambda_0$, with linewidth $\Delta\lambda = \lambda_0/Q$ and amplitude $\eta_\mathrm{out}$. Modes with $Q < 500$ are excluded as boundary artifacts. \autoref{fig:supp_spectral_response} and \autoref{tab:mode_properties} show the resulting spectrum and mode summary for the design with $a = \SI{365}{\nano\meter}$ and $N_{m,r} = 3$ (see \subfigref{fig:simulations_pcc}{e}).

\subfigref{fig:supp_spectral_response}{a} shows $\eta_\mathrm{out}^\mathrm{tot}$ and \subfigref{fig:supp_spectral_response}{b} shows $\eta_\mathrm{out}^\mathrm{gui}$, which isolates only the power that reaches the guided waveguide mode and therefore reflects more closely what is actually collected in an experiment. Since the adiabatic converter is optimised for the $M_e$ symmetry class near \SI{917}{nm} and the waveguide is single-mode, only $M_{e,1}$ and $E_{o,1}$ modes are efficiently collected and appear in $\eta_\mathrm{out}^\mathrm{gui}$. Other modes that appear in $\eta_\mathrm{out}^\mathrm{tot}$ are largely absent. As a result, the $\Me$ modes, with $\eta_\mathrm{out}^\mathrm{gui} \approx 0.81$--$0.86$, are expected to dominate the experimentally measured transmission spectrum, while modes of other symmetry classes are strongly suppressed. In $M_{e,1}^1$, the upper index denotes the longitudinal cavity mode order, while the lower index denotes the transversal unit cell mode order.

\begin{table}[H]
\centering
\renewcommand{\arraystretch}{1.3}
\setlength{\tabcolsep}{5pt}
\caption{Summary of cavity mode properties from eigenmode simulation. Modes with $Q < 500$ are excluded. $\eta_\mathrm{out}^\mathrm{tot}$ is the power fraction through the entire simulation boundary normal to the waveguide; $\eta_\mathrm{out}^\mathrm{gui}$ is the power fraction coupled into the guided waveguide mode. Row colour indicates mode symmetry, matching \autoref{fig:supp_spectral_response}.}
\label{tab:mode_properties}
\begin{tabular}{lccccc}
\toprule
Mode & $\lambda$ [nm] & $Q$ & $V\,(\lambda/n)^3$ & $\eta_\mathrm{out}^\mathrm{tot}$ & $\eta_\mathrm{out}^\mathrm{gui}$ \\
\midrule
\rowcolor{colorMe!25} $M_{e}^{1}$ & 916.0  & $9.60\times10^4$ & 1.1 & 0.85 & 0.82 \\
\rowcolor{colorMe!25} $M_{e}^{2}$ & 952.2  & $8.05\times10^3$ & 1.9 & 0.92 & 0.86 \\
\rowcolor{colorMe!25} $M_{e}^{3}$ & 979.3  & $8.23\times10^2$ & 2.8 & 0.88 & 0.81 \\
\rowcolor{colorEe!35} $E_{e}^{1}$ & 893.1  & $1.58\times10^6$ & 1.5 & 0.19 & 0.06 \\
\rowcolor{colorEe!35} $E_{e}^{2}$ & 922.2  & $5.73\times10^4$ & 2.3 & 0.66 & 0.18 \\
\rowcolor{colorEe!35} $E_{e}^{3}$ & 944.2  & $2.79\times10^3$ & 3.2 & 0.69 & 0.17 \\
\rowcolor{colorMo!25} $M_{o}^{2}$ & 801.4  & $2.04\times10^3$ & 3.7 & 0.23 & 0.00 \\
\rowcolor{colorMo!25} $M_{o}^{4}$ & 823.7  & $7.67\times10^2$ & 6.1 & 0.13 & 0.01 \\
\rowcolor{colorMo!25} $M_{o}^{1}$ & 877.2  & $8.06\times10^5$ & 1.6 & 0.06 & 0.00 \\
\rowcolor{colorMo!25} $M_{o}^{2}$ & 903.7  & $3.06\times10^5$ & 2.4 & 0.09 & 0.01 \\
\rowcolor{colorMo!25} $M_{o}^{3}$ & 924.7  & $2.18\times10^4$ & 3.1 & 0.37 & 0.01 \\
\rowcolor{colorMo!25} $M_{o}^{4}$ & 941.3  & $1.35\times10^3$ & 4.0 & 0.39 & 0.01 \\
\rowcolor{colorMo!25} $M_{o}^{5}$ & 951.3  & $5.30\times10^2$ & 3.5 & 0.27 & 0.01 \\
\rowcolor{colorEo!60} $E_{o}^{1}$ & 1040.0 & $9.43\times10^6$ & 1.2 & 0.19 & 0.12 \\
\rowcolor{colorEo!60} $E_{o}^{2}$ & 1085.1 & $2.72\times10^5$ & 1.7 & 0.80 & 0.35 \\
\rowcolor{colorEo!60} $E_{o}^{3}$ & 1120.0 & $8.69\times10^3$ & 2.0 & 0.83 & 0.30 \\
\rowcolor{colorEo!60} $E_{o}^{4}$ & 1146.7 & $8.69\times10^2$ & 2.8 & 0.76 & 0.25 \\
\bottomrule
\end{tabular}
\end{table}
For the target $M_e^1$ mode, \autoref{tab:mode_properties} shows $\eta_\mathrm{out}^\mathrm{gui} = 0.82$ and $\eta_\mathrm{out}^\mathrm{tot} = 0.85$, a difference of $\sim3\%$ close to the scattering losses introduced by the adiabatic mode converter for this mode (see \SIref{subsec:supp_adiabatic_converter}). 
\newpage
\subsection{Asymmetric coupled cavity}
\label{subsec:supp_coupled_cavity}
\begin{figure*}[ht!]
  \includegraphics[width=1 \textwidth]{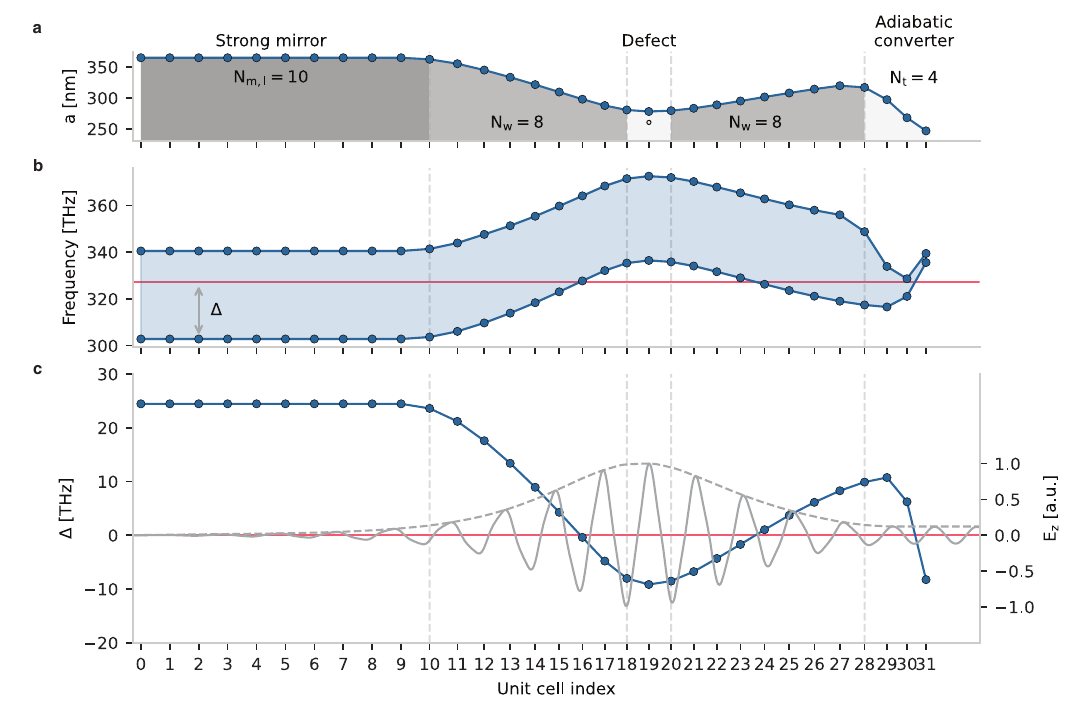}
\caption{\textbf{Asymmetric quasipotential well of the waveguide-coupled cavity.}
\textbf{a)} Lattice constant of each unit cell for a design with $N_{m,l}=10$, $N_w=8$, $N_{m,r}=0$, $N_t=4$, $a_l=365\,\mathrm{nm}$, and $a_r=325\,\mathrm{nm}$. Shaded regions mark the strong mirror, defect, and converter sections.
\textbf{b)} Frequencies of the $\Me$ air and dielectric band edges at $k_x=\pi/a$, evaluated per unit cell. The red line marks the $\vtwo$ ZPL; the double arrow indicates the quasipotential $\Delta$, the detuning between the ZPL and the dielectric band edge.
\textbf{c)} Quasipotential $\Delta$ (blue, left axis) and $E_z$ of the cavity mode along $y=z=0$ (gray, right axis) with its envelope (dashed). The high, wide barrier on the left ensures tight confinement; the lower barrier on the right enables outcoupling into the waveguide.}
\label{fig:supp_coupled_cav}
\end{figure*}

Combining the symmetric cavity with the adiabatic converter yields the waveguide-coupled cavity. Its outcoupling ratio $\eta_\mathrm{out} = \qint/(\qint+\qext)$ follows directly from \autoref{eq:Q_factors}. The coarse tuning knob for $\qext$ is the number of mirror cells on the waveguide side, $N_{m,r}$. Experimentally, $\qint$ typically falls well below its simulated value, so even $N_{m,r}=0$ may leave $\qext$ above $\qint$. A second, finer knob is therefore needed. Following Ref.~\cite{knallEfficientSourceShaped2022}, we additionally reduce the lattice constant $a_r$ of the waveguide-side mirror.

This tuning is conveniently visualised through the quasipotential $\Delta$ introduced in Ref.~\cite{knallEfficientSourceShaped2022}. Here, $\Delta$ is defined as the detuning between the ZPL and the local dielectric band edge at $k_x=\pi/a$, evaluated per unit cell (\autoref{fig:supp_coupled_cav}). The cavity mode is trapped in a potential well whose barrier width is set by $\nm+N_\mathrm{t}$ and whose height scales with $\auc$. An asymmetric design with a high, wide barrier on the left ($a_l=365\,\mathrm{nm}$, $N_{m,l}=10$) maintains tight confinement and negligible leakage through the strong mirror. A lower barrier on the right ($a_r<a_l$, $N_{m,r}=0$) enables controlled outcoupling into the waveguide.
\newpage
\subsection{Fabrication flow}
\label{subsec:supp_fabrication_flow}
The fabrication of the \cav begins by depositing a $\sim \SI{4}{\nano\meter}$ $\sio$ adhesion layer on the SiCOI substrate, then spin-coating hydrogen silsesquioxane (HSQ) to obtain a layer thickness of $\sim \SI{550}{\nano\meter}$. The thin $\sio$ layer significantly improves HSQ adhesion to the underlying 4H-SiC device layer.

HSQ is known to exhibit strong sensitivity to the proximity effect in electron-beam lithography \cite{hofmannGhostStateoftheartProcess2024}. To ensure accurate pattern transfer, we use the TRACER proximity-effect-correction (PEC) workflow developed by GenISys GmbH, which calibrates the electron-beam point-spread function (PSF) and exposure parameters (\SIref{subsec:supp_pec_calibration}). After electron-beam exposure, we develop the resist in MF322 to yield a high-resolution HSQ mask. We select MF322 for its relatively low contrast (see \SIref{subsec:supp_hsq_contrast}), which balances pattern fidelity and line edge roughness.

The pattern is transferred into the 4H-SiC device layer using inductively-coupled reactive-ion etching (ICP-RIE) with a gas mixture of $\mathrm{SF}_{6}/\mathrm{O}_{2}/\mathrm{HBr}/\mathrm{AR} = 6/6/7/1$ sccm. Adding HBr plays a crucial role in achieving near-vertical sidewalls by improving etch anisotropy (\SIref{subsec:supp_etch_sweep}). After etching, the remaining HSQ and the sacrificial $\sio$ layer are removed using HF (40$\%$), followed by cleaning in a mixture of $\mathrm{H}_{2}\mathrm{O}_{2}:\mathrm{H}_{2}\mathrm{H}\mathrm{SO}_{4} = 1:3$ at \SI{80}{\celsius} to remove residual by-products of the HF wet etch.
\subsection{PEC Calibration}
\label{subsec:supp_pec_calibration}
\begin{figure*}[ht!]
  \includegraphics[width=1 \textwidth]{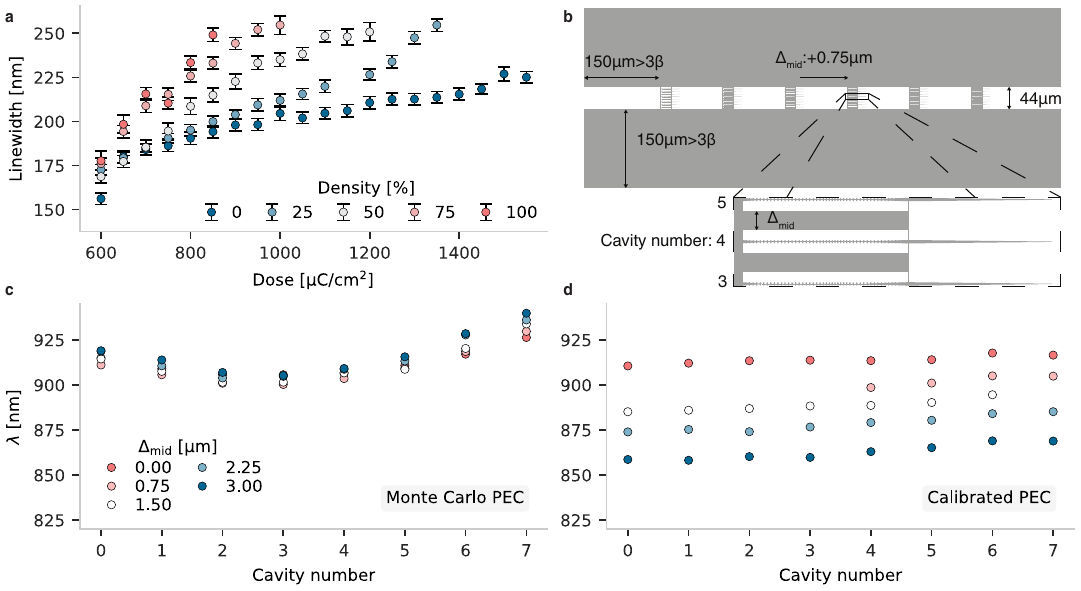}
  \caption{\textbf{Calibration and validation of PEC.} \textbf{a)} Measured linewidth as a function of exposure dose for calibration patterns with local pattern densities ranging from 0\% to 100\%. We extract linewidths from SEM images and verify them with AFM measurements. \textbf{b)} Test structure used to validate the calibrated PEC. Eight PhCCs are positioned within a \SI{44}{\micro\meter}-wide region between large support structures. The support structures exceed $3\beta$, so all cavities experience significant long-range proximity-effect contributions while exhibiting slightly different local pattern densities. To probe the accuracy of the extracted mid-range correction in the process calibration, we introduce additional exposed regions between neighboring PhCCs. We systematically vary the width of these regions, denoted by $\Delta_{\mathrm{mid}}$. \textbf{c-d)} Measured wavelength of the $\Me$ mode obtained using white-light spectroscopy for PhCCs fabricated using Monte Carlo PEC and the calibrated PEC, respectively.}
  \label{fig:supp_pec_calibration}
\end{figure*}
To improve the electron-beam lithography accuracy of the \cav, we calibrate the proximity effect correction (PEC) using the process-calibration workflow developed by GenISys GmbH \cite{greulUniversalApproachProcess2024}. The calibration combines Monte Carlo simulations of electron scattering with experimental linewidth measurements to extract process-specific correction parameters beyond those captured by electron scattering alone.\\
The calibration starts by simulating the electron scattering within the resits and the substratewith Tracer (GenISys GmbH). This provides the point spread function (PSF), which describes the spatial distribution of the absorbed energy of a single exposure point. The PSF can be approximated by a multi-gaussian function:
\begin{equation}
    \mathrm{PSF(r)} = \frac{g_{\rm \alpha}(r) + \nu g_{\rm \gamma}(r) + \eta g_{\rm \beta}(r)}{1 + \nu + \eta}.
\end{equation}
Here, $\mathrm{\alpha}$, $\mathrm{\gamma}$ and $\mathrm{beta}$ specify the short-, mid- and long-range scattering range, respectively. $\nu$ and $\eta$ determine the relative effect of \textbf{$\mathrm{g_{\rm \gamma}}$} and $\mathrm{g_{\rm \beta}}$ compared to $\mathrm{g_{\rm \alpha}}$.\\
After simulations, we add experimental data to further improve the PSF. To do this, we fabricate a standard process-calibration pattern of lines (\SI{200}{\nano\meter} width) with varying local pattern density and expose it over a dose range (\SIrange{600}{1500}{\micro\coulomb\per\centi\meter\squared}). We measure the linewidths from SEM images using automatic edge detection (ProSEM, GenISys GmbH) and verify the edge detection with AFM measurements. The resulting linewidth-versus-dose data is shown in \subfigref{fig:supp_pec_calibration}{a}. Together with the HSQ contrast curve in \SIref{subsec:supp_hsq_contrast}, these measurements serve as input to the TRACER calibration software (GenISys GmbH), which extracts the isofocal base dose, effective blur, mid-range correction parameters, and a constant bias. The results are presented in Tab. \ref{tab:supp_pec_parameters}. The large effective blur results from the relatively thick HSQ, which causes significant forward scattering.
\begin{table}[H]
\caption{Parameter values extracted from the process-calibration workflow.}
\label{tab:supp_pec_parameters}
\centering
\renewcommand{\arraystretch}{1.5}
\setlength{\tabcolsep}{10pt}
\begin{tabular}{llllll}
\hline
\textbf{Parameter} & \textbf{Base dose} & \textbf{Effective blur} & \textbf{$\gamma$} & \textbf{$\nu$} & \textbf{Constant bias} \\ \hline
\textbf{Value} & $\SI{742}{\micro\coulomb/\centi\meter^2}$ & $\SI{42}{\nano\meter}$ & $\SI{4831}{\nano\meter}$ & $0.45$ & $\SI{-1}{\nano\meter}$ \\ \hline
\end{tabular}
\end{table}
We then validate the calibrated PEC using the pattern layout shown in \subfigref{fig:supp_pec_calibration}{b}, where we place eight PhCCs within a region of width \SI{44}{\micro\meter} (with \SI{5}{\micro\meter} separation between the PhCCs). The design intentionally varies both the effective long-range and mid-range proximity effects of each individual PhCC. We vary the long-range effect by positioning large support structures at distances exceeding $3\beta$ to ensure a substantial long-range background-exposure contribution. In addition, we replicate these eight PhCCs, and now systematically vary the mid-range contribution by exposing additional regions between neighboring PhCCs. We parameterize the width of these regions by $\Delta_{\mathrm{mid}}$.

After fabrication, we obtain the fundamental $\Me$ mode similarly to \subfigref{fig:fabrication_pcc}{d}. We show the measured wavelengths of each PhCC fabricated using the conventional Monte Carlo PEC in \subfigref{fig:supp_pec_calibration}{c}. As $\Delta_{\mathrm{mid}}$ varies, the $\Me$ wavelength shows a consistent parabolic dependence on PhCC spatial position within the support structures, indicating that this PSF does not fully compensate for long-range proximity effects, while mid-range effects seem negligible. Furthermore, a small linear dependence on PhCC number is present.

The results obtained using the calibrated PEC, including short-range correction, are shown in \subfigref{fig:supp_pec_calibration}{d}. We include short-range correction because the extracted effective blur is approximately \SI{42}{\nano\meter}, comparable to the smallest critical dimensions of the \cav design. Compared with the Monte Carlo PEC, the parabolic wavelength dependence is largely removed, indicating substantially improved compensation of the long-range proximity effect. However, a systematic wavelength shift appears as a function of $\Delta_{\mathrm{mid}}$, suggesting that the extracted mid-range contribution is overestimated.

Both correction methods still show a linear dependence of the $\Me$ wavelength on the cavity number, so this effect is unlikely to come from electron scattering alone. Instead, we attribute this effect to writing-order-dependent changes in HSQ sensitivity, which have previously been associated with the diffusion of exposure-induced radicals in the resist \cite{olynickScanningXrayMicroscopy2006,casterQuantifyingReactionSpread2010}. To mitigate this effect in later device generations, we introduce additional spacing between neighboring PhCCs to reduce interactions between subsequently exposed structures.

Based on these measurements, we use the calibrated PEC with a zero mid-range weight ($\nu = 0$) for the \cav fabrication presented in the main text.

\subsection{HSQ Developers}
\label{subsec:supp_hsq_contrast}
\begin{figure*}[ht!]
  \includegraphics[width=1 \textwidth]{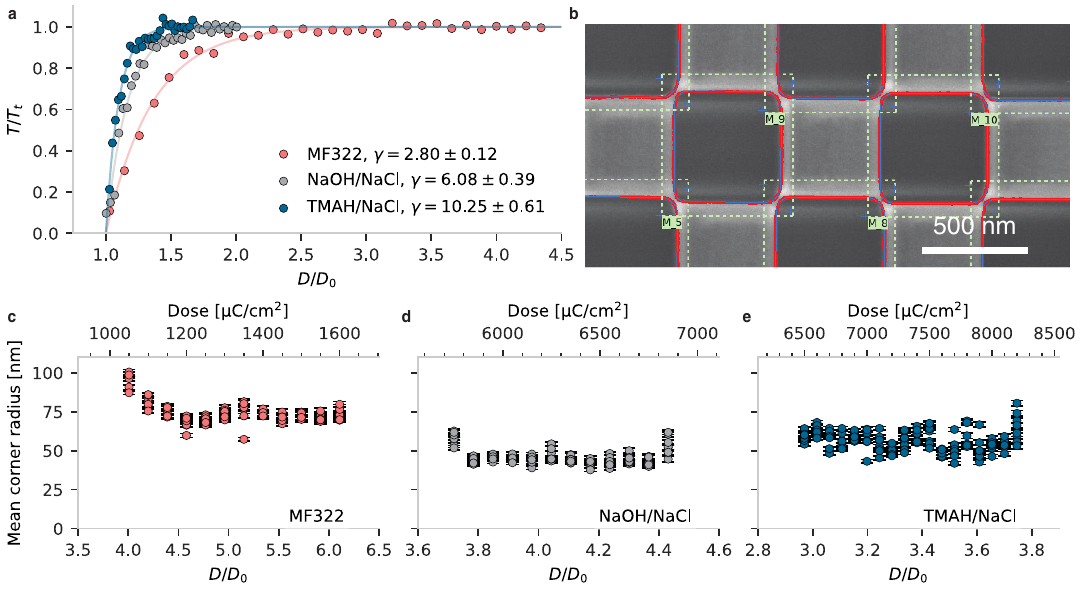}
  \caption{\textbf{Comparison HSQ developers} \textbf{a)} Contrast curves for HSQ developed in MF322, NaOH/NaCl and TMAH/NaCl, extracted from thickness measurements as a function of exposure dose. The fitted contrast values are $\gamma = 2.80 \pm 0.12$ (MF322), $\gamma = 6.08 \pm 0.39$ (NaOH/NaCl) and $\gamma = 10.25 \pm 0.61$ (TMAH/NaCl). \textbf{b)} SEM image of a checkerboard test structure in HSQ, with feature edges and corners extracted using automated edge detection (ProSEM, GenISys GmbH) to determine the mean corner radius. \textbf{c-e)} Mean corner radius as a function of exposure dose for each MF322, NaOH/NaCl and TMAH/NaCl, respectively. The dose is shown both in absolute units and normalised to the onset dose $D_{0}$ obtained from \textbf{a)}. The error bars indicate the fit mean error.}
  \label{fig:supp_hsq_contrast}
  \end{figure*}
To optimise the pattern transfer of HSQ for high-resolution fabrication, we compare three commonly used developers: MF322 (Microposit), NaOH (1 wt $\%$) with NaCl (4 wt$\%$) \cite{yangUsingHighcontrastSalty2007}, and TMAH (25$\%$) with NaCl (1 wt$\%$) \cite{abulnagaDesignFabricationRobust2025}. We characterize each developer's performance by resist contrast and achievable pattern resolution.

We prepare the samples by spinning at 4000 rpm, yielding a thickness of approximately 550 nm. After spinning, we bake the samples at \SI{90}{\celsius} for 2 minutes. The development for each developer is as follows:
\begin{itemize}
    \item \textbf{MF322:} Develop at \SI{50}{\celsius} for 2 minutes, followed by 1 minute in MF322:H$_{2}$O = 1:9 and finish by rinsing in H$_{2}$O for 1 minute.
    \item \textbf{NaOH/NaCl:} Develop at room temperature for 4 minutes, then rinse in H$_{2}$O for 1 minute \cite{yangUsingHighcontrastSalty2007}.
    \item \textbf{TMAH/NaCl:} Develop at \SI{30}{\celsius} with gentle agitation, followed by a 1-minute H$_{2}$O rinse \cite{abulnagaDesignFabricationRobust2025}
\end{itemize}
The HSQ contrast curves for the three developers are shown in \subfigref{fig:supp_hsq_contrast}{a}. We measure these curves by exposing \SI{200}{\micro\meter} by \SI{200}{\micro\meter} squares (without applying PEC) to increasing doses $D$, then measuring the HSQ thickness $T$ after development with a Bruker Dektak XT profilometer. The contrast $\gamma$ is extracted by fitting the curves with \cite{zigerGeneralizedApproachModeling1991}:
\begin{equation*}
    T = T_{t}\left(1 - e^{-\gamma \left( \frac{D}{D_{0}}-1 \right)}\right)
\end{equation*}
where $T_{t}$ is the resist thickness after spinning, and $D_{0}$ is the onset dose at which the resist becomes apparent.

Next, to quantify the pattern resolution, we analyse a checkerboard test structure in HSQ. An example SEM image is shown in \subfigref{fig:supp_hsq_contrast}{b}. We extract feature dimensions using automated edge detection (ProSEM, GenISys GmbH), which allows us to determine the mean corner radius of the rounded square corners. This corner radius matters because it relates to the fillet radius of the \cav. The extracted mean corner radius as a function of exposure dose is shown for each developer in \subfigref{fig:supp_hsq_contrast}{c-e}, where the dose is given both in absolute units and normalized to the onset dose derived from the contrast curves in \subfigref{fig:supp_hsq_contrast}{a}. We observe a clear trend that higher-contrast developers yield smaller corner radii. However, MF322 already provides sufficient corner radii for our \cav design. MF322 also offers practical advantages, namely fewer safety precautions and a lower exposure dose, which shortens writing time and thus increases throughput. A comparison with other developers and their effect on $\qint$ is left for future work. 

\subsection{Etch parameter sweep}
\label{subsec:supp_etch_sweep}
\begin{figure*}[ht!]
  \includegraphics[width=1 \textwidth]{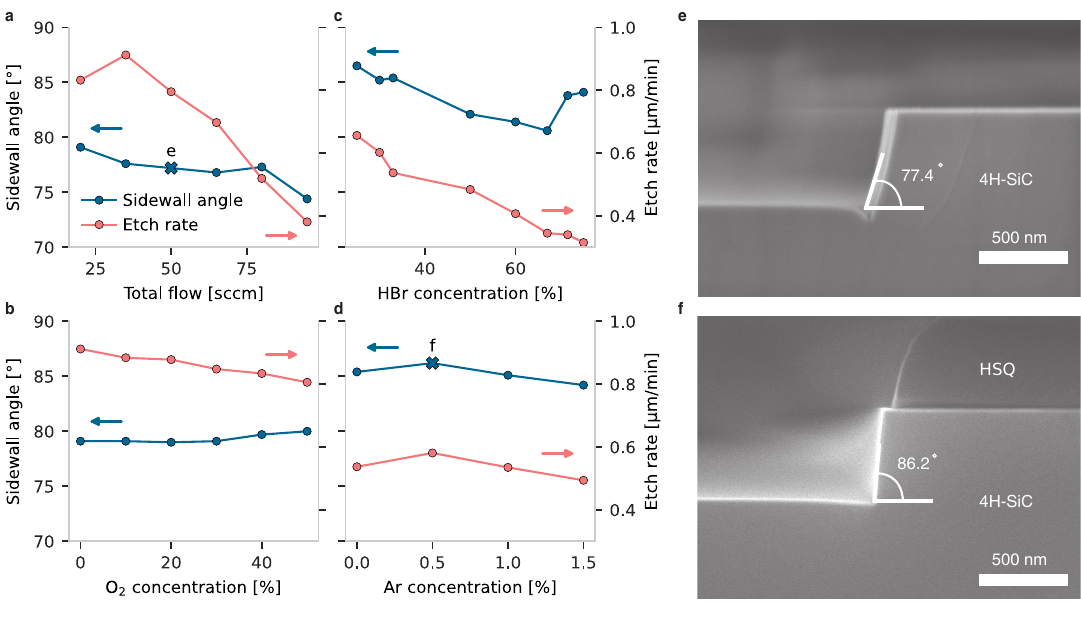}
  \caption{\textbf{Sweep of critical etching parameters} \textbf{a)} Measured sidewall angle as a function of total SF$_6$/O$_2$ flow rate. Cross indicates the SEM image shown in e). \textbf{b)} Sidewall angle as a function of the SF$_6$/O$_2$ ratio. \textbf{c)} Sidewall angle as a function of HBr concentration. \textbf{d)} Sidewall angle as a function of Ar concentration. Cross indicates the SEM image shown in f). \textbf{e)} Cross-sectional SEM image of a structure etched using the initial SF$_6$/O$_2$ recipe, corresponding to the cross in (a), yielding a sidewall angle of approximately $77^\circ$. \textbf{f)} Cross-sectional SEM image of a structure etched using the optimized SF$_6$/O$_2$/HBr/Ar recipe, corresponding to the cross in (d), yielding a sidewall angle of approximately $86\degree$.}
  \label{fig:supp_etch_sweep}
\end{figure*}

To transfer the HSQ mask into the 4H-SiC device layer, we developed an inductively coupled plasma reactive-ion etching (ICP-RIE) process optimized for high-aspect-ratio structures with near-vertical sidewalls.

The optimisation was performed using test structures consisting of \SI{4}{\micro\meter} wide trenches and pillars. After etching, we cleaved the samples and imaged them in an SEM to determine the sidewall angle. The resulting measurements are summarized in \subfigref{fig:supp_etch_sweep}{a-d}.

Starting from a conventional SF$_6$/O$_2$-based recipe, we first optimized the total gas flow and the fluorine-to-oxygen ratio. Reducing the total flow rate results in a noticeable improvement of the sidewall angle, which we attribute to reduced ion scattering in the plasma \cite{shulHandbookAdvancedPlasma2011}. In contrast, varying the oxygen concentration produced only minor changes in the etch anisotropy. The most significant improvement is obtained by introducing HBr. We attribute this to bromine-based sidewall passivation layers, which suppress lateral etching of both the HSQ mask and the 4H-SiC \cite{shulHandbookAdvancedPlasma2011}. Finally, adding a small Ar flow further increased etching directionality.

The optimal recipe identified from this study is given in \autoref{tab:supp_etch_parameters}. Using this recipe, sidewall angles of approximately \SI{86}{\degree} can be achieved, as shown in \subfigref{fig:supp_etch_sweep}{f}, compared to approximately \SI{77}{\degree} for the initial SF$_6$/O$_2$ process shown in \subfigref{fig:supp_etch_sweep}{e}. This recipe was subsequently used for the \cav fabrication reported in the main text.
\begin{table}[H]
\centering
\caption{Final etching parameters used for the fabrication of \cav.}
\label{tab:supp_etch_parameters}
\centering
\renewcommand{\arraystretch}{1.5}
\setlength{\tabcolsep}{10pt}
\begin{tabular}{lllllllll}
\hline
\textbf{Parameter} & \textbf{RF (W)} & \textbf{ICP (W)} & \textbf{SF$_6$ (sccm)} & \textbf{O$_2$ (sccm)} & \textbf{HBr (sccm)} & \textbf{Ar (sccm)} & \textbf{P (mbar)} & \textbf{T ($\celsius$)} \\ \hline
\textbf{Value} & 150 & 1500 & 7 & 7 & 6 & 1 & 0.003 & 20 \\ \hline
\end{tabular}
\end{table}
\newpage
\subsection{Top-excitation and reflection spectra}
\label{subsec:supp_cav_trans_ref}

\begin{figure*}[ht!]
  \includegraphics[width=1 \textwidth]{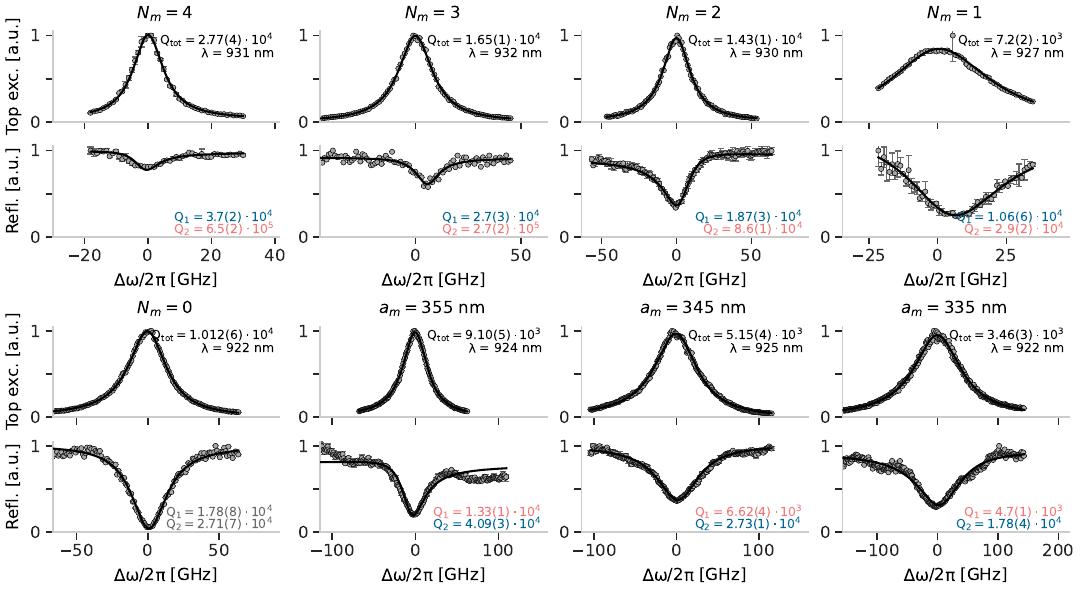}
  \caption{\textbf{Top-excitation and reflection spectra for all coupling designs.} For each design, the cavity with the highest $\qint$ is shown, with the top-excitation spectrum above the reflection spectrum. Designs are ordered by increasing outcoupling strength. We fit the top-excitation spectra with a Lorentzian, yielding $\qtot$ and the resonance wavelength $\lambda$. Reflection spectra are fitted with the DCM model (main text), giving $\mathrm{Q}_1$ and $\mathrm{Q}_2$, which are assigned to $\qext$ (red) and $\qint$ (blue). For $\nm = 0$ (grey), the cavity is close to critical coupling, and the assignment is ambiguous.}
  \label{fig:supp_cav_trans_ref}
\end{figure*}

\autoref{fig:supp_cav_trans_ref} shows top-excitation and reflection spectra for all coupling designs in \subfigref{fig:fabrication_pcc}{g}, using the cavity with the highest $\qint$ for each design. We fit the top-excitation spectra with a Lorentzian to obtain $\qtot$, and the reflection spectra with the DCM model from the main text, yielding two quality factors, $\mathrm{Q}_1$ and $\mathrm{Q}_2$. Following the trend across designs, we assign the quality factor that decreases with increasing coupling strength to $\qext$ and the approximately constant one to $\qint$. For $\nm = 0$, both values are similar and the reflection drops to nearly zero on resonance, indicating that this cavity is close to critical coupling. Here, the two quality factors cannot be assigned unambiguously.
\subsection{Emitter-cavity overlap and yield}
\label{subsec:supp_implantation}

The cooperativity in \autoref{eq:cooperativity} scales with the total emitter-cavity overlap $\zetatot = \zeta_\mathrm{spat}\,\zeta_\mathrm{pol}\,\zeta_\mathrm{spec}$. Here, $\zeta_\mathrm{spat}$ is the normalised mode intensity at the emitter position, $\zeta_\mathrm{pol}$ the overlap between the PhCC field polarisation and the emitter dipole, and $\zeta_\mathrm{spec}$ accounts for spectral detuning between the emitter and the PhCC. The product $\zeta_\mathrm{spat}\,\zeta_\mathrm{pol}$ is fixed by the emitter position, whereas $\zeta_\mathrm{spec} \leq 1$ can be adjusted afterward by tuning the PhCC. A PhCC with a given $\zeta_\mathrm{spat}\,\zeta_\mathrm{pol}$ can therefore be operated at any $\zetatot$ up to that value.

\begin{figure*}[ht!]
  \includegraphics[width=1 \textwidth]{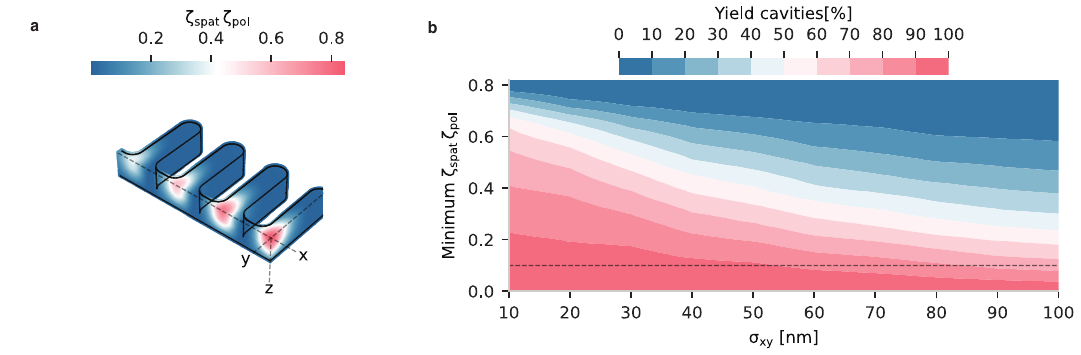}
 \caption{\textbf{Emitter-cavity overlap and PhCC yield.} \textbf{a)} Simulated spatial and polarisation overlap $\zeta_\mathrm{spat}\,\zeta_\mathrm{pol}$ of the $\Me$ mode in the \cav. Because this mode is symmetric around the $x=0$, $y=0$, and $z=0$ planes, we show one-eighth of the PhCC. The dashed lines indicate the $x$, $y$, and $z$ axes, which intersect at the PhCC center. \textbf{b)} Fraction of \cav reaching at least a given $\zeta_\mathrm{spat}\,\zeta_\mathrm{pol}$ as a function of the lateral positioning accuracy $\sigma_{\mathrm{xy}}$, for emitters with a \SI{25}{\kilo\electronvolt} implantation energy. The dashed line marks $\zetatot = 0.1$, used in the main text.}
  \label{fig:supp_implantation}
\end{figure*}

\subfigref{fig:supp_implantation}{a} shows the simulated $\zeta_\mathrm{spat}\,\zeta_\mathrm{pol}$ in the Fishbone PhCC. To estimate the effect of positioning inaccuracy, we sample \num{5000} emitter positions per $\sigma_{\mathrm{xy}}$. The lateral positions follow a Gaussian distribution with standard deviation $\sigma_{\mathrm{xy}}$ located at the center of the \cav, and the depths follow the implantation profile of \SI{25}{\kilo\electronvolt} $\mathrm{He^+}$ ions simulated with SRIM.\cite{zieglerSRIMStoppingRange2010} For each position, $\zeta_\mathrm{spat}$ and $\zeta_\mathrm{pol}$ are evaluated from the simulated PhCC field, assuming a dipole oriented along the c-axis. From these samples, we compute the fraction of PhCCs that exceed a minimum $\zeta_\mathrm{spat}\,\zeta_\mathrm{pol}$ (\subfigref{fig:supp_implantation}{b}). For a lateral positioning accuracy of $\sigma_{\mathrm{xy}} = \SI{50}{\nano\meter}$,\cite{schröderScalableFocusedIon2017} roughly \SI{90}{\percent} of the PhCCs reach $\zetatot = 0.1$, which we use for \subfigref{fig:detection_prob}{b,c}.

\newpage
\subsection{Numerical model of the pulsed excitation}
\label{subsec:supp_numerical_details}
\subsubsection{PhCC decay rates}
We model the PhCC solely via the Purcell-enhanced decay rates $\Gamma_j = (1 + C_j)/\tau_j$ and the collection probabilities $\beta_{e,j}$. This assumes the weak-coupling (bad-cavity) regime, where the PhCC field follows the emitter adiabatically. Using $C = 4g^2/(\kappa\gamma)$ and $\gamma = 1/\tau_2$, the coupling strength $g/2\pi \approx \SI{0.65}{\giga\hertz}$ ($\zetatot = 0.1$) is independent of $\qext$, whereas $\kappa/2\pi$ varies from \SI{19}{\giga\hertz} ($\qext = 10^6$) up to \SI{3.3}{\tera\hertz} ($\qext = 10^2$). As a result, $g/\kappa \leq 0.03$ across the entire parameter range. The A1 transition is detuned by $\Delta$ from the cavity resonance, lowering its cooperativity to $C_1 = C_2/[1 + (2\Delta/\kappa)^2]$, but this effect is negligible since $\Delta<<\kappa$.

\subsubsection{Optical Bloch equations}
For each spin component, we have $\rho_{gg} = \bra{g}\rho\ket{g}$, $\rho_{ee} = \bra{e}\rho\ket{e}$ and $\rho_{ge} = \bra{g}\rho\ket{e} = \rho_{eg}^*$. With
\begin{equation}
    H = \frac{\Omega(t)}{2}\left(\ket{e}\bra{g} + \ket{g}\bra{e}\right) + \delta\ket{e}\bra{e}, \qquad L = \sqrt{\Gamma_{\rm r}}\ket{g}\bra{e}, \qquad M = \sqrt{\Gamma_{\rm ICS}}\ket{m}\bra{e},
\end{equation}
where $\delta = 0$ for the target transition (A2) and $\delta = \Delta$ for the unwanted transition (A1), the matrix elements of \autoref{eq:lindblad} are the optical Bloch equations \cite{cohen-tannoudjiAtomPhotonInteractionsBasic2024}:
\begin{align}
    \dot\rho_{ee} &= \Omega(t)\,\mathrm{Im}\,\rho_{ge} - (\Gamma_{\rm r} + \Gamma_{\rm ICS})\rho_{ee}, \label{eq:S_ee}\\
    \dot\rho_{gg} &= -\Omega(t)\,\mathrm{Im}\,\rho_{ge} + \Gamma_{\rm r}\,\rho_{ee}, \label{eq:S_gg}\\
    \dot\rho_{mm} &= \Gamma_{\rm ISC}\,\rho_{ee}, \label{eq:S_mm}\\
    \dot\rho_{ge} &= -\frac{i\Omega(t)}{2}\left(\rho_{ee} - \rho_{gg}\right) + \left(i\delta - \frac{\Gamma_{\rm r} + \Gamma_{\rm ICS}}{2}\right)\rho_{ge}, \label{eq:S_ge}
\end{align}
Here we use that $\rho_{ge}=\rho_{eg}^{\ast}$ and thus $(\rho_{ge} - \rho_{eg}) = 2i\,\mathrm{Im}\,\rho_{ge}$. The coherences between $\ket{m}$ and the other states are zero, as the Hamiltonian does not couple to $\ket{m}$ and the intersystem crossing populates it incoherently. We therefore solve these four equations rather than the complete density matrix. For each spin component, they encode the same information, and the decay appears only in two terms $\Gamma_{\rm r}\rho_{ee}$ and $\Gamma_{\rm ISC}\rho_{ee}$, in \autoref{eq:S_gg} and \autoref{eq:S_mm}. As a result, only these terms need to be adapted to incorporate the decay counting introduced in the next section.

\subsubsection{Counting decays}
To resolve the temporal evolution by the number of decay events, we decompose each element into $\rho_{xy}^{(n,m)}$, the part of the density matrix corresponding to trajectories that undergo $n$ decays before and $m$ decays after the detection gate \cite{srinivasPhotonCountingProbabilities1981}. The drive and damping terms in \autoref{eq:S_ee}-\autoref{eq:S_ge} act within each $(n,m)$ and remain unchanged. Only the terms corresponding to a decay event in \autoref{eq:S_gg} and \autoref{eq:S_mm} transfer population to the next counter. For $t<t_{\rm gate}$:
\begin{align}
    \dot\rho_{gg}^{(n,m)} &= -\Omega(t)\,\mathrm{Im}\,\rho_{ge}^{(n,m)} + \Gamma_{\rm r}\,\rho_{ee}^{(n-1,m)},\\
    \dot\rho_{mm}^{(n,m)} &= \Gamma_{\rm ISC}\,\rho_{ee}^{(n-1,m)},
\end{align}
with $\rho^{(-1,m)}=0$. For $t > t_{\rm gate}$, the decay raises $m$ instead of $n$. These equations are \autoref{eq:counting} written in matrix elements. Summing over $n$ and $m$ recovers \autoref{eq:S_ee}-\autoref{eq:S_ge}.

We keep $n, m \in \{0, 1, 2\}$, with the last counter collecting all trajectories with two or more decays. Population moves only to higher counters, so the lower counters never feel this truncation, and the error model for the Bell-state fidelity distinguishes only zero, one, and two or more decays.

\subsubsection{Pulse window, time gate and readout}
We integrate the Gaussian pulse over $t \in [-5\sigma, 5\sigma]$. We initialize the system in $\rho_{gg}^{(0,0)} = 1$ at $t=-5\sigma$, and evaluate the evolution in two intervals. During the first interval, from $-5\sigma$ to $t_{\rm gate}=3\sigma$, decay events increase $n$. During the second interval, from $t_{\rm gate}$ to $5\sigma$, decay events increase $m$. This latter interval includes the pulse tail beyond the gate, which still contains some power and may re-excite the emitter. For $t>5\sigma$, the drive is negligible, and the remaining excited-state population decays exactly once after the gate, either radiatively or through the intersystem crossing. The decay statistics are therefore:
\begin{equation}
\label{eq:decay_statistics}
    P_j(n,m) = \rho_{gg}^{(n,m)}(5\sigma) + \rho_{mm}^{(n,m)}(5\sigma) + \rho_{ee}^{(n,m-1)}(5\sigma).
\end{equation}
\newpage
\subsection{Remote entanglement fidelity model}
\label{subsec:supp_entanglement_fidelity}
We adopt the error model of Waas et al.\cite{waasTinVacancyCenterDiamond2026} and restrict our analysis to error mechanisms that depend on the PhCC parameters and the excitation pulse. For simplicity, we assume other sources of infidelity (photon distinguishability, initialisation, MW $\pi$-pulse and dark counts) are negligible, and both nodes are identical. Here we derive the model inputs from the decay statistics $P_j(n,m)$ \autoref{eq:decay_statistics}.

\subsubsection{Click probabilities}
Each decay after the gate is detected independently with probability $d_{\rm j} = \eta_{\rm det}\beta_{\rm e,j}$, so a spin component with $m$ post-gate decays gives a click with probability $1-(1-d_{\rm j})^{m}$. However, as we set $t_{gate} = 3\sigma$ in our simulations, we can ignore $m>2$ as it occurs in fewer than $2\cdot10{-6}$ of the heralded events over the full parameter range. We therefore set $m \in {0,1}$, so a spin component gives at most one photon after the gate. With $\bar P_j(m) = \sum_n P_j(n,m)$, the click probabilities per round of the target (A2, $\ket{g_2}$) and unwanted (A1, $\ket{g_1}$) components are:
\begin{align}
    p = d_2\,\bar P_2(1), \qquad q = d_1\,\bar P_1(1),
\end{align}
respectively. 

\subsubsection{Dephasing, double excitation and dark-state scattering}
Ideally, a heralding event corresponds to exactly one decay of the target transition, and nothing else. Any additional decay leaves a photon or phonon in the environment that is correlated with the spin state. This provides which-node information and thus dephases the entangled state. Two processes contribute to this error.

First, the target transition may decay more than once. A herald requires a single decay after the detection gate, which occurs with probability $\bar P_2(1)$, regardless of what happened during the pulse. Only a fraction $P_2(0,1)/\bar P_2(1)$ of these events contain no additional decay during the pulse. The remaining fraction is the double-excitation probability:
\begin{equation}
    p_{\rm de}^{\rm b} = 1 - \frac{P_2(0,1)}{\bar P_2(1)}.
\end{equation}

Second, the unwanted transition may decay without being detected. A herald requires that the unwanted transition gives no click. This happens either when it does not decay after the gate, $\bar P_1(0)$, or when it decays once but the photon is lost, $(1-d_1)\,\bar P_1(1)$. Of these events, only the fraction in which the unwanted transition did not decay at all, $P_1(0,0)$, leaves the spin state undisturbed. The remaining fraction is the probability of an undetected decay:
\begin{equation}
    p_{\rm de}^{\rm d} = 1 - \frac{P_1(0,0)}{\bar P_1(0) + (1-d_1)\,\bar P_1(1)}.
\end{equation}

A node preserves the coherence of the entangled state only if neither process occurs. Because the microwave $\pi$ pulse between the two rounds of the Barrett-Kok protocol flips the spin, each node is exposed to the target transition in one round and to the unwanted transition in the other. The dephasing probability per node (assuming no spin flips after excitation) is therefore
\begin{equation}
    p_{\rm de} = 1 - (1 - p_{\rm de}^{\rm b})(1 - p_{\rm de}^{\rm d}).
\end{equation}
The coherence of the heralded state is reduced by the probability that neither node dephases. This corresponds to the dephasing channel of Waas et al.\cite{waasTinVacancyCenterDiamond2026} with $P_{\rm de} = 1 - (1 - p_{\rm de})^2$ for identical nodes.

\subsubsection{False heralds}
A false herald occurs when a click from the unwanted transition of one node is mistaken for a click from the target transition. Per round, the target transition clicks with probability $p$ and the unwanted transition with probability $q$. The false-herald fraction $p_{\rm off} = q/(p+q)$ from the main text can be rewritten as the ratio of false to true clicks:
\begin{equation}
    \epsilon = \frac{q}{p} = \frac{p_{\rm off}}{1 - p_{\rm off}}.
\end{equation}
Following Waas et al.\cite{waasTinVacancyCenterDiamond2026}, we treat false heralds to first order in $\epsilon$, i.e., we include events with at most one false click.

How a false click affects the heralded state depends on the initial spin configuration of the two nodes. For $\ket{g_2g_1}$ and $\ket{g_1g_2}$, each round contains one target and one unwanted transition. A false click can replace the true click in either round, adding a weight of $2pq$, assuming $(1-p)\approx 1$ and $(1-q)\approx 1$. For $\ket{g_2g_2}$ and $\ket{g_1g_1}$, which ideally never herald, one round contains two target transitions, giving a click with probability $2p$. The other round contains two unwanted transitions, which can only give a false click, with probability $2q$, so these configurations add a weight $4pq$. In both cases, the false heralds add the configurations incoherently, since the click no longer erases the which-node information. Normalising to the weight $2p^2$ of a correct herald and using $\epsilon = q/p$ gives
\begin{equation}
    \tilde\rho \propto \ket{\Psi^-}\bra{\Psi^-} + \epsilon\left(\ket{01}\bra{01} + \ket{10}\bra{10}\right) + 2\epsilon\left(\ket{00}\bra{00} + \ket{11}\bra{11}\right),
\end{equation}
in the basis $\ket{0} = \ket{g_2}$, $\ket{1} = \ket{g_1}$. The first term is the target Bell state; the other terms are the incoherent additions from false heralds. This corresponds to the off-resonant-excitation term of Waas et al.~\cite{waasTinVacancyCenterDiamond2026} with $p_{\rm off,A} = p_{\rm off,B} = \epsilon/2$.

\subsubsection{Influence of a PhCC and pulse duration}
\begin{figure*}[ht!]
  \includegraphics[width=\textwidth]{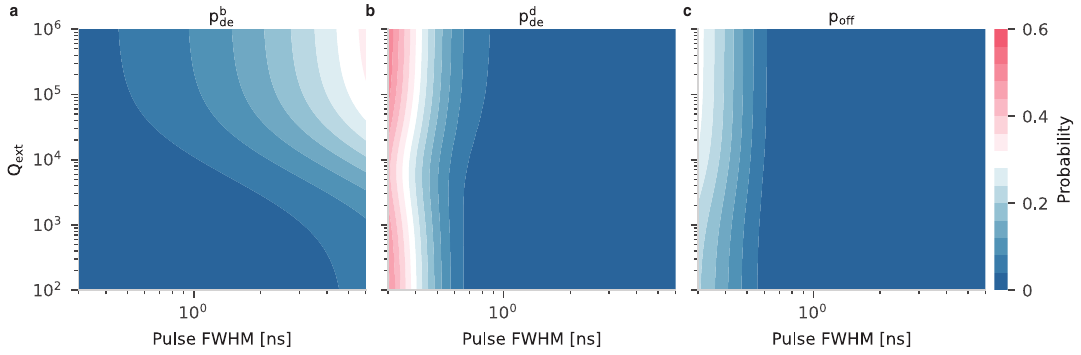}
  \caption{\textbf{Individual error contributions to the Bell-state fidelity.} \textbf{a)} Double-excitation probability $p_\mathrm{de}^\mathrm{b}$, \textbf{b)} undetected-decay probability $p_\mathrm{de}^\mathrm{d}$, and \textbf{c)} false-herald fraction $p_\mathrm{off}$, as a function of $\qext$ and the FWHM of the optical $\pi$ pulse, for $\qint = \num{1.7e4}$ and $\zetatot = 0.1$. All probabilities are conditioned on a detected herald.}
  \label{fig:supp_individual_errors}
\end{figure*}

\autoref{fig:supp_individual_errors} shows the individual contributions $p_{\rm de}^{\rm b}$, $p_{\rm de}^{\rm d}$, and $p_{\rm off}$ to the fidelity in \subfigref{fig:detection_prob}{f}. Double excitation ($p_{\rm de}^{\rm b}$) increases for longer pulses and larger $\qext$, where the Purcell-reduced lifetime $\tauc$ becomes comparable to the pulse duration. Undetected decays ($p_{\rm de}^{\rm d}$) and false heralds ($p_{\rm off}$) both originate from off-resonant excitation of the $\mathrm{A}_1$ transition, and are significant only for short pulses, whose spectral bandwidth becomes comparable to $\Delta$. For larger $\qext$, the shorter lifetime broadens the $\mathrm{A}_1$ transition (\subfigref{fig:detection_prob}{d}) and increases the number of decays during the pulse, which are never detected, so that $p_{\rm de}^{\rm d}$ extends to slightly longer pulses. Around the optimal $\qext$, $p_{\rm de}^{\rm d}$ is slightly reduced, because the higher collection probability $\betae$ turns a larger fraction of the $\mathrm{A}_1$ decays into detected clicks rather than undetected decays. The fidelity is therefore limited by off-resonant excitation for short pulses and by double excitation for long pulses and high $\qext$.

\subsubsection{Bell-state fidelity}
\label{subsec:supp_bellstate_fidelity}
Double excitation acts on the heralded state through a dephasing channel, $\rho \rightarrow (1 - r)\,\rho + r\,Z_A\rho Z_A$ with $r = (1 - \lambda)/2$.\cite{waasTinVacancyCenterDiamond2026} This process preserves all populations while reducing the coherence between $\ket{01}$ and $\ket{10}$ by $1 - 2r = \lambda = (1 - p_{\rm de})^2$ for identical nodes. Since the false-herald contributions are diagonal, they remain unchanged under the dephasing channel. The elements of the heralded state that determine the fidelity are:
\begin{equation}
    \rho_{01,01} = \rho_{10,10} = \tfrac{1}{2} + \epsilon, \qquad
    \rho_{01,10} = -\tfrac{1}{2}(1 - p_{\rm de})^2, \qquad
    \mathrm{Tr}\,\rho = 1 + 6\epsilon.
\end{equation}
With $\ket{\Psi^-} = (\ket{01} - \ket{10})/\sqrt{2}$, the Bell-state fidelity is
\begin{equation}
\label{eq:fidelity}
    F = \frac{\bra{\Psi^-}\tilde\rho\ket{\Psi^-}}{\mathrm{Tr}\,\tilde\rho}
      = \frac{1 + 2\epsilon + (1 - p_{\rm de})^2}{2\,(1 + 6\epsilon)}.
\end{equation}

\subsubsection{Spin flips through the metastable states}
\label{sec:SI_spinflips}

An emitter that decays through the intersystem crossing is shelved in the metastable states, with lifetimes of \SI{0.2}{\micro\second} (MS1) and \SI{3}{\micro\second} (MS2)\cite{liuSiliconVacancyCenters2024}. For the target transition, \SI{24}{\percent} of these decays go to MS1 and \SI{76}{\percent} to MS2. With a separation of \SI{600}{\nano\second} between the two optical $\pi$ pulses\cite{bernienHeraldedEntanglementSolidstate2013}, a shelved emitter returns to a ground state before the second round with probability
\begin{equation}
P_{\rm ret} = 0.24\left(1-e^{-600/200}\right) + 0.76\left(1-e^{-600/3000}\right) \approx 0.37 .
\end{equation}
For simplicity, we assume that it returns to either ground state with equal probability. The returned spin is then a fully mixed state, so the return time relative to the MW pulse becomes irrelevant. Weighted over the two metastable states, the measured ratio is closer to 75 to 25, favouring the bright state\cite{liuSiliconVacancyCenters2024}.

Most spin flips are rejected by the two-round herald. A node that is shelved during the round in which it should click gives no herald. A dark node that shelves after off-resonant excitation is already counted in $p_{\rm de}^{\rm d}$, because every decay of the dark node, radiative or not, removes the coherence. If such a node returns, it ends up in the correct spin state or gives no click in the second round.

The only case that leads to an additional error starts with both nodes bright. One node clicks in the first round, while the other is shelved without a click. This happens with probability $P_{\rm sh}$. After the microwave pulse, the node that clicked becomes dark. The shelved node returns in the bright state with probability $P_{\rm ret}/2$ and gives the click in the second round. Relative to the correct heralds, the probability of a spin flip is:
\begin{equation}
p_{\rm sf} = \frac{1}{2} P_{\rm sh} P_{\rm ret}.
\end{equation}
A spin flip leaves the nodes in a mixed state of $|01\rangle$ and $|10\rangle$. Since there is an equal possibility to end up in either state, the spin flips add as follows to the heralded state:
\begin{equation}
\rho \rightarrow \frac{\rho + \frac{p_{\rm sf}}{2}\left(|01\rangle\langle01| + |10\rangle\langle10|\right)}{1 + p_{\rm sf}}.
\end{equation}
We take $P_{\rm sh}$ directly from the simulation as $\rho_{mm}(5\sigma) + \rho_{ee}(5\sigma).$. Because the intersystem crossing is not Purcell-enhanced, the fraction of decays to the metastable states decreases with cooperativity as $\frac{1-\eta_{\rm QE}}{1 + C}$, where $P_{\rm sh}$ closely follows this trend depending on double excitation probability and excited-state population. As a result, $p_{\rm sf} \approx 0.03$ at the optimum, compared with $0.07$ for the bare emitter. Adding spin flips to the model of Waas et al.\cite{waasTinVacancyCenterDiamond2026} and equation \autoref{eq:fidelity}, the fidelity becomes:
\begin{equation}
F = \frac{1 + 2\varepsilon + p_{\rm sf} + (1-p_{\rm de})^2}{2\,(1 + 6\varepsilon + p_{\rm sf})} .
\end{equation}

\newpage
\subsection{Dependence on $\qint$, $\zetatot$, and $V$}
\label{subsec:supp_param_sweep}

\begin{figure*}[ht!]
  \includegraphics[width=\textwidth]{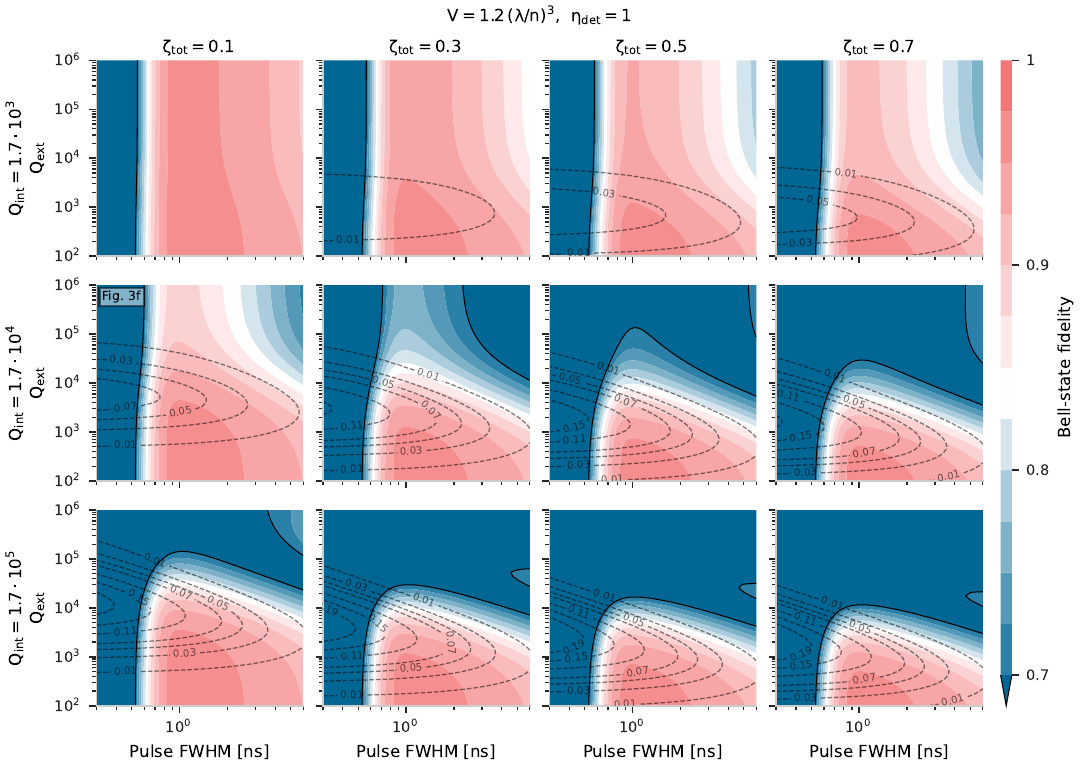}
  \caption{\textbf{Bell-state fidelity for different intrinsic quality factors and emitter-cavity overlaps.} Bell-state fidelity $F$ as a function of $\qext$ and pulse FWHM for $\qint = \num{1.7e3}$, \num{1.7e4}, and \num{1.7e5} (rows) and $\zetatot = 0.1$, 0.3, 0.5, and 0.7 (columns), with $V = 1.2(\lambda/n)^3$ and unit detection efficiency. Dashed lines are contours of the per-attempt success probability $\frac{1}{2}\etazpl^2$, and the solid black line marks $F = 0.7$. The panel corresponding to \subfigref{fig:detection_prob}{f} is labeled.}
  \label{fig:supp_sweep_qint_zeta}
\end{figure*}

\begin{figure*}[ht!]
  \includegraphics[width=\textwidth]{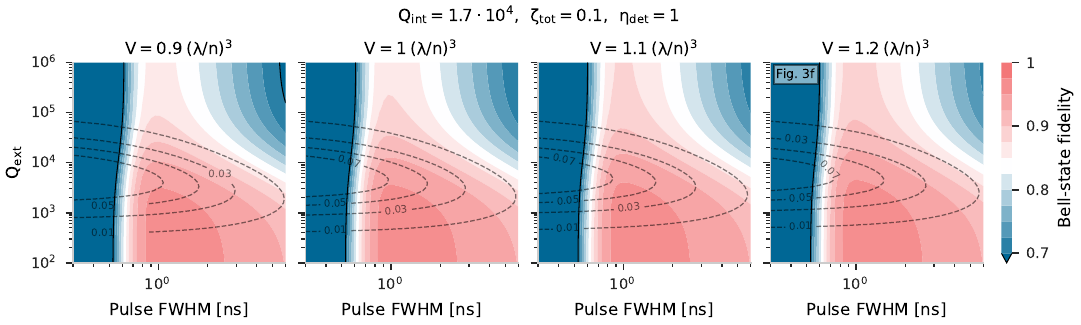}
  \caption{\textbf{Bell-state fidelity for different mode volumes.} Bell-state fidelity $F$ as a function of $\qext$ and pulse FWHM for mode volumes $V = 0.9$ to $1.2\,(\lambda/n)^3$, with $\qint = \num{1.7e4}$, $\zetatot = 0.1$, and unit detection efficiency. Dashed lines are contours of the per-attempt success probability $\frac{1}{2}\etazpl^2$, and the solid black line marks $F = 0.7$. The panel corresponding to \subfigref{fig:detection_prob}{f} is labeled.}
  \label{fig:supp_sweep_volume}
\end{figure*}

 We also investigate the trade-off between success probability and fidelity depending on the cavity and emitter parameters; we repeat the simulation of \subfigref{fig:detection_prob}{f} for different values of $\qint$ and $\zetatot$ (\autoref{fig:supp_sweep_qint_zeta}) and of the mode volume $V$ (\autoref{fig:supp_sweep_volume}). All three parameters act through the cooperativity, and thereby through the excited-state lifetime $\tauc$. This sets the double-excitation probability $p_{\rm de}^{\rm b}$ and affects the undetected-decay probability $p_{\rm de}^{\rm d}$ (\SIref{subsec:supp_entanglement_fidelity}). The false-herald fraction $p_{\rm off}$ is set by the pulse bandwidth relative to $\Delta$ and is hardly affected by these parameters. As a result, the $\pi$-pulse duration at which the fidelity is highest over a large range of $\qext$ remains around \SI{0.95}{\nano\second} for all parameter sets.

For the achieved $\qint = \num{1.7e4}$, increasing $\zetatot$ increases the cooperativity and thus the success probability. The correspondingly shorter lifetime, however, increases $p_{\rm de}^{\rm b}$ and $p_{\rm de}^{\rm d}$, which slightly reduces the achievable fidelity. To maintain the same fidelity at the higher success probability, therefore, we need a lower $\qext$, which lengthens the lifetime again. 

At fixed $\zetatot$, increasing $\qint$ also increases the success probability, but with only a small change in the achievable fidelity and in the optimal $\qext$. For $\qext \ll \qint$, the total quality factor is dominated by $\qext$, so a higher $\qint$ barely changes the cooperativity and lifetime, and mainly increases the fraction of cavity photons coupled into the waveguide.

Both improvements are challenging in practice. A higher $\zetatot$ requires more accurate emitter positioning and significantly reduces the fraction of cavities that reach it (\SIref{subsec:supp_implantation}), so $\zetatot = 0.1$ gives the highest device yield. A higher $\qint$ requires improvements in both material quality and fabrication, where the latter is already extensively optimised (\SIref{subsec:supp_fabrication_flow}).

Varying the mode volume leaves the fidelity profile largely unchanged, while the success probability increases for smaller mode volumes (\autoref{fig:supp_sweep_volume}). This is expected, since the cooperativity scales as $C \propto \zetatot/V$ (\autoref{eq:cooperativity}), so a smaller mode volume has the same effect as a proportionally larger emitter-cavity overlap. Over the range of mode volumes considered, the resulting change in lifetime, and thus in $p_{\rm de}^{\rm b}$ and $p_{\rm de}^{\rm d}$, is small.

\newpage

\subsection{Optical Setup}
\label{subsec:supp_optical_setup}
\begin{figure*}[ht!]
  \includegraphics[width=1\textwidth]{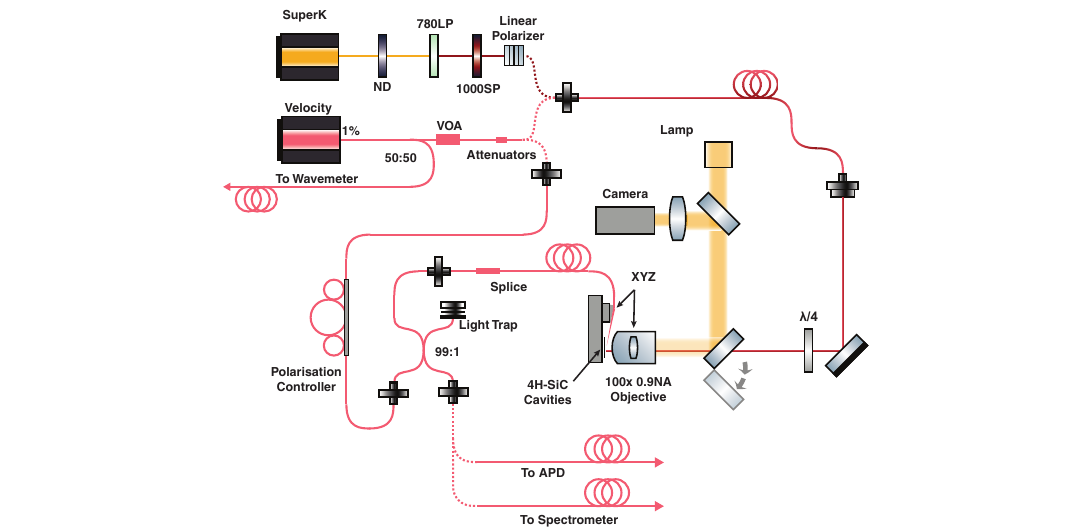}
  \caption{\textbf{Optical setup.} Details on the setup are described in the text.}
  \label{fig:supp_optical_setup}
\end{figure*}

The experiments were performed using two laser sources and the optical setup schematically illustrated in \autoref{fig:supp_optical_setup}.

\textbf{Resonant laser path.} A tunable resonant laser (Spectra-Physics Velocity 
TLB-6718-P, center wavelength \SI{917}{\nano\meter}, tuning range 
\SIrange{890}{940}{\nano\meter}) is coupled into the setup and first passed through 
a 99:1 fiber beamsplitter, where 99\% of the power is routed to another setup. The 
remaining 1\% is directed to a 50:50 beamsplitter, splitting the light between 
the wavemeter (HighFinesse WS/U-10U) for frequency locking and the setup. The optical power is subsequently controlled using a variable optical attenuator 
(VOA, Thorlabs V800A) in combination with fixed attenuators. The light can be directed along two paths: (i) coupled to free space via a zoom fiber collimator (Thorlabs ZC618APC), or (ii) guided through a fiber polarization controller (Thorlabs MPC302) and a 99:1 fiber beamsplitter, before being spliced to a tapered fiber. The tapered fiber is mounted on a three-axis piezoelectric positioning stage (SmarAct CLS-3232) and coupled to the SiC tapered waveguides. The reflected or transmitted light from the tapered fiber is routed back through the 99:1 beamsplitter to either an avalanche photodiode detector (APD, Laser Components COUNT-50N) or a spectrometer (Princeton Instruments SpectraPro HRS-500 equipped with a PIXIS 100B CCD camera, \SI{1800}{\gram\milli\meter} grating, \SI{500}{\nano\meter} blaze wavelength, spectral resolution \SI{0.033}{\nano\meter}).

\textbf{Broadband laser path.} A broadband pulsed supercontinuum laser (NKT Photonics SuperK Compact) is spectrally filtered using a neutral density (ND) filter, a long-pass filter, and a short-pass filter to select the desired wavelength range. The filtered beam then passes through a linear polarizer before being coupled into the setup's free-space optical path.

\textbf{Free-space excitation and imaging.} Both laser paths can be directed into the free-space arm of the setup to excite photonic cavities from the top. The excitation beam passes through a $\lambda/4$ waveplate for polarisation control before being focused onto the sample through a high-NA microscope objective (Olympus MPLFLN 100$\times$, NA=0.9) mounted on a three-axis piezoelectric stage (Physik Instrumente Q-545.140). A flip mirror and a 50:50 pellicle beamsplitter (Thorlabs BP150) allow the sample to be imaged simultaneously using a white-light LED (Thorlabs MCWHL6) and a CMOS camera (FLIR BFS-U3-16S2M-CS).

\textbf{Timing and data acquisition.} Coarse experimental timing (\SI{1}{\micro\second} resolution) and APD photon counting are managed by a real-time microcontroller (ADwin Pro II).

\end{document}